%% file: main.tex
\documentclass[11pt, oneside, table, xcdraw]{Thesis}

\input{preamble}

\input{vars}

\begin{document}
\includepdf[pages=-]{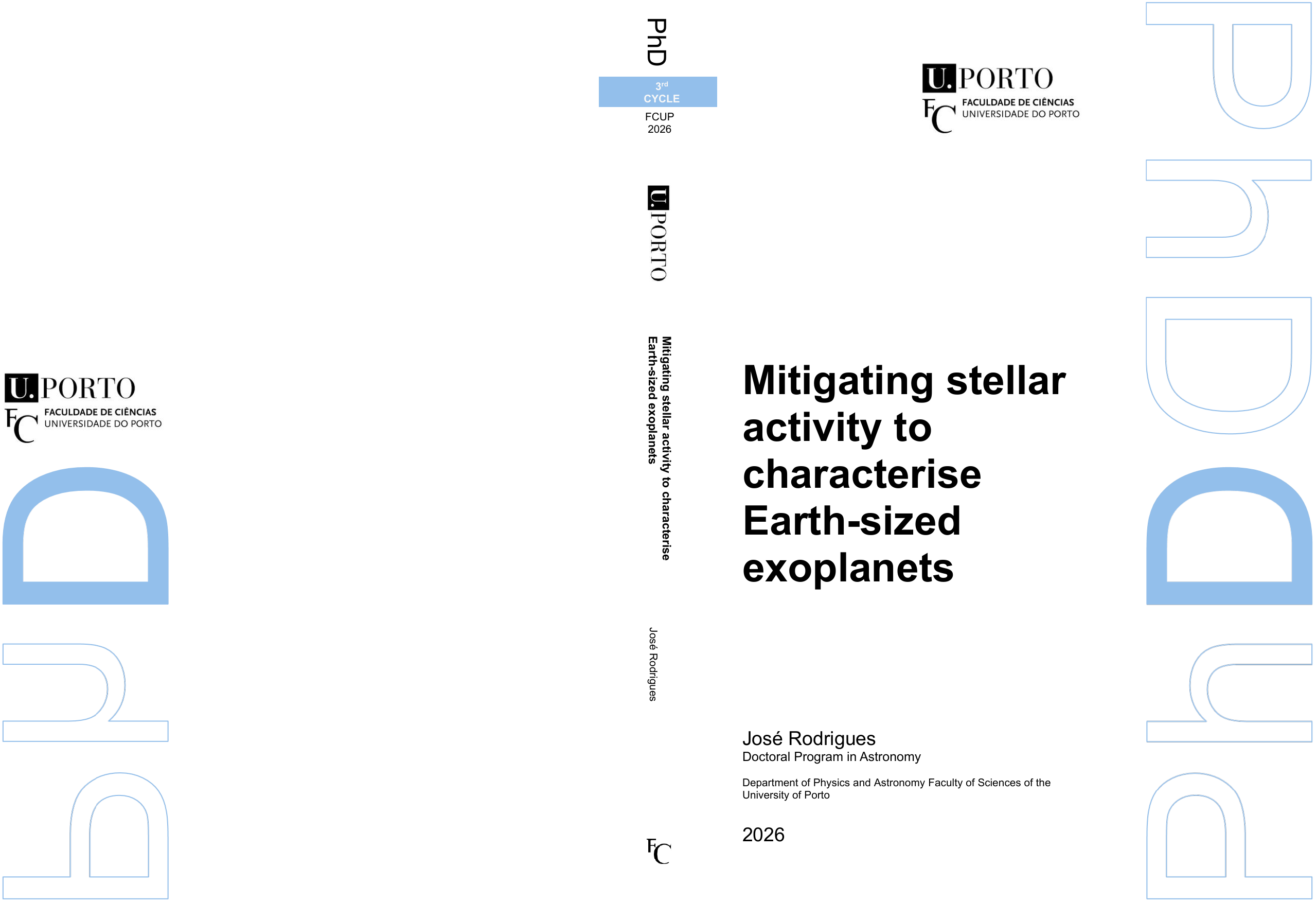}
\includepdf[pages=-]{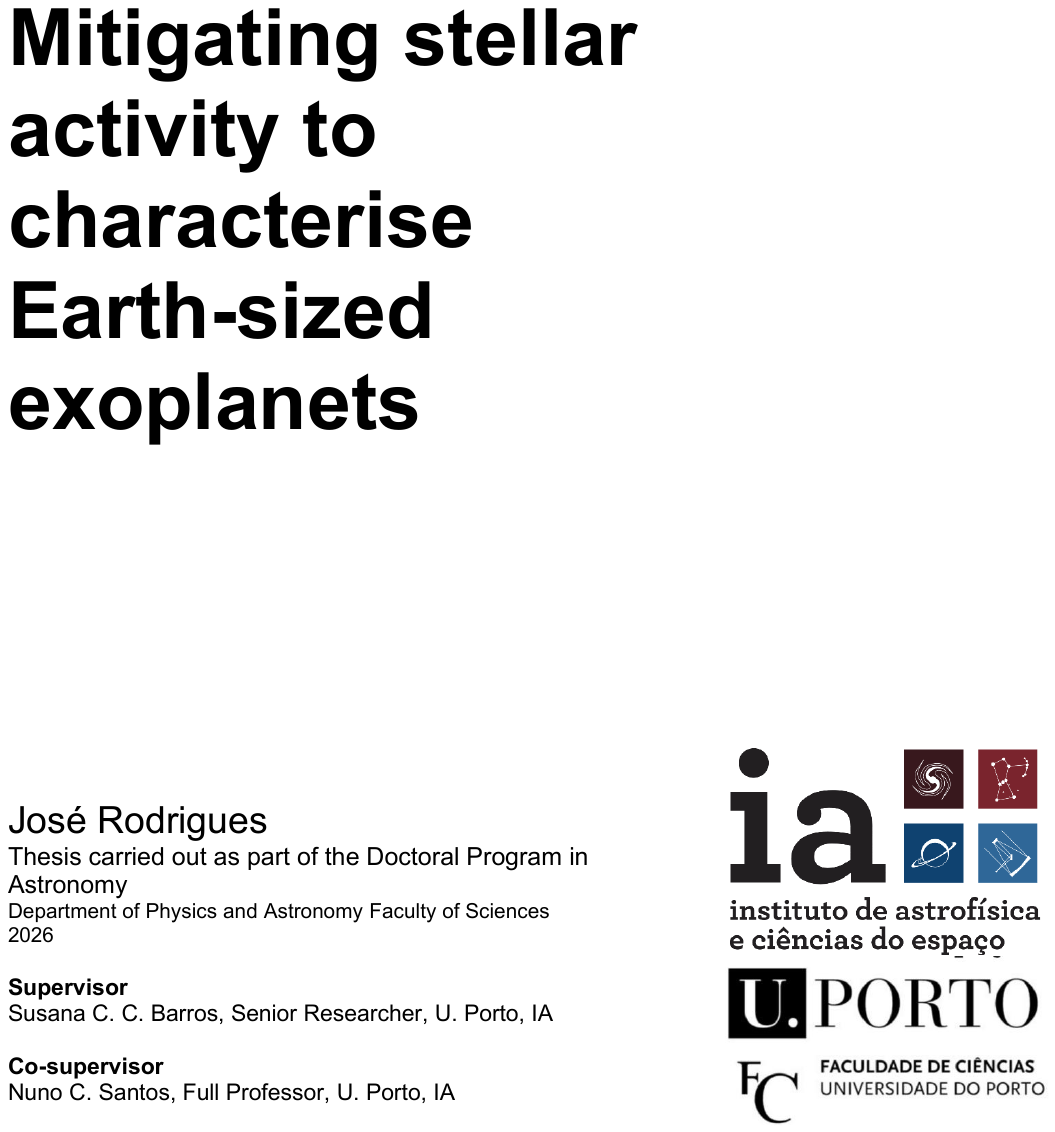}
\includepdf[pages=-]{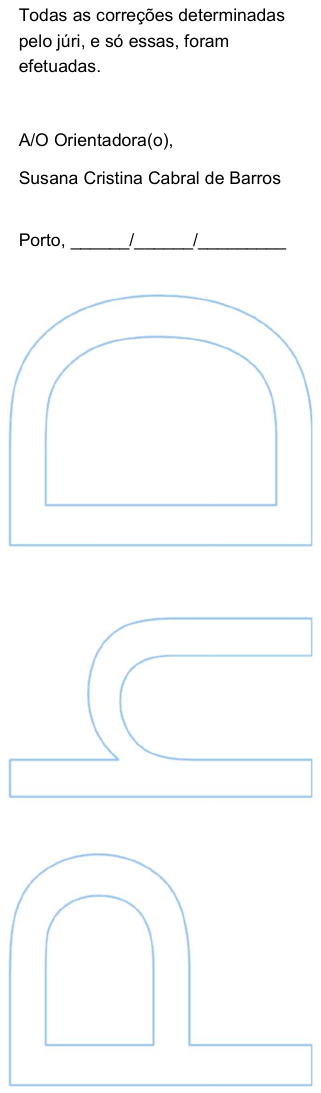}

\pagenumbering{Alph}

\pagestyle{fancy}



%
%
%
%


\frontmatter


\input{precontent}


\addvspacetoc{0.3cm}

\mainmatter

\pagestyle{fancy}
\renewcommand{\chaptermark}[1]{\markboth{\thechapter. \textsc{#1}}{}}

\input{Chapters/Introduction}

\input{Chapters/StellarActivity}
\input{Chapters/Fulmar}

\input{Chapters/TOI-512}

\input{Chapters/Conclusion}

\addvspacetoc{0.5cm}
\addtotoc{Bibliography}


\bibliography{Bibliography.bib, Introduction.bib, stellarActivity.bib}


\appendix 



\backmatter

\end{document}

%% file: preamble.tex
\usepackage{pdfpages}

\newcommand\blankpage{
    \clearpage
    \begingroup
      \null
      \thispagestyle{empty}%
      \hypersetup{pageanchor=false}%
      \clearpage
    \endgroup
}

\providecommand{\aap}{A\&A}

\providecommand{\apjl}{ApJL}
\providecommand{\apjs}{ApJS}

\usepackage[portuguese,english]{babel}
\usepackage[autostyle]{csquotes}

\usepackage[round,authoryear]{natbib}
\makeatletter
\let\NAT@force@numbers\relax
\makeatother
\setcitestyle{authoryear,round}
\bibpunct{(}{)}{;}{a}{}{,}
\usepackage{notoccite}
\setlocalecaption{english}{bib}{References}

\usepackage{float}
\usepackage{wrapfig}
\usepackage[section]{placeins}
\usepackage[bottom, perpage, symbol]{footmisc}
\makeatletter
\renewcommand{\fps@figure}{tbph}
\renewcommand{\fps@table}{tbph}
\makeatother

\usepackage{xcolor}

\usepackage[inkscapearea=page]{svg}
\svgpath{{Svgs/}}

\usepackage{graphicx}  
\graphicspath{{Figures/}}

\usepackage{caption}
\usepackage{subcaption}

\usepackage{amsmath} 
\usepackage{amssymb} 
\usepackage{commath} 
\usepackage{braket} 
\usepackage{mathtools} 
\DeclareMathAlphabet{\pazocal}{OMS}{zplm}{m}{n}

\newcommand*\degr{\ensuremath{^\circ}}

\newcommand*\arcsec{\ensuremath{^{\prime\prime}}}

\newcommand*{\Halpha}{H$\alpha$\xspace}

\newcommand*{\Mpl}{$\text{M}_\text{p}$\xspace}
\newcommand*{\Mstar}{$\text{M}_{\star}$\xspace}

\newcommand*{\mstar}{$\text{M}_{\star}$\xspace}
\newcommand*{\Rpl}{$\text{R}_\text{p}$\xspace}
\newcommand*{\Rstar}{$\text{R}_{\star}$\xspace}

\newcommand*{\rstar}{$\text{R}_{\star}$\xspace}

\newcommand*{\Mearth}{$\text{M}_{\oplus}$\xspace}

\newcommand*{\Rearth}{$\text{R}_{\oplus}$\xspace}
\newcommand*{\rearth}{$\text{R}_{\oplus}$\xspace}
\newcommand*{\rhoearth}{$\rho_\oplus$\xspace}

\newcommand*{\mjup}{$\text{M}_\mathrm{J}$\xspace}

\newcommand*{\rjup}{$\text{R}_\mathrm{J}$\xspace}

\newcommand*{\Prot}{P$_{\rm rot}$\xspace}

\newcommand*{\ms}{$\mathrm{m\,s^{-1}}$\xspace}
\newcommand*{\cms}{$\mathrm{cm\, s^{-1}}$\xspace}
\newcommand*{\teff}{$\mathrm{T}_\mathrm{eff}$\xspace}
\newcommand*{\logg}{$\log g$\xspace}
\newcommand*{\feh}{$[\mathrm{Fe}/\mathrm{H}]$\xspace}

\usepackage{xspace}

\newcommand*{\kepler}{\textit{Kepler}\xspace}
\newcommand*{\tess}{TESS\xspace}
\newcommand*{\ktwo}{K2\xspace}

\newcommand*{\lk}{\texttt{lightkurve}\xspace}
\newcommand*{\fulmar}{\textsf{FULMAR}\xspace}
\newcommand*{\fm}{\textsf{FULMAR}\xspace}
\newcommand*{\wt}{\texttt{w{\={o}}tan}\xspace}

\usepackage{siunitx}
\DeclareSIUnit\baud{Bd} 

\usepackage{verbatim} 

\usepackage{epigraph, varwidth}
\input{epigraphoverload}

\usepackage{xargs}

\usepackage{transparent}

\usepackage{listings}
\definecolor{dkgreen}{rgb}{0,0.6,0}
\definecolor{gray}{rgb}{0.5,0.5,0.5}
\definecolor{mauve}{rgb}{0.58,0,0.82}
\definecolor{codegreen}{rgb}{0,0.6,0}
\definecolor{codegray}{rgb}{0.5,0.5,0.5}
\definecolor{codepurple}{rgb}{0.58,0,0.82}
\definecolor{backcolour}{rgb}{0.95,0.95,0.92}
\definecolor{orange}{RGB}{255,127,0}
\lstdefinestyle{Python}{
        language=Python,
         numberstyle=\small,
         stepnumber=2,
         numbersep=10pt,
         basicstyle={\small\ttfamily},
         keywordstyle    = \color{blue},
         commentstyle    = \color{red}\ttfamily,
         stringstyle=\color{orange},
         tabsize=2,
         columns=fullflexible,
         backgroundcolor=\color{backcolour},
         frame=none,
         numbers=left,
         aboveskip=5mm,
         belowskip=5mm,
         breaklines=true
}

\usepackage{algorithmicx}

\usepackage{hyperref}
\usepackage[hyperpageref]{backref}
\hypersetup{colorlinks, citecolor=black, urlcolor=black,
        linkcolor=black, breaklinks=true, hypertexnames=true}
\renewcommand*{\backref}[1]{}
\renewcommand*{\backrefalt}[4]{%
    \ifcase #1%
          \or [Cited on page~#2.]%
          \else [Cited on pages~#2.]%
    \fi%
    }
\usepackage{url}

\usepackage{fancybox}

\usepackage{ragged2e}

\usepackage{multirow}

\usepackage[colorinlistoftodos,
    prependcaption,
    textsize=tiny,
    textwidth=2cm]
        {todonotes}
\newcommandx{\unsure}[2][1=]{
    \todo[linecolor=red,backgroundcolor=red!25,bordercolor=red,#1]{#2}
    }
\newcommandx{\change}[2][1=]{
    \todo[linecolor=blue,backgroundcolor=blue!25,bordercolor=blue,#1]{#2}
    }
\newcommandx{\info}[2][1=]{
    \todo[linecolor=green,backgroundcolor=green!25,bordercolor=green,#1]{#2}
    }
\newcommandx{\improvement}[2][1=]{
    \todo[linecolor=yellow,backgroundcolor=yellow!25,bordercolor=yellow,#1]{#2}
    }
\newcommandx{\thiswillnotshow}[2][1=]{\todo[disable,#1]{#2}}

\usepackage[acronym,toc,shortcuts]{glossaries}
\makeglossaries
\usepackage[dotinlabels]{titletoc}
\contentsmargin{0em}

\dottedcontents{section}[3.9em]{}{2.3em}{3pt}
\dottedcontents{subsection}[84pt]{}{3.2em}{3pt}
\dottedcontents{subsubsection}[104pt]{}{4.0em}{3pt}
\dottedcontents{chapter}[20pt]{}{20pt}{3pt}
\dottedcontents{figure}[20pt]{}{20pt}{3pt}
\dottedcontents{table}[20pt]{}{20pt}{3pt}

\usepackage{caption}
\titleformat{\subsection}  
  {\fontsize{12}{14}} 
  {\thesubsection} 
  {1em} 
  {} 
  [] 

\titlespacing\chapter{0pt}{12pt plus 4pt minus 2pt}{0pt plus 2pt minus 2pt}
\titlespacing\section{0pt}{12pt plus 4pt minus 2pt}{0pt plus 2pt minus 2pt}
\titlespacing\subsection{0pt}{12pt plus 4pt minus 2pt}{0pt plus 2pt minus 2pt}
\titlespacing\subsubsection{0pt}{12pt plus 4pt minus 2pt}{0pt plus 2pt minus 2pt}

%% file: epigraphoverload.tex
\renewcommand{\epigraphsize}{\small}
\renewcommand{\textflush}{flushright}
\renewcommand{\sourceflush}{flushright}
\newcommand{\epitextfont}{\itshape}
\newcommand{\episourcefont}{\scshape}
\makeatletter
\newsavebox{\epi@textbox}
\newsavebox{\epi@sourcebox}
\newlength\epi@finalwidth
\renewcommand{\epigraph}[2]{%
  \vspace{\beforeepigraphskip}
  {\epigraphsize\begin{\epigraphflush}
   \epi@finalwidth=\z@
   \sbox\epi@textbox{%
     \varwidth{\epigraphwidth}
     \begin{\textflush}\epitextfont#1\end{\textflush}
     \endvarwidth
   }%
   \epi@finalwidth=\wd\epi@textbox
   \sbox\epi@sourcebox{%
     \varwidth{\epigraphwidth}
     \begin{\sourceflush}\episourcefont#2\end{\sourceflush}%
     \endvarwidth
   }%
   \ifdim\wd\epi@sourcebox>\epi@finalwidth
     \epi@finalwidth=\wd\epi@sourcebox
   \fi
   \leavevmode\vbox{
     \hb@xt@\epi@finalwidth{\hfil\box\epi@textbox}
     \vskip1.75ex
     \hrule height \epigraphrule
     \vskip.75ex
     \hb@xt@\epi@finalwidth{\hfil\box\epi@sourcebox}
   }%
   \end{\epigraphflush}
   \vspace{\afterepigraphskip}}}
\makeatother

%% file: vars.tex
\thesistitle{Mitigating stellar activity to characterise Earth-sized exoplanets}

\thesistype{Doctoral Thesis}

\supervisor[mailto:susana.barros@astro.up.pt]{Susana C. C. \textsc{Barros}}

\cosupervisor[mailto:nuno.santos@astro.up.pt]{Nuno C. \textsc{Santos}}

\degree{Doctoral Program in Astronomy}

\authors[mailto:jose.rodrigues@astro.up.pt]{José \textsc{Rodrigues}}

\addresses{}

\subject{Astrophysics}

\keywords{Physics, Astronomy, Exoplanets, Stellar Activity}

\university{Universidade do Porto}
\UNIVERSITY{UNIVERSIDADE DO PORTO}

\faculty{Faculdade de Ciências da Universidade do Porto}
\FACULTY{FACULDADE DE CIÊNCIAS DA UNIVERSIDADE DO PORTO}

\department{Departamento de Física e Astronomia}
\DEPARTMENT{DEPARTAMENTO DE FÍSICA E ASTRONOMIA}


%% file: precontent.tex
\blankpage
\quotepage{Sir Terry Pratchett}
{
	So much universe, and so little time.
}


\begin{dedicatory}
	 
\end{dedicatory}

\addtocontents{toc}{\protect\setcounter{tocdepth}{-1}}
\begin{acknowledgements}


I would like to thank everyone who made this thesis possible. The clear path that the passionate child once imagined has, in the end, taken quite a few detours. Some by choice, others out of necessity. I have been lucky and privileged not to walk this path alone.

First of all, I would like to thank my supervisors, Susana Barros and Nuno Santos, for giving me the opportunity to fulfill my dream, and for giving me the scientific and artistic freedom to explore, create, and communicate astronomy. Thank you for your support, guidance, and for sharing your knowledge and expertise.

To the Instituto de Astrofísica e Ciências do Espaço, thank you for hosting me and for being the institutional home of this work. It has been a privilege to contribute to Portuguese astronomy. Moving to Porto in the midst of a pandemic was an interesting experience. Colleagues, friends, thank you for making me feel so welcome. Porto never felt lonely.

To my PhD colleagues Eduardo, Tomás, Ana Rita, Catarina, Bárbara, Nuno, and André, I am glad we could share the experience of the doctoral program, and the visit to Lanzarote. Elsa, Bachar, Vardan, Sergio, and William, thank you for the meaningful discussions. Ana Rita and João, I am glad we met again in Geneva. To the broader institute, thank you for the help, and for including be. Thank you for the futsal games, which were always more than sport. To the astrobiology group: your vibe is on point.

Dave, it started with a group project, but quickly grew well beyond it. Thank you for introducing me to Natasha and Markus, and for the great memories we created together. 

To Bernardo, Cathy, Dykson, and Gonçalo, for many evenings we spent together, and for the conversations that often stretched into the early hours. Daphné, Lex, and Romain, thank you for visiting, and for the friendship back home.

Unfortunately things did not go as planned. I can not thank the medical teams of hospital de São João, and then of the CHUV, enough. Thank you for your care, patience, and support. This thesis would not exist without you.

I would like to thank the Geneva Observatory for their hospitality, and for providing me with the necessary working conditions to keep on doing research through a difficult period. 

Melissa, Léna, Lina, and Yolanda. Thank you for welcoming me in and for all your help, scientifically and personally. We shared more than an office, and it meant more than you know.
To Mara, Dany, Alex, and Léonie, thank you for your support, your company, and the conversations that carried me through. David, thank you for the astronomy, the outreach debates, and forcing me to improve in ping pong. Casper, Mathilde and Isidro, our conversations were not numerous enough, but I felt your warmth.

I had the privilege of visiting La Silla and Observatoire de Haute Provence, where I had the honour of documenting the first light of the NIGHT spectrograph. I deeply cherish these experiences and hope to visit again one day. Thank you for making it happen.

Gilbert Bolléa spent his retirement sharing astronomy from the observatory he built in Leysin. Thank you, Gilbert, for showing us the beauty of the sky. I was too young then to fully understand what a gift that was.

A minha família, obrigado pelo apoio incondicional. Foram muitas horas no frio, quilómetros, e esforços. Fizeram tudo para que eu tenha as oportunidades que nunca tiveram, e que os meus sonhos se tornem realidade. Nunca conseguirei expressar a minha gratidão por palavras.

Kass and Raph, thank you for your trust, your help, the games, and for everything that doesn't fit in a single line.
Michaël, thank you for your unwavering support, your honest perspective, and for the companionship that carried me through. You helped me grow as an astronomer, communicator, and as a person. 
Damiann, for being there, always, for the kind of friendship that needs no explanation, and for reading every word of this thesis when you didn't have to.

Elisa, I don't know where to start. Thank you for always being there, and for being so supportive in all my endeavours.

To all, thank you for believing in me. Many people are missing, in Portugal, Switzerland, and other countries. If you care enough to be reading this, you should likely feel included.

Finally, I would like to thank FCT for their financial support through national funds POCI-01-0145-FEDER-028953, PTDC/FIS-AST-28953/2017 and EXPL/FIS-AST/0615/2021

\end{acknowledgements}
\addtocontents{toc}{\protect\setcounter{tocdepth}{3}}

\addtocontents{toc}{\protect\setcounter{tocdepth}{-1}}
\begin{abstract}[
	thesistitle={Mitigar a atividade estelar para caracterizar exoplanetas do tamanho da Terra},
	title={Resumo},
	degree={Doctoral Program in Astronomy},
	nameconnector={por},
        keywordsname={Palavras-chave},
        keywords={Física, astronomia, exoplanetas, actividade estelar}]
\begin{otherlanguage}{portuguese}

Compreender a formação e a evolução dos sistemas planetários é um dos objectivos centrais da investigação em exoplanetas, e os modelos assentam em restrições derivadas das observações.
Os exoplanetas são tipicamente caracterizados medindo o seu raio através de fotometria, a sua massa através de velocidades radiais e, depois, combinando ambos para inferir a sua densidade global.
Apesar dos ganhos espectaculares em precisão instrumental ao longo das últimas décadas, os planetas com dimensões terrestres continuam difíceis de detectar e de caracterizar. O principal obstáculo deixou de ser o instrumento e passou a ser a estrela. Os sinais de origem estelar, designados por actividade estelar, atingem amplitudes comparáveis, ou superiores, ao sinal induzido pelo planeta que pretendemos medir. É portanto necessário tê-los em conta para distinguir o que provém da estrela do que provém do planeta.
Esta tese aborda a detecção e a caracterização de pequenos planetas em trânsito. Apresentamos o \fulmar, um pipeline desenvolvido para analisar curvas de luz do TESS, detectar e caracterizar candidatos em trânsito e priorizá-los para seguimento em velocidade radial. Aplicado aos sistemas HD~23472 e TOI-469, recuperou planetas em trânsito que os pipelines convencionais não tinham detectado. Combinamos depois a fotometria do TESS com velocidades radiais do ESPRESSO para confirmar e caracterizar a super-Terra TOI-512b, modelar o seu interior e demonstrar que um segundo candidato reportado não é sustentado pelos dados. Ao longo do trabalho, tratamos a actividade estelar não como um incómodo a remover, mas como um sinal a compreender, e enquadramos este trabalho no contexto das futuras infraestruturas que estão a redefinir como a actividade estelar é modelada, e que conduzirão a área rumo à detecção de verdadeiros análogos da Terra.

\end{otherlanguage}
\end{abstract}
\addtocontents{toc}{\protect\setcounter{tocdepth}{3}}
\addtocontents{toc}{\protect\setcounter{tocdepth}{-1}}
\begin{abstract}

Understanding the formation and evolution of planetary systems is one of the central goals of exoplanet research, and the models are built on constraints drawn from observations. 
Exoplanets are typically characterised by measuring their radius through photometry, their mass through radial velocities, and then combining the two to infer their bulk density.
Despite the spectacular gains in instrumental precision over the last decades, Earth-sized planets remain challenging to detect and to characterise. The main obstacle is no longer the instrument but the star. Signals of stellar origin, called stellar activity, reach amplitudes comparable to, or larger than, the signal induced by the planet we wish to measure.  We therefore need to account for them to disentangle what comes from the star from what comes from the planet.

This thesis addresses the detection and characterisation of small transiting planets. We present \fulmar, a pipeline developed to analyse TESS light curves, to detect and characterise transiting candidates, and to prioritise them for radial velocity follow-up. Applied to the systems HD~23472 and TOI-469, it recovered transiting planets that the standard pipelines had missed. We then combine TESS photometry with ESPRESSO radial velocities to confirm and characterise the super-Earth TOI-512b, to model its interior, and to show that a second reported candidate is not supported by the data. Throughout, we treat stellar activity not as a nuisance to be removed but as a signal to be understood, and we place this work in the context of the forthcoming facilities that are reshaping how stellar activity is modelled, and which will carry the field towards the detection of true Earth analogues.



\end{abstract}
\addtocontents{toc}{\protect\setcounter{tocdepth}{3}}


\addtocontents{toc}{\protect\setcounter{tocdepth}{-1}}

\tableofcontents 

\addtocontents{toc}{\protect\setcounter{tocdepth}{3}}
\addvspacetoc{0.3cm}


\listoffigures 










\newacronym{ann}{ANN}{Artificial Neural Network}
\newacronym{rv}{RV}{Radial Velocity}

\printglossary[type=\acronymtype,title={List of Abbreviations}]

%% file: Chapters/Introduction.tex
\chapter{Introduction}
\label{Introduction}

Solar System planets are among the brightest objects in the sky. Most are easily seen with the naked eye. Their motion along the ecliptic distinguishes them from the stars and gave origin to their name~; The word "planet" derives from the ancient Greek $\pi\lambda\alpha\nu\acute{\eta}\tau\eta\varsigma$ (plan\=et\=es), which means 'wanderer'.

Looking at the sky, one might wonder: Are there planets around other stars?

A question raised since, at least, Antiquity. In the letter to Herodotus, \citet{epicurus_to_Herodotus} speculates about "infinite worlds both like and unlike this world of ours". In the sixteenth century, Giordano \citet{bruno_infinito_1584} argued that stars in the sky might be like our own Sun, with their own planets.
The answer is quite recent : 30 years ago, in 1995, \citet{MayorQueloz1995}\footnote{Michel Mayor and Didier Queloz were awarded the Nobel Prize of Physics in 2019 for this discovery.} discovered the first planet orbiting another Sun-like star, 51 Pegasi b. It is a gas giant like Jupiter, but it orbits in only 4.2~days. A planet with no equivalent in the Solar System, which contradicted planet formation theories at the time \citep{boss_proximity_1995}. This discovery transformed our understanding of the universe, and created a new field in astrophysics.

Revolutions in instrumentation and data analysis pushed the detection limits towards smaller exoplanets and large orbital distances. Since the discovery of 51 Peg b, we detected more than 6100\footnote{$6\,153$ As of April 8th, 2026. From the \href{https://exoplanetarchive.ipac.caltech.edu/}{NASA Exoplanet Archive} \citep{Christiansen2025}} exoplanets. Planets are everywhere ! Solar-type stars host, on average, 1--2 planets \citep{dattilo_unified_2023}. Exoplanets are not only numerous, they are also extraordinarily diverse. Most have no counterpart in the Solar System.
This variety of planetary parameters and system architectures raises relevant questions: How do planets form? How do they evolve?

Exoplanet demographic studies inform us on their formation and evolution processes.
Exoplanets between the size of the Earth to the size of Neptune are the most common. Around $50$~\% of Solar Type stars host at least one orbiting in less than 100~days \citep{petigura_prevalence_2013}. Their distribution is bi-modal : There is a lack of planets around $\sim1.7$~\Rearth, called the radius valley \citep{Fulton2017, Fulton2018}, interpreted as separating rocky super-Earths from gaseous sub-Neptunes. 

Exoplanets are detected through two main methods : radial velocities (RV) to retrieve the mass of the planet, and transit photometry for their radius. Combining both techniques yields the mean density of exoplanets, offering valuable insight on their composition and history. Other detection methods exist but only account for less that 10\% of the discoveries.

Other planets do exist. Do they also host life ? 
Our understanding of life, its emergence, and mechanisms is limited to the Earth. Therefore, our quest for life starts with the quest of planets similar to ours.

A central goal of exoplanet science is the detection and characterization of Earth analogues,
rocky planets in the habitable zones of their host stars, where surface liquid water could exist \citep{kopparapu_habitable_2013}. While thousands of exoplanets have been discovered, Earth analogues remain at the edge of current detection capabilities.

Promising candidates exist around low-mass stars. LHS 1140b, a rocky super-Earth orbiting an M dwarf in the habitable zone \citep{dittmann_temperate_2017, cadieux_new_2024}, represents one of the most favourable targets for atmospheric characterization with the James-Webb Space Telescope (JWST). Proxima Centauri b \citep{anglada-escude_terrestrial_2016, Faria2022_proxima} and the TRAPPIST-1 system \citep{gillon_seven_2017} similarly offer opportunities to study potentially habitable worlds around nearby M dwarfs. However, detecting Earth-like planets around Sun-like stars remains extraordinarily challenging.

The primary obstacle is stellar activity; starspots, faculae, and convective motions induce radial velocity variations of several meters per second, while an Earth analogue produces a $\sim 9~\mathrm{cm\,s^{-1}}$ signal over one-year.
It is necessary to mitigate stellar activity to detect, and characterise potentially habitable worlds.

In this thesis, I present the methods used to detect and characterize small transiting planets.

\section{An overview}
\label{sec:DetectingExoplanets} 

    Exoplanets emit negligible light and are located at a small angular separation from their much brighter host stars, making direct imaging extremely challenging. Instead, most exoplanets are detected using indirect detection methods, measuring perturbations caused by planets in the host star light.

    \citet{belorizky_soleil_1938}, and later \citet{struve_proposal_1952} suggested that both stellar eclipses (transits) and radial velocity variations (RVs) caused by planetary companions could, in principle, be observed. Neither David Belorizky (1901-1982) nor Otto Struve (1897–1963) lived to see the discovery of the first exoplanets.


    In the late 1980s and early 1990s, spectacular improvements in instrumentation made the detection of exoplanets possible. The construction of new spectrographs combined with the use of innovative data reduction techniques led to an improvement in precision, starting the era of exoplanet exploration. 
    
    \textbf{First detections}
    
    In 1988, \citet{campbell_search_1988} announced a possible object orbiting $\gamma$ Cephei A with an orbital period of 2.7 years with a minimum mass of 1.7~\mjup (Jupiter masses) whose existence was questioned \citep{walker_gamma_1992} before being later confirmed by \citet{hatzes_planetary_2003}. The next year, \citet{latham_unseen_1989} discovered an 11~\mjup companion to HD~114762 with an orbital period of 84~days. It was subsequently confirmed by \citet{cochran_constraints_1991} and \citet{butler_catalog_2006}. 
    As its minimum mass was close to the deuterium burning limit (13~\mjup) and the inclination of the system was unknown, it was interpreted as a probable brown dwarf. This interpretation was later confirmed: using Gaia astrometry, \citet{kiefer_determining_2019} constrained the true mass to $108^{+31}_{-26}$~\mjup, placing the companion firmly in the stellar regime.
    
    Some years later, \citet{hatzes_long-period_1993} reported a possible 2.9~\mjup companion orbiting K giant $\beta$~Gem in 558~d, but attributed the signal to stellar activity. Its planetary nature was later confirmed by \citet{hatzes_confirmation_2006}.
    
    In 1992, \citet{wolszczan_planetary_1992} discovered the first extrasolar system around the radio pulsar PSR 1257+12, and confirmed it two years later \citep{wolszczan_toward_1994}. Pulsars are very different from the Sun. They are ultra dense, rapidly rotating, neutron stars resulting from supernovae. Their planets are therefore thought to be second-generation bodies: rather than surviving the supernova itself, they likely formed from a disk of debris left by the explosion \citep{podsiadlowski_planet_1993}.
    
\begin{figure}[h]
        \centering
        \includegraphics[width=.65\linewidth]{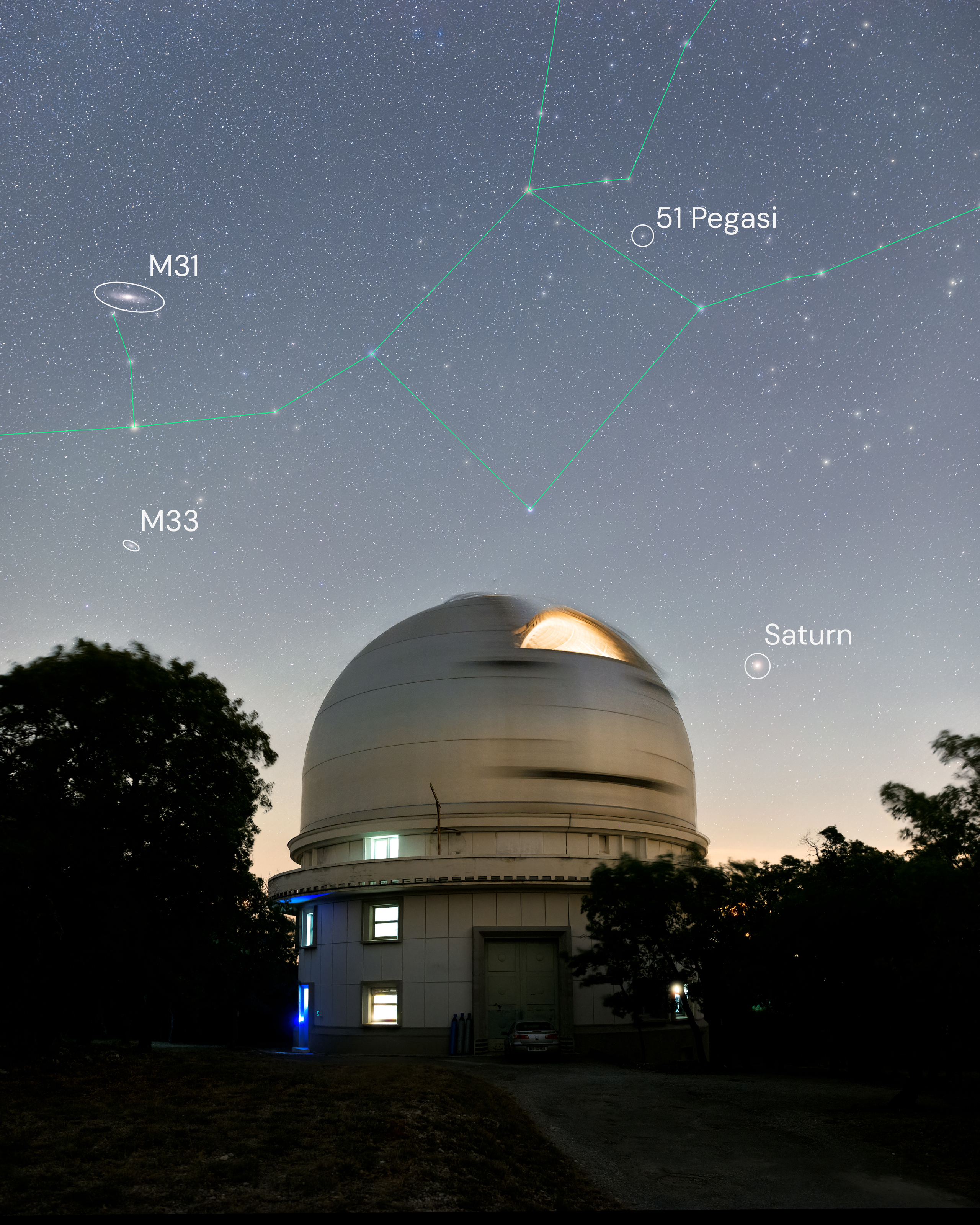}
        \caption{Dome of the T193 telescope of Observatoire de Haute-Provence, used for the detection of 51 Peg b. Picture: \href{https://joserodrigues.space}{José Rodrigues}. \href{https://apod.nasa.gov/apod/ap251010.html}{Astronomy Picture of the Day on October 10th, 2025.}}
        \label{fig:APOD:OHP}
    \end{figure}

    In October 1995, \citet{MayorQueloz1995} announced the discovery of 51 Pegasi b, the first confirmed exoplanet around a Sun-like star (Fig. \ref{fig:APOD:OHP}). 51 Peg b was a big surprise. With a minimum mass of 0.47~\mjup and a 4.2~days orbital period a planet unlike any from our Solar System. 51 Pegasi b is a hot Jupiter, a class of planets consisting of gas giants orbiting close to their host stars ($a \leq 0.1 $AU\footnote{Astronomical Unit}). The existence of such planets was unexpected at the time, as it contradicted planet formation theories \citep{boss_proximity_1995, wetherill_formation_1996}. This discovery transformed our understanding of the universe and truly started the field of exoplanets. 
    The existence of 51 Peg b was quickly confirmed, and two new exoplanets were announced: 70 Vir b \citep{marcy_planetary_1996} and 47 UMa b \citep{butler_planet_1996}.
    
    Two years after detecting a hot Jupiter around Upsilon Andromedae A \citep{butler_three_1997}, \citet{butler_evidence_1999} discovered two additional planets in the system, making $\upsilon$ And~A the first host of a multi-planet system.
    
    The first known transiting exoplanet was the hot Jupiter HD 209458 b. Transits were observed by \citet{henry_hd_1999, Henry2000_HD209358b} and \citet{Charbonneau2000_HD209458} after the planet being initially detected through radial velocities (RV). This discovery allowed for first derivation of the radius (1.27 \rjup), true mass (0.62 \mjup) and density (0.38 $\mathrm{g\, cm}^{-3}$) of an exoplanet. HD 209458 b is also the first exoplanet known to have an atmosphere, with the detection of sodium using spectrophotometry by \citet{charbonneau_detection_2002}.

    The first planet discovered via the transit method was the hot-Jupiter OGLE-TR-56~b, a 1.3~\rjup planet orbiting in $1.2$~d \citep{konacki_extrasolar_2003}. Its planetary nature was confirmed with radial velocity observations the same year \citep{konacki_high-resolution_2003}.
    
    The first direct image of an exoplanet was announced by \citet{chauvin_giant_2004} around the brown dwarf 2M1207-39. 2M1207-39b is a young, hot, planetary-mass companion orbiting its brown dwarf host at a projected separation comparable to that of Pluto from the Sun. 

    \textbf{Today}
    
\begin{figure}[h]
        \centering
        \includegraphics[width=.8\linewidth]{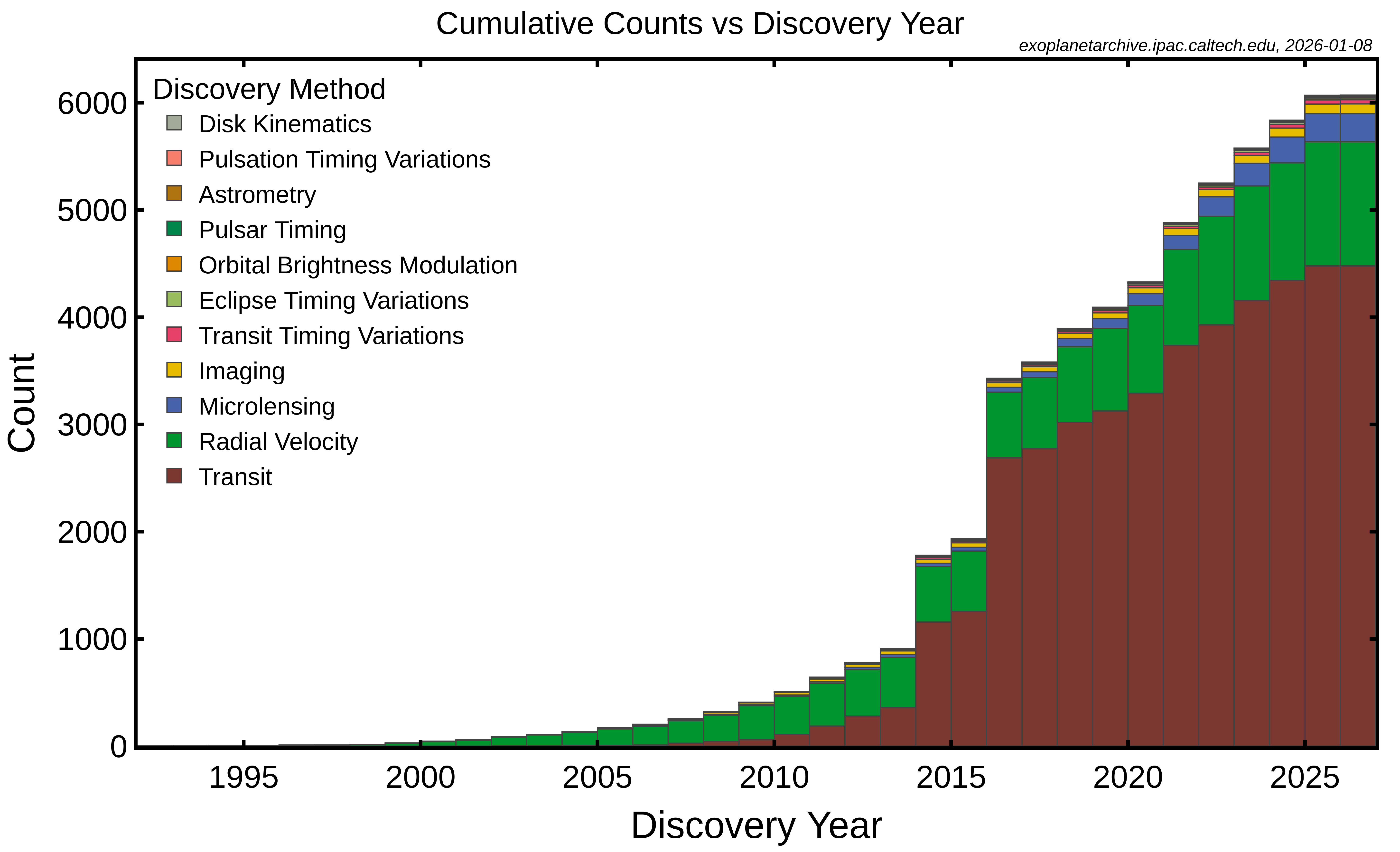}
        \caption{Confirmed exoplanet detections over the years, by detection method from the \href{https://exoplanetarchive.ipac.caltech.edu/}{NASA Exoplanet Archive}.}
        \label{fig:CumulativeEP}
    \end{figure}

    Nowadays\footnote{April 2026}, there are 6153 confirmed exoplanets in the \href{https://exoplanetarchive.ipac.caltech.edu/}{NASA Exoplanet Archive}\footnote{\url{https://exoplanetarchive.ipac.caltech.edu/}} \citep{Christiansen2025}. Only 91 of them ($\sim 1.5\%$) have been detected through direct imaging. The overwhelming majority of exoplanets has been discovered using indirect detection methods (Fig. \ref{fig:CumulativeEP}). Most of these detections can be attributed to two main techniques: radial velocities and transit photometry. Radial velocities, used to detect 51 Peg b, rely on measuring the reflex motion of a star caused by an orbiting exoplanet. This technique dominated the detections in the first 15 years of the field, and now accounts for 19\% of all detections. The transit method, based on measuring the decrease in brightness of a star caused by a planet occulting it, became the most prolific exoplanet detection method thanks to dedicated space telescopes. It accounts for $\sim73.8\%$ of discoveries.
    Transiting planets are particularly valuable: a transit geometry guarantees that the orbital inclination is close to $90\degr$, allowing the true mass to be recovered from radial velocity observations. Furthermore, transiting planets are the only ones for which the radius can be measured directly from photometry, and the only ones accessible to atmospheric characterisation through transmission spectroscopy \citep{seager_theoretical_2000, brown_transmission_2001}. This combination of measurable mass, radius, and atmospheric composition makes transiting planets the primary laboratory for studying the interior structure and formation history of exoplanets.
    The scientific return of finding transiting planets around bright, nearby stars thus motivated the construction of dedicated space-based photometric surveys.

    In this chapter, we introduce the transit photometry and radial velocity techniques, on which this thesis relies. For a complete description of exoplanet detection methods, we refer to \citet{seager_exoplanets_2010, perryman_exoplanet_2018, Santos_Barros2020} and references therein.
    
\section{Detecting exoplanets}
    
   \subsection{Radial Velocities}
    \label{sec:radialvelocities} 


    The radial velocities (RV) method is based on measuring the variations of the stellar velocity along our line of sight caused by the gravitational interaction between the star and the other objects in the planetary system.
    
    Stars \textit{wobble}.
    
\begin{figure}[!h]
        \centering
        \includegraphics[width=\linewidth]{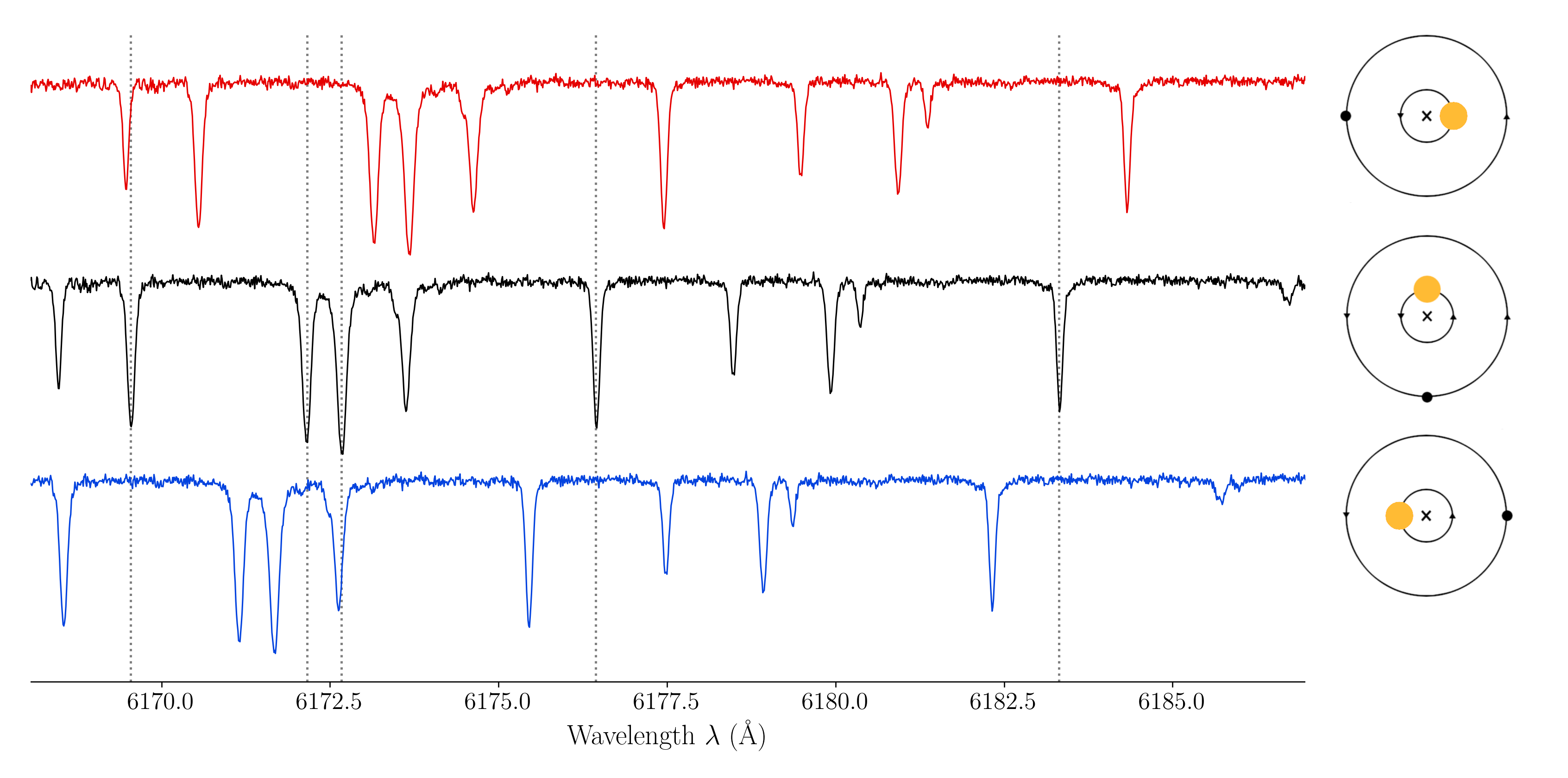}
        \caption{Illustration of the Doppler shift of a stellar spectrum. The spectrum is redshifted when the star (orange circle) moves away from the observer, and blueshifted when it moves towards the observer, located in your position.}
        \label{fig:Doppler}
    \end{figure}

    When we say "a planet orbits its star", We mean "both objects orbit around their common centre of mass". While we are still (mostly) unable to detect this motion through astrometry\footnote{This is expected to change with the Gaia DR4, expected in December 2026.}, this \textit{wobble} can be detected using the Doppler effect \citep{doppler_1842}. When the star moves towards the observer, its spectrum is shifted towards shorter wavelengths (blueshift). Similarly, when the star moves away from the observer, the stellar spectrum will shift towards longer wavelengths (redshift) (Fig.\ref{fig:Doppler}).

    The wavelength shift ($\Delta \lambda$) will be given (in its non-relativistic form) by Eq. \ref{eq:intro:Doppler}:
   
    \begin{equation}
        \frac{\Delta \lambda}{\lambda_0}=\frac{v_r}{c}
        \label{eq:intro:Doppler}
    \end{equation}
    Where $\lambda_0$ is the wavelength of the emitted photon in the rest frame of the source, $v_r$ is the velocity at which the star is moving relative to the observer and $c$ is the speed of light.

    Accounting for Earth's motion is indispensable to measure the actual RV of the observed star. Over the year, Earth's motion around the Sun can introduce a $\pm30$ km~s$^{-1}$ signal, while Earth's rotation can introduce an effect of about 0.6~kms$^{-1}$ over a night. Both effects are significantly larger than the typical signal induced by exoplanets. Thus, we need to convert the observed wavelengths from the telescope's frame (the Earth) to an inertial one, chosen to be the barycenter of the solar system. This is commonly known as the Barycentric Earth Radial Velocity (BERV) correction. 

\begin{figure}[h]
        \centering
        \includegraphics[width=.6\linewidth]{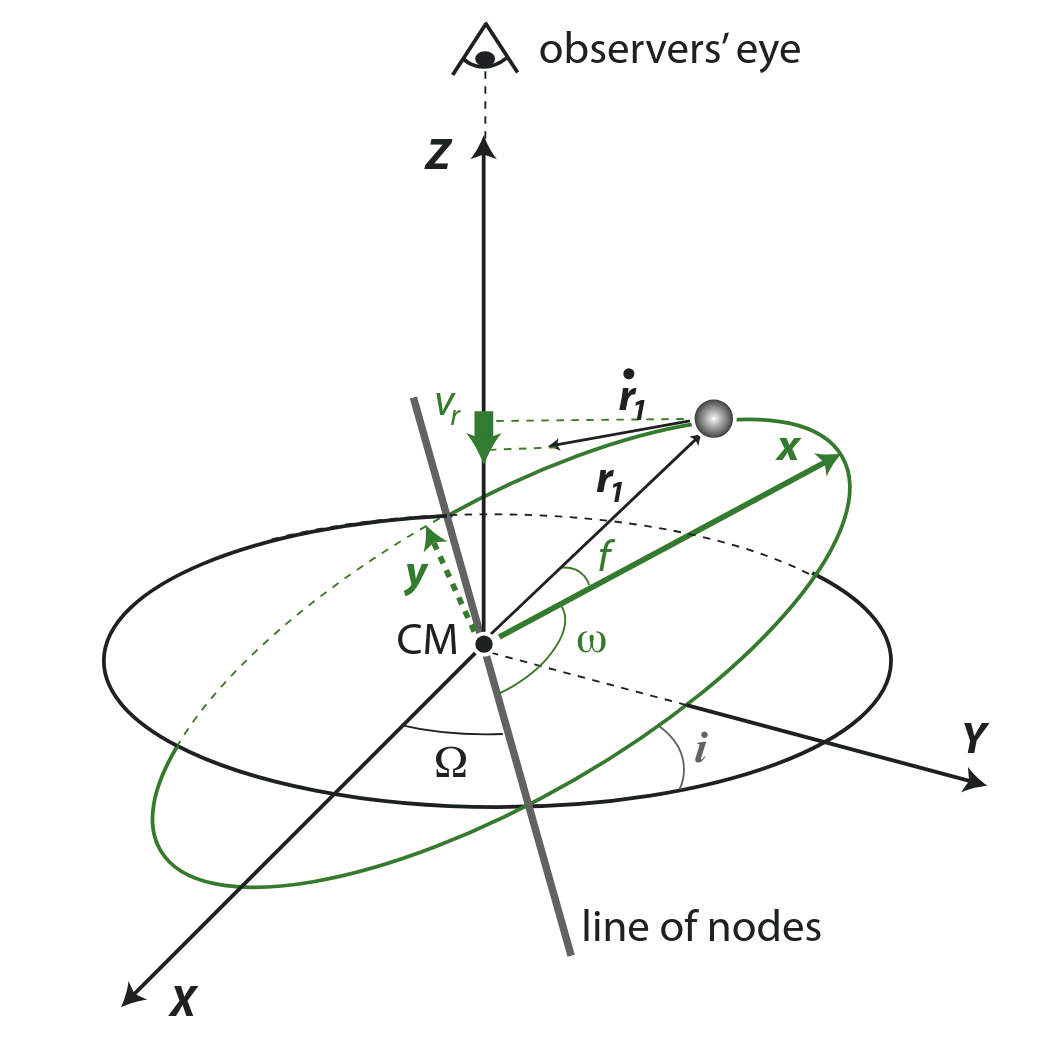}
        \caption{Representation of orbital elements describing the star's orbit around the system's center of mass (CM). The radial velocity ($v_r$) corresponds to the star's velocity $\dot{r_1}$ projected along the line of sight. The inclination of the orbit is $i$, the longitude of the periastron is $\omega$ and the true anomaly is $f$. Adapted from \citet{2010exop.book...15M}}
        \label{intro:fig:orbitalelements}
    \end{figure}

    To understand the dynamics of a planetary system, we can solve the gravitational two-body problem. The complete derivation, while a beautiful exercise in celestial mechanics, is quite lengthy. We refer to \citet{2010exop.book...15M}, from which we adapt Fig. \ref{intro:fig:orbitalelements}.
    
    The radial velocity of a star is given Eq.\ref{eq:intro:radial_vel}:
    
    \begin{equation}
        v_r(t)= V_Z + K \left( \cos(\omega + f) + e\ \cos\ \omega  \right) \quad 
        \label{eq:intro:radial_vel}
    \end{equation}

    It is the sum of $V_Z$, the system velocity with respect to the barycenter of the solar system, and the Keplerian reflex motion caused by the planet.
    $f$ is the true anomaly, $\omega$ is the longitude of the periastron and $e$ is the eccentricity of the orbit. $K$, the radial velocity semi-amplitude is given by: 

    \begin{equation}
        K=\frac{M_p}{M_\star+M_p}\frac{2\pi}{P}\frac{ a \sin i}{\sqrt{1-e^2}}
        \label{eq:intro:semi_amp}
    \end{equation}

    Where $M_p$ is the mass of the planet, \mstar is the mass of the star, $P$ is the orbital period of the exoplanet, $a$ is the semi-major axis and $i$ is the inclination. Using Kepler's third law \citep{kepler_ioannis_1619} written as a function of $a$, we can express the semi-amplitude as Eq. \ref{eq:intro:semi_amp_orbital}:

    \begin{equation}
        K=\left(\frac{2\pi G}{P}\right)^{1/3}\frac{M_p\sin i}{(M_\star + M_p)^{2/3}}\frac{1}{\sqrt{1-e^2}}
        \label{eq:intro:semi_amp_orbital}
    \end{equation}

    With $G$, the gravitational constant. 
    In more practical units, RV variation caused by a planet with $M_p \ll M_\star$, becomes \citep{2010exop.book...27L}:
    \begin{equation}
        \frac{K}{ms^{-1}} = 28.4329 \frac{1}{\sqrt{1-e^2}}\frac{M_p \sin i}{M_{J}}\left(\frac{M_\star}{M_\odot}\right)^{-2/3}\left(\frac{P}{1 ~\text{yr}}\right)^{-1/3}
        \label{eq:intro:semi_amp_units}
    \end{equation}

    As the RV signal is only sensitive to velocity variations along the line of sight, its amplitude is strongly dependent on the orbital configuration. 
    
    The RV method alone is only able to provide $M_p \sin i$, the minimum mass of the planet. An accurate measurement of the inclination is necessary to access the true mass of exoplanet. In particular, if the orbital plane is perpendicular to the observer's line of sight, the RV is zero.
    As shown in Eq. \ref{eq:intro:semi_amp_orbital}, the RV method is sensitive to the mass ratio between the star and planet, and the orbital period. The amplitude of the RV signal will be bigger for more massive planets, less massive stars, and shorter orbital periods. 51 Pegasi b had a semi-amplitude of 59~\ms. Low-mass planets at longer periods are therefore the most difficult to detect.
    We can use values from the Solar System in Eq. \ref{eq:intro:semi_amp_units} to have a more intuitive understanding of the RV signal caused by planets. For Jupiter, with its 11.9 years orbital period, and mass equivalent to $~318$~\Mearth, the effect amounts to 12.5~\ms. For the Earth, it is only 0.09~\ms.

    \subsubsection{Measuring radial velocities}
    While conceptually simple, measuring the actual RV of the star is a challenge in itself. We are actually measuring the position, and its variations, of the stellar spectrum on the spectrograph's detector. Its position needs to be accurately translated from pixels into wavelengths. This conversion is called the wavelength solution. The wavelength solution is calibrated using a known reference, usually a thorium-argon (ThAr) hollow cathode lamp, Fabry-Pérot (FP) étalons, or a laser frequency comb (LFC) \citep{pepe_instrumentation_2014, coffinet_new_2019, bouchy_recent_2026}.
    
    Using Eq. \ref{eq:intro:Doppler} we can compute the expected wavelength shift for a given velocity. A $v_r = 1$ \ms variation corresponds to a $10^{-5}$~\AA{} wavelength shift in the visible (using $\lambda_0 = 500$~nm). This represents $1/3000$ of the line width, or $1/1000$ of a CCD pixel at the detector level, for an instrument with a spectral resolution\footnote{The resolving power of a spectrograph is $R=\lambda/\Delta\lambda$, where $\Delta\lambda$ is the smallest difference in wavelengths that can be distinguished at a wavelength of $\lambda$.} of $R=100\,000$ \citep{2010exop.book...27L}.
    In practice, we combine the information of thousands of spectral lines to achieve a high-level RV precision.

    \textbf{The cross-correlation function}
    
    The cross-correlation function (CCF) method \citep{Baranne_ELODIE_1996} is one of the most commonly used methods of extracting radial velocities. Cross-correlation measures the similarity of two signals as a function of their relative shift. 
    Originally, the CCF method used a binary mask, which was a transmission function with ones at the expected wavelength of stellar absorption lines (at the rest-frame) and zeroes elsewhere. The CCF profile was constructed by cross-correlating this mask with the observed spectrum. Deep, sharp lines contain more RV information (i.e. contribute more to the CCF) than shallow, broad lines \citep{Bouchy2001}. Today, masks are optimized by weighting lines according to their depth \citep{Bouchy2001, pepe_coralie_2002}. The radial velocity is measured by fitting a Gaussian to the CCF profile and taking the minimum point of the fitted function.
    This is akin to creating an average stellar line of the whole spectrum and measuring its radial velocity.

    \textbf{Template matching}
    
    Cool stars (i.e. M dwarfs) show heavy line blending in their spectra. In these situations, weighted masks are hard to construct and the CCF method does not deliver the best precision. For these stars, the mask is replaced by a template consisting of either a theoretical model or a high SNR spectrum built directly from the observations of the star \citep{anglada-escude_harps-terra_2012, astudillo-defru_harps_2015, silva_novel_2022}.

    \subsubsection{Photon noise}
    \label{intro:rv:photon}
    
    The fundamental precision limit for radial velocities is the instrumental photon noise, given by eq. \ref{eq:intro:rv_photon_noise}. The full derivation can be found in \citet{Bouchy2001}.

    \begin{equation}
        \sigma_{\gamma\text{RV}} =\frac{c}{Q\sqrt{N_{e^-}}}
        \label{eq:intro:rv_photon_noise}
    \end{equation}
    
    Where $c$ is the speed of light, $N_{e^-}$ is the number of photoelectrons counted by the sensor and $Q$ is a flux-independent quality factor depending solely on the depth, sharpness and quantity of the spectral lines available  in the observed wavelength range, i.e. $Q\propto R^{3/2} \sqrt{\Lambda}$, with $\Lambda$ the wavelength range. From Eq. \ref{eq:intro:rv_photon_noise}, it is apparent that to achieve high-precision radial velocities measurements, one needs to maximize the quality factor $Q$ and the number of photoelectrons.
    This means using a spectrograph with very high spectral resolution (Typically $R \geq 50\,000$), a large spectral coverage, and a high efficiency. Cross-dispersed echelle spectrographs satisfy these requirements. They need to be installed on a large telescope.


\subsection{Transit Photometry}

    \label{sec:transitphotometry} 


       
\begin{figure}
        \centering
        \includegraphics[width=0.65\linewidth]{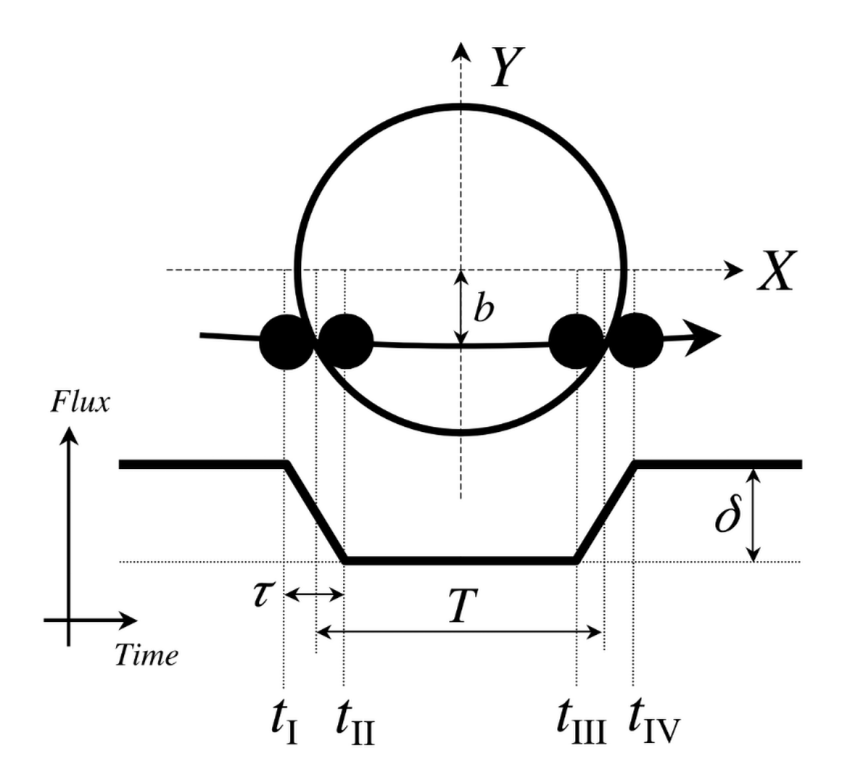}
        \caption{Illustration of a transit, showing the four contact points discussed in Sect. \ref{intro:suq:transitparams}. From \citet{Winn2010}.}
        \label{intro:fig:contacts}
    \end{figure}

    When a planet passes in front of a star, it obscures part of the stellar surface, causing a dip in its observed brightness. This is called a transit. By monitoring the brightness of stars over time, we can detect those dips and retrieve key information about the transiting object and its orbit (Fig. \ref{intro:fig:contacts}). 
    
    The time interval between consecutive transits yields the orbital period $P$. The planet radius, \Rpl, can be inferred from the relative reduction in flux during the transit, called the transit depth, $\delta$ (Eq. \ref{eq:intro:TransitDepth}).

    The transit method is responsible for the majority of exoplanet discoveries to date, and the only method allowing for a direct determination of the planet's radius. However, the method is subject to false positives that can mimic a transit signal, such as blended eclipsing binaries \citep{tal-or_corot_2011, Fressin_2013_FalsePositives}. Follow-up observations are often required to confirm the existence of a planet.
    
    Furthermore, not all planets transit their host stars. To see a transit, an observer needs to be almost perfectly aligned with the orbit of the planet. The odds of such an event are purely geometrical. 

    \subsubsection{Transit probability}

    \begin{figure}
        \centering
        \includegraphics[width=\linewidth]{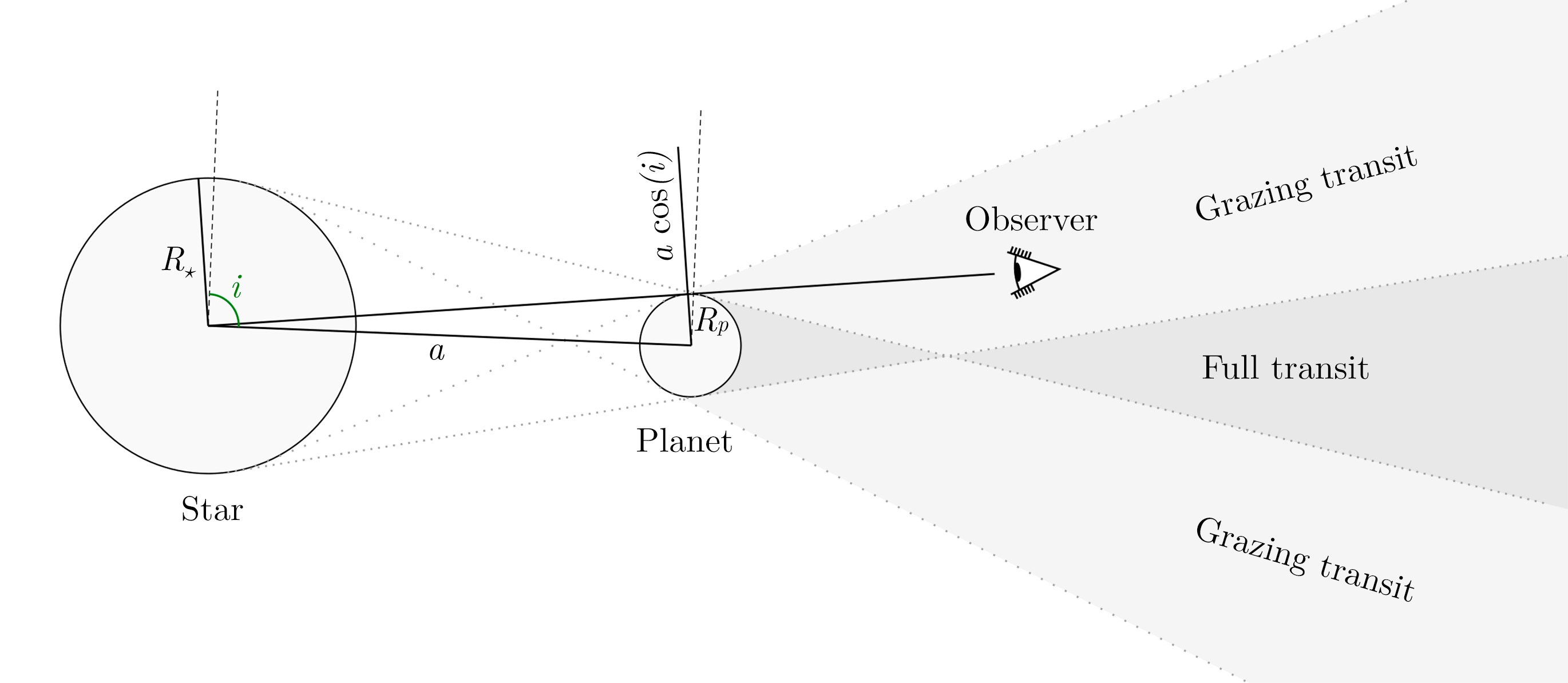}
        \caption{Geometry of a transit, showing the conditions for a full and grazing transit.}
        \label{intro:fig:transprob}
    \end{figure}
    
    For a transit to occur, the planet must cross the disk of the star, meaning their projected separation should be less than the sum of both their radii. This separation depends on the inclination of the orbit ($i$), and the distance between the planet and the star ($a$) (Fig. \ref{intro:fig:transprob}). Let us consider a circular orbit. The geometric condition for a planet to transit its star is met when :
    
    \begin{equation}
        a\cos(i) \leq R_\star \pm R_p
    \end{equation}

    Where $+$ sign allows grazing transits (where the disc of the planet only partially covers the disc of the star) and the $-$ sign excludes them \citep{Winn2010}.
    Assuming uniformly distributed orbital inclinations and $R_p \ll R_\star$, the transit probability can be estimated as:

    \begin{equation}
        P_\text{transit} \simeq \frac{R_\star}{a}
        \label{intro:eq:transitprob}
    \end{equation}

    The transit probability is thus larger for bigger stars, and planets orbiting at shorter distances. For reference, the transit probability for an exoplanet orbiting a solar mass star at 1 AU is $P_{\text{transit,}\oplus} \simeq 0.005$. 
    
    \subsubsection{Observables from transits}
    \label{intro:suq:transitparams}
    
    The orbital period $P$ of a planet is determined by the time interval between two consecutive transits. The shape of the transit holds more key information about the planet and its orbit.
    
    There are four chronological contact points during a transit (shown in Fig. \ref{intro:fig:contacts}). First contact, $T_1$, occurs when the planet's projection first touches the stellar limb. The second contact, $T_2$, marks the moment when the planet is fully in front of the star. This is the end of ingress and corresponds to maximum transit depth, assuming a uniform stellar disk. Third contact, $T_3$, begins the egress phase as the planet starts to leave the stellar disc. Fourth contact, $T_4$, occurs when the planet completely exits the disc, ending the transit. 
    
    The shape of a transit is described by the transit depth $\delta$, the total transit duration $t_{14}$ (also $t_T$) and the duration between ingress and egress $t_{23}$ (also $t_F$). 

    From these observables, we want to derive the orbital and physical parameters of our system.
    Under the assumption that both star and planet are spherical, and that the disk of the star is uniform, the transit depth $\delta$ is proportional to the ratio of their radii squared (Eq. \ref{eq:intro:TransitDepth}):
    \begin{equation}
        \delta=\left(\frac{R_p}{R_\star}\right)^2
        \label{eq:intro:TransitDepth}
    \end{equation}

    Using values from the Solar System in Eq. \ref{eq:intro:TransitDepth}, Jupiter would cause a 1\% drop in the measured solar flux. The Earth, a mere 84 ppm. 
    
    Assuming a circular orbit and $\frac{t_{14}\pi}{P}\ll1$, \citet{seager_unique_2003} showed that the scaled major axis $a/R_\star$ (Eq. \ref{intro:eq:a/R}) and the impact parameter $b$ (Eq. \ref{intro:eq:b}) can be written as:

    \begin{equation}
        \frac{a}{R_\star} = \frac{2P}{\pi}\frac{\delta^{1/4}}{\sqrt{t_{T}^{2}-T_{F}^2}}
        \label{intro:eq:a/R}
    \end{equation}
    and
    \begin{equation}
        b=\frac{a}{R_\star}\cos i= \left[ \frac{(1-\sqrt{\delta})^2-(\frac{t_F}{t_T})^2 (1+\sqrt{\delta})^2}{1-(\frac{t_F}{t_T})^2}  \right]^{1/2}
        \label{intro:eq:b}
    \end{equation}

    We can combine Eq. \ref{intro:eq:a/R} and Eq. \ref{intro:eq:b} to derive the inclination $i$.
    These derivations, based on geometric considerations, are based on multiple assumptions. Beyond those mentioned, we assume the stellar flux remains constant, and the planet is assumed to be dark.

    \textbf{Limb Darkening}
    \label{intro:limb-darkening}
    Stars are not uniform stellar disks. They appear brighter at the centre, and darker near the edge, or limb. For a given optical depth, the observer sees photons emitted by deeper, hotter, layers of the photosphere at the centre than at the limb. This effect is called \textit{limb darkening} \citep[LD,][]{schwarzschild_equilibrium_1906, eddington_internal_1926}, and it affects the shape of transits.
    
    \begin{figure}
        \centering
        \includegraphics[width=1\linewidth]{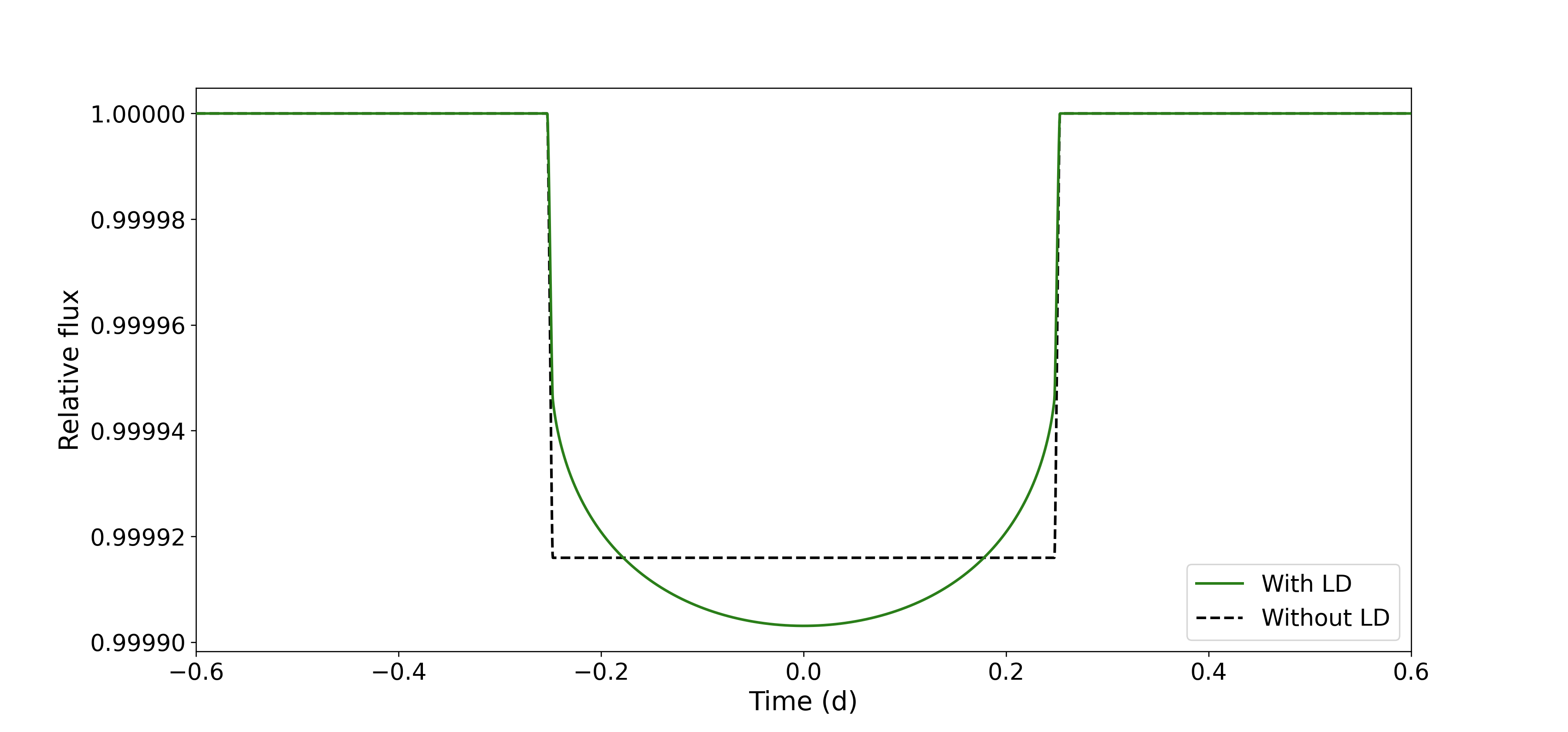}
        \caption{Simulated transits for a uniform and a quadratic limb darkened source \citep{Mandel2002}. Implemented through \texttt{Pytransit} \citep{Parviainen2015}}.
        \label{intro:fig:LDmodel}
    \end{figure}

    The transit is deeper at mid-transit as the planet obscures the brightest part of the stellar disk. Similarly, it is shallower near the limb. It is necessary to account for this effect to model transits accurately.
    
    Stellar intensity is typically parametrized as a function of $\mu =\cos\theta$,\footnote{Or equivalently $\mu = \sqrt{1-r^2}$, where $r$ is the normalized distance from the centre of the stellar disc.} where $\theta$ is the angle between the line of sight and the normal line to the stellar surface.
    Limb darkening has been parametrized through a variety of models aiming to reproduce the stellar intensity profile as a function of $\mu$ with a relatively small number of parameters, called limb-darkening coefficients. Notable examples of LD models include the linear law  
    \citep{milne_radiative_1921}, the quadratic law \citep{kopal_detailed_1950, Mandel2002}, non-linear \citep{claret_new_2000}, and the power-2 law \citep{hestroffer_centre_1997, claret_power-2_2022}. 

    The most commonly used LD law in exoplanet research is the quadratic law described by eq. \ref{intro:eq:LD}.
    
    \begin{equation}
        I(\mu)/I(1) = 1 - u_1(1-\mu)-u_2(1-\mu)^2 
        \label{intro:eq:LD}
    \end{equation}

    Where $I(1)$ is the stellar intensity at the center of the disc, and $u_1$ and $u_2$ are the limb-darkening coefficients, which depend on the spectral type and the observed passband. These values can be fixed to pre-computed, tabulated values, but this can introduce biases in the parameter estimates and lead to an underestimation of the uncertainties \citep{csizmadia_effect_2013, espinoza_limb_2015}.
    
    A more robust approach is to compute the limb-darkening coefficients from synthetic stellar spectra, using stellar atmosphere models \citep{Husser2013} together with the instrument bandpass and the stellar parameters (\teff, \logg, \feh). The uncertainties in the stellar parameters are propagated through to the limb-darkening coefficients, yielding realistic priors for the transit fit. However, stellar atmosphere models do not perfectly reproduce the observed intensity profiles \citep{csizmadia_effect_2013, espinoza_limb_2015}, and the resulting uncertainties on the coefficients are often underestimated. It is therefore advisable to inflate the uncertainties on the limb-darkening priors, or to allow the coefficients to float freely within the physically allowed parameter space during the fit.
    
    Three conditions must hold for the specific intensity profile (Eq. \ref{intro:eq:LD}) to be physically meaningful: The intensity must be positive everywhere, that is $I(\mu)\geq0$; The maximum intensity must be at the centre; The intensity must be decreasing from centre to limb.    
    These three linear inequalities in the ($u_1$, $u_2$) plane carve out a triangular region. The three boundary conditions define the three sides of the triangle, and physically allowed coefficients live strictly inside it.

    The limb darkening parameters $u_1$ and $u_2$ are thus often parametrized in terms of $q_1$ and $q_2$ (eq. \ref{intro:eq:q1}) called the \textit{triangular} quadratic limb darkening parameters \citep{Kipping2013}. 
    \begin{equation}
         q_1 = (u_1 + u_2)^2 ,\quad  q_2 = \frac{u_1}{2(u_1+u_2)}
         \label{intro:eq:q1}
    \end{equation}
    
    Sampling uniformly in $q_1, q_2 \in [0,1]$ is therefore equivalent to sampling over all physically plausible limb darkening profiles, and nothing else \citep{Kipping2013}.
    
    They can be converted by to $u_1,u_2$ with the relations shown in eq. \ref{intro:eq:q2u}.
    \begin{equation}
         u_1=2\sqrt{q_1}q_2 ,\quad  u_2=\sqrt{q_1}(1-2q_2)
         \label{intro:eq:q2u}
    \end{equation}

\section{Characterising exoplanets}    
    
    Confirming the existence of an exoplanet already requires some degree of characterisation: a radial velocity detection yields a minimum mass, and a transit detection yields a radius. Characterisation, in the broader sense, goes further: determining the mass, radius, density, and composition of the planet is essential to understand planetary formation, evolution, and the conditions for habitability.

    \subsection{System parameters from observations}
    
        An exoplanet is defined by its orbital and physical parameters: $P,\ a,\ i,\ b,\ e,\ \omega,$ \Rpl, and \Mpl. Astrometric measurements additionally provide the longitude of the ascending node $\Omega$, providing access to the full three-dimensional orbit \citep{perryman_exoplanet_2018}. In practice, most parameters are determined from a combination of photometric and radial velocity observations.
        
        From transit light curves, we can measure the orbital period $P$, the transit depth $\delta$ and the duration of the transit $T_{14}$. From prior knowledge of the stellar parameters, we can calculate the planetary radius \Rpl, the semi-major axis $a$, the impact parameter $b$, and the inclination of the orbit $i$ (see Sec. \ref{intro:suq:transitparams}).

        Radial velocities observations provide determine the orbital period $P$, the semi-amplitude $K$, the eccentricity of the orbit $e$, and the argument of periastron $\omega$. Combining there with the stellar mass \mstar, we can calculate the minimum planetary mass $M_p \sin i$. 
        Using the inclination $i$ determined from photometry, we can compute $M_p$, the true mass of the planet (see Sec. \ref{sec:radialvelocities}). 

    \subsection{Instellation}

        The temperature of a planet depends on the flux it receives from its host star. The closer the planet is to the star, the hotter it is.
        We can express this relation with a quantity called the equilibrium temperature, $T_\text{eq}$, corresponding to the temperature of the planet when the energy received from the host star equals the energy emitted by the planet from blackbody radiation (Eq. \ref{intro:eq:Teq}).
        \begin{equation}
            T_\text{eq}=\left( \frac{(1-A)\ F_\star}{4\, \sigma}\right)^{1/4}
            \label{intro:eq:Teq}
        \end{equation}
        Where $F_\star$ is the stellar flux received by the planet, $\sigma$ is the Stefan-Boltzmann constant and $A$ is the albedo, the fraction of energy reflected by the planet \citep{seager_exoplanet_2010}. 
        
        The equilibrium temperature, $T_{eq}$, if often used to assess whether a planet lies in the habitable zone of its host star, the region where liquid water could exist on the planetary surface \citep{kasting_habitable_1993, kopparapu_habitable_2013}.
        However, the albedo of a planet strongly depends on its atmospheric composition; the presence of clouds or even trace amounts of refractory elements can dramatically alter it \citep{pelletier_enriched_2026}, introducing substantial uncertainties into temperature-based planet classification. 
    
        Instead, a more robust approach is to use the instellation; the stellar flux received at the top of the planet's atmosphere, expressed in units of Earth's irradiation (Eq. \ref{intro:eq:instellation}) :
        
        \begin{equation}
            S_\text{eff} = \left( \frac{T_\text{eff}}{5778\ \text{K}}\right )^{4} \left(\frac{R_\star}{R_\odot} \right)^{2} \left(\frac{a}{1\ au}\right)^{-2} \frac{1}{\sqrt{1-e^2}}\ S_\oplus
            \label{intro:eq:instellation}
        \end{equation}

        Where \teff is the stellar effective temperature and $\mathrm{S}_\oplus$ the Earth's irradiation.

    \subsection{Bulk density}

        Is the exoplanet gaseous ? Is it rocky ? What is its composition ? Radius and mass alone are not enough to answer those questions. 
        
        We infer $\rho \propto M_p/R_p^3$, the planet bulk density, by combining \Rpl and \Mpl\footnote{Exoplanets are usually assumed to be spherical. This is not always the case. Recently, \citep{barros_detection_2022} detected the tidal deformation of WASP-103b.}. While it is a valuable comparison point between exoplanets, $\rho$ only expresses the average density of the exoplanet.
                
\begin{figure}
            \centering
            \includegraphics[width=0.9\linewidth]{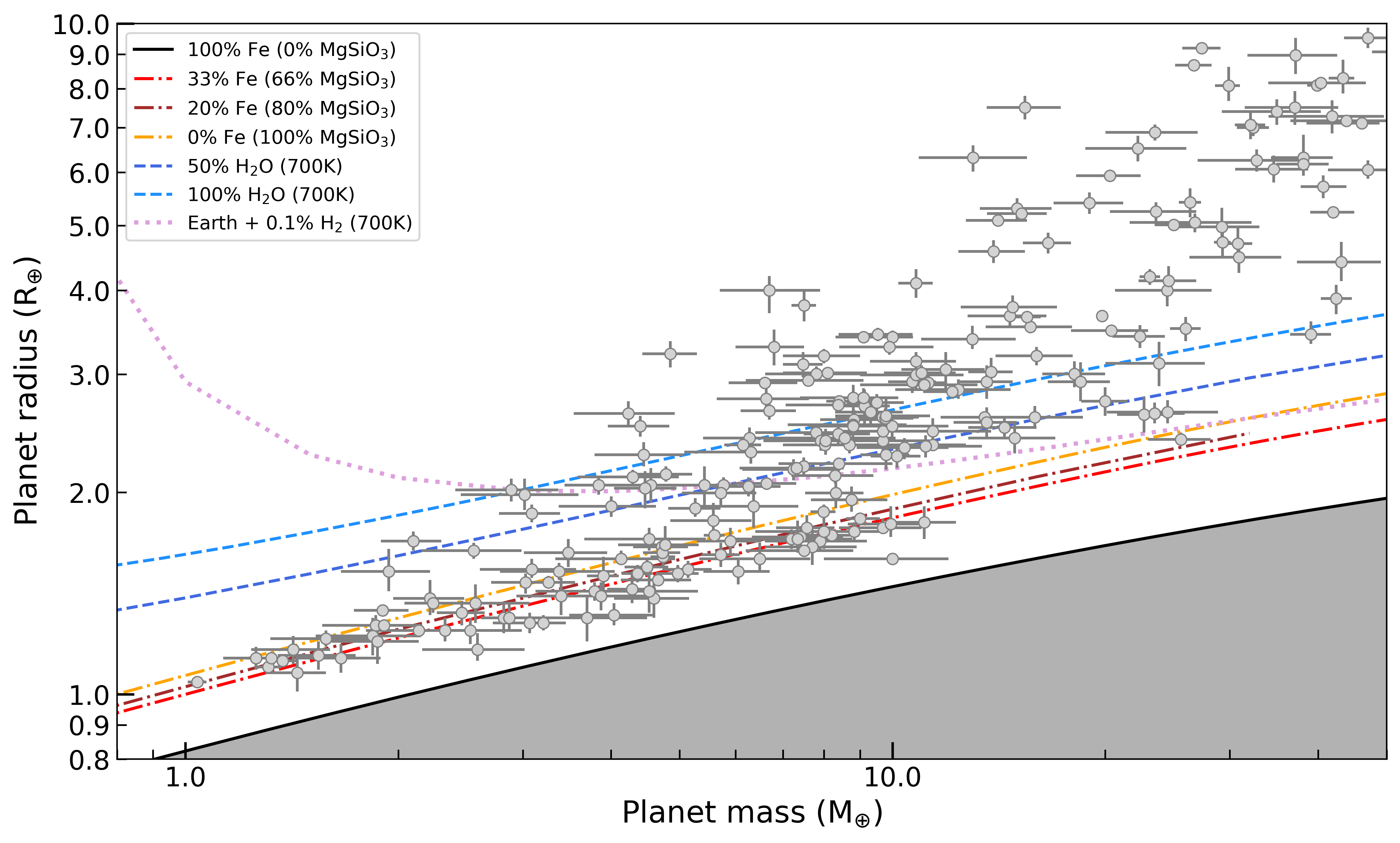}
            \caption{$M-R$ diagram for planets with precise mass and radius measurements from the PlanetS catalogue \citep{otegi_revisited_2020, parc_super-earths_2024}. Overplotted composition models are from \citep{Zeng2016} and \citep{zeng_growth_2019}}.
            \label{fig:m-r}
        \end{figure}

        We often use Mass--Radius ($M-R$) diagrams (Fig. \ref{fig:m-r}) to compare the exoplanet's parameters to computed interior models \citep{Sotin2007, parc_super-earths_2024}, and to study the distribution of mass and radius of known exoplanets, offering insights into their composition. However, multiple compositions can yield the same mean density for a planet.
        
        We can reduce the degeneracy of the problem by modelling the interior of the planet \citep{Dorn2015, Dorn2017}.
        Planets are typically represented as concentric layers: an iron or FeS core, a silicate mantle, a water or volatile layer, and an atmosphere \citep{Leleu2021, egger_unveiling_2024}.
        
        The composition of the star provides additional constraints, as the refractory element ratios (Si, Mg, Fe) of the planetary mantle are expected to reflect those of the host star \citep{pelletier_vanadium_2023, luque_resonant_2023}, though observations suggest that exoplanets are systematically iron-enriched relative to their hosts \citep{adibekyan_compositional_2021, adibekyan_linking_2024}. Even with these constraints, the volatile layer remains the dominant source of degeneracy: a thin H/He envelope and a water-rich layer can produce similar bulk densities, making atmospheric characterisation essential to distinguish between them \citep{rogers_conclusive_2023, haldemann_biceps_2024}.


\section{The quest for precision} 


    To detect exoplanets, we look for small variations in stellar light. However, the signal we observe is not purely astrophysical. Before being measured, the starlight goes through the Earth's atmosphere, and through the instrument. Each adding its signature to the data. The measured flux is given by eq. \ref{intro:eq:variations}. 

    \begin{equation}
        F_{\star,\,\mathrm{obs}}(\lambda,t) = F_{\star,\text{ space}} + \sigma_\mathrm{atm} + \sigma_\mathrm{ins}
        \label{intro:eq:variations}
    \end{equation}

    Where $F_{\star,\text{ space}}$ is the true astrophysical signal before entering the Earth's atmosphere, $\sigma_\mathrm{atm}$ are variations of the stellar flux caused by the Earth's atmosphere, and $\sigma_\mathrm{ins}$ is the instrumental precision. Atmospheric turbulence alone can induce photometric variations of several thousand ppm on short timescales \citep{young_photometric_1967}, orders of magnitude larger than the signal of a small transiting planet. Instrumental drifts in spectrographs can similarly reach several \ms without active stabilisation \citep{pepe_harps_2002}.

    Exoplanets are hard to detect. The signal they imprint on starlight is quite faint. The two main detection methods, radial velocities and transit photometry, were first theorized in the first half of the XXth century by \citet{belorizky_soleil_1938}. However, the precision required to detect a Jupiter-like planet was only achieved in the 1990s \citep{vogt_hires_1994, Baranne_ELODIE_1996}.

    The discovery of 51 Pegasi b did not happen by chance. The ELODIE spectrograph \citep{Baranne_ELODIE_1996} was designed to provide accurate radial velocities over long time spans to detect Jupiter-sized planets and brown dwarfs. The unexpected aspect of the discovery was the physical parameters of the exoplanet.
    
    Hot Jupiters dominated the demographics of exoplanets in the early years of the field. They induce radial velocity variations of several tens to hundreds of meters per second on their host stars, well within the reach of the 15 \ms precision of early exoplanet-capable instruments. Their occurrence rate of $\sim$1\% \citep{marcy_observed_2005, Mayor2011_Harps} and high transit probability ($P_\text{transit}\sim10\%$) motivated the creation of wide-field photometric surveys, searching for transiting exoplanets.
    
    Smaller planets, however, remained invisible. While a hot-Jupiter causes a signal of 1\% in photometry and 100 \ms in RV, we need to be able to detect a transit with a depth of $86\ \mathrm{ppm}$, and RV variations of $0.09$ \ms to detect an Earth-like planet around a Sun-like star. Pushing the characterization and detection limits need precise measurements. The quest for low-mass extrasolar planets required new instruments.
    
\begin{figure}
        \centering
        \includegraphics[width=\linewidth]{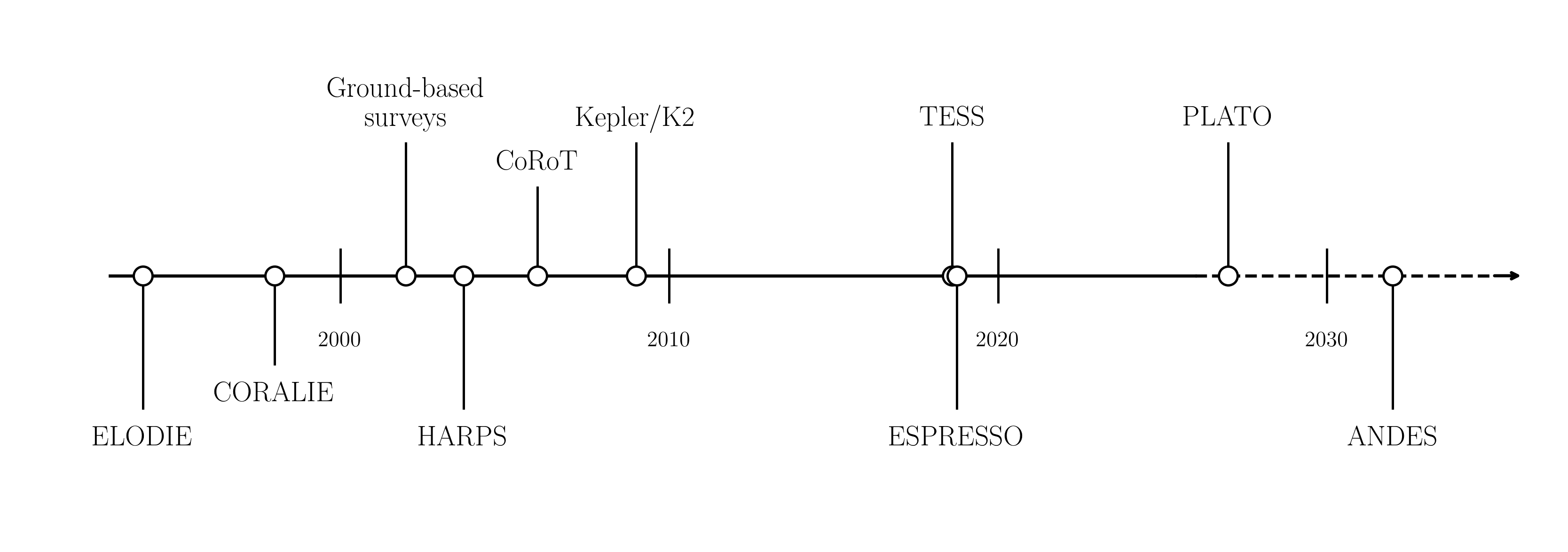}
        \caption{Timeline of key photometric missions (top) and european radial velocity spectrographs (bottom) used in exoplanet detection. Future is in dashed lines.}
        \label{fig:intro:timeline_ep}
    \end{figure}

    Instrumental innovations in radial velocities and transit photometry are closely intertwined. Presenting them in chronological order would therefore be confusing (fig. \ref{fig:intro:timeline_ep}). Instead, we will present some key advances by detection method instead.

    \subsection{Stable High-Resolution Spectrographs}
    
    \textbf{Photon noise}
    
    The fundamental precision limit for a spectrograph is photon noise (see Sect. \ref{intro:rv:photon}). It can be expressed as $\sigma_{\gamma\text{RV}}\propto S^{-0.5}\cdot \Lambda^{-0.5}\cdot R^{-1.5}$, where $S$ is the flux, $\Lambda$ the wavelength range and $R$ the spectral resolving power (Sect. \ref{intro:rv:photon}).
    
    This relation can be intuitively understood: To maximize the flux on the detector, we need to optimize the optical efficiency of the instrument and to use the biggest telescope possible. A wider wavelength range $\Lambda$ increases the amount of light entering the instrument and the number of spectral lines, which contain the information on radial velocity. A larger spectral resolution resolves the stellar absorption lines and reduces the wavelength spread per pixel.
    
    However, reaching photon noise is a technical challenge. 

    \textbf{Towards 1 m\,s$^{-1}$ precision...}

    A precision of $\sim$1~\ms is necessary to detect Neptune-like planets and super-Earths \citep{Mayor2011_Harps}. It corresponds to a $10^{-5}$~\r{A} wavelength shift in the visible, which amounts to $1/1000$ of a pixel at the detector level.

    \textbf{Instrumental errors}

    However, many effects can shift the position of the stellar spectrum. Changes in ambient temperature and pressure influence the refractive index of the air, altering the optical path. A temperature change of 0.01 K or a pressure change of 0.01 mbar are sufficient to induce a 1~\ms drift \citep{pepe_harps_2002}. Temperature variations cause the instrument itself to move, and the position of the image in the detector to change with time. 
    
    \textbf{Simultaneous calibration}

    Despite best efforts, it is impossible to avoid instrumental drifts at the millipixel level ($\sim10$~nm) \citep{pepe_harps_2002}. A simultaneous reference is often used to keep track of the drifts. Light is injected in the spectrograph using two fibres located as close to each other as possible; one carrying the light of the observed star, and the other the light from a spectral reference light. The wavelength solution is calibrated at the start of the night, and the subsequent drifts of the instrument are monitored, and corrected, by the shifts of the reference spectrum.
    The calibration source is usually a Thorium-argon (ThAr) hollow-cathode lamp, a white light fed through a stabilized Fabry-Pérot (FP) étalon, or a laser frequency comb (LFC) \citep{coffinet_new_2019, bouchy_recent_2026}. 

    \subsubsection{HARPS}
    \label{sec:HARPS}
    \begin{figure}[h]
        \centering
        \includegraphics[width=1\linewidth]{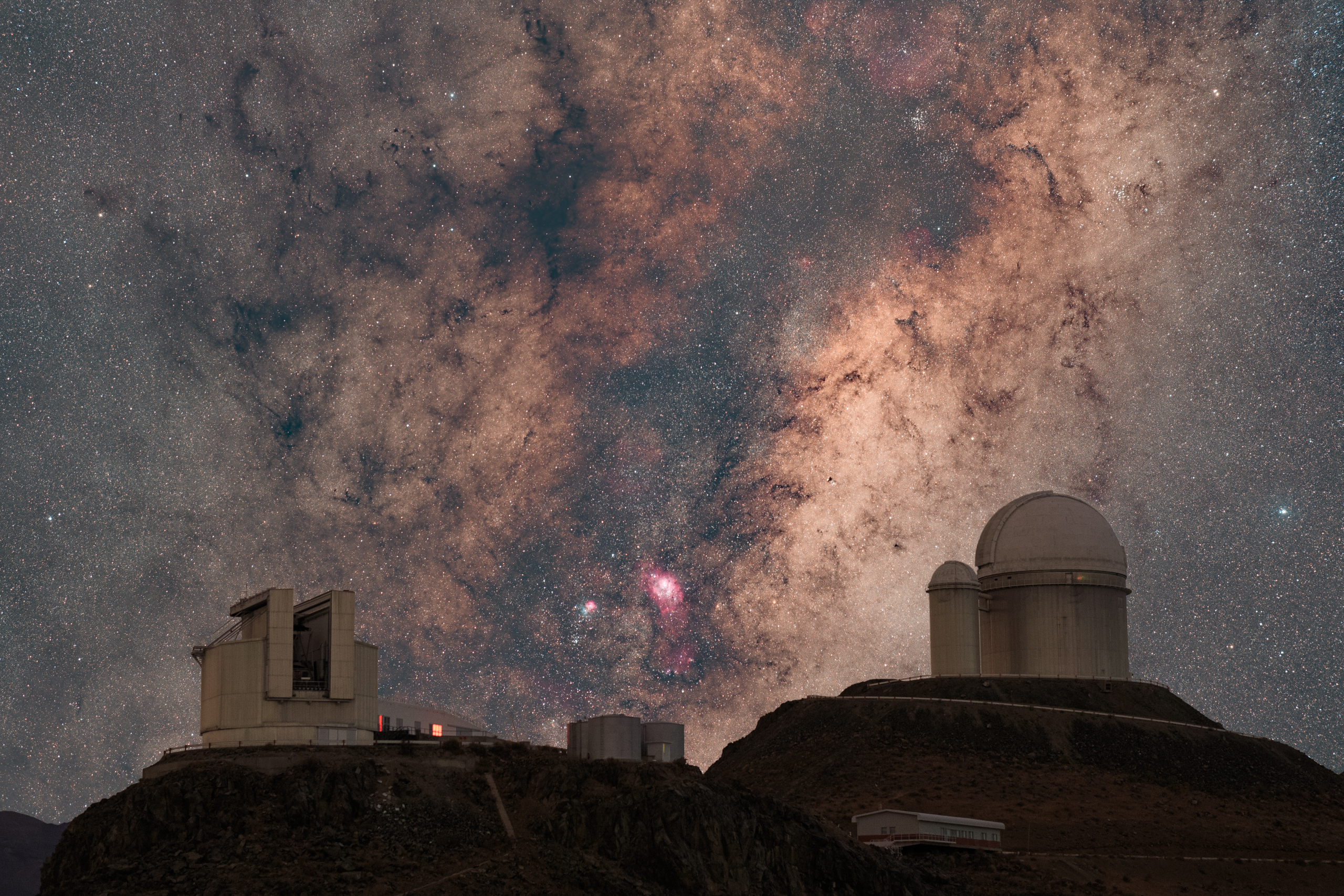}
        \caption{Left: New Technology Telescope. Right: ESO 3.6-meter telescope, home of the exoplanet hunting HARPS and NIRPS spectrographs. Picture: \href{https://joserodrigues.space}{José Rodrigues}. \href{https://apod.nasa.gov/apod/ap231201.html}{Astronomy Picture of the Day on December 1st, 2023.}}
        \label{fig:APOD:LaSilla}
    \end{figure}

    The High Accuracy Radial velocity Planet Searcher \citep[HARPS;][]{mayor_setting_2003} is a fibre-fed, cross-dispersed, high-resolution échelle spectrograph mounted on ESO's 3.6-meter telescope at La Silla Observatory, operating since October 2003 (Fig. \ref{fig:APOD:LaSilla}). 

    HARPS was designed and built by a consortium led by the Geneva Observatory (University of Geneva, PI: M.Mayor) and other Swiss and French institutions in collaboration with ESO\footnote{\url{https://www.eso.org/sci/facilities/lasilla/instruments/harps/team.html}}. It benefitted from the knowledge obtained with ELODIE and its improved sister, CORALIE \citep{queloz_coralie_2000, pepe_coralie_2002}.

    HARPS marked a turning point in instrumentation, as it was designed to maximize the intrinsic stability of the spectrograph. The spectrograph was built with no moving parts, the optical alignment being achieved by machining and shimming, using materials with high structural stability. To avoid differential effects between the science and the reference spectrum, the illumination of the fibre is stabilized using a double image scrambler.    
    
    HARPS covers the spectral range between 380 and 690~nm with a resolution of $R=115\,000$. It achieves long-term radial velocity precision at the 1~\ms level thanks to the instrument exceptional stability and the simultaneous calibration. The installation of octagonal fibres, in 2015, improved the precision of HARPS towards 0.5~\ms \citep{lo_curto_harps_2015}. In 2019, the ThAr calibration lamp was joined by a FR étalon and a LFC. In April 2023, HARPS was joined by the near-infrared spectrograph NIRPS \citep{bouchy_nirps_2025}.

    HARPS transformed the exoplanet field. It changed how high precision spectrographs are designed and led to multiple remarkable results. The discovery of $\mu$ Ara c \citep{Santos_2004_muAra} during an intensive asteroseismology campaign, marked the start of the super-Earth era. The detection $\mu$ Ara c, along with 55 Cnc e \citep{McArthur_55Cnce_2004}, were the first sub-Neptunes to be discovered. 

    Early results also established that low-mass planets are common around solar-type stars \citep{Lovis2009_occurence}, a finding later supported by robust occurrence rate estimates and population statistics \citep{Mayor2011_Harps, bonfils_harps_2013}. HARPS further revealed the architecture of complex multi-planet systems, such as HD~10180, hosting 7 planets \citep{Lovis_harps_2011_HD10180}.
    
    The high spectral resolution of HARPS also enabled precise determination of stellar atmospheric parameters, contributing to the study of the star-planet connection \citep{sousa_spectroscopic_2008, adibekyan_exploring_2012}. 
    Its high spectral fidelity also allowed the characterization of exoplanet atmospheres \citep{wyttenbach_spectrally_2015,wyttenbach_hot_2017, mounzer_hot_2022}. 
    HARPS was also responsible for the detection of Proxima~b \citep{anglada-escude_terrestrial_2016}, a terrestrial planet with a minimum mass of only 1.3~\Mearth in the habitable zone of Proxima Centauri, the closest star to the Sun.
    
    In the domain of transiting planets, HARPS provided the first solid evidence for a rocky exoplanet through the characterisation of CoRoT-7b \citep{queloz_corot-7_2009}, a result that required careful modelling of stellar activity \citep{Barros2014, Haywood2014Corot7b, Faria2016}. HARPS was also used to measure the mass of LHS 1140b, one of the few potentially habitable exoplanets with a determined mass and radius \citep{dittmann_temperate_2017}.
    


    \textbf{\ldots and beyond}
    
    \subsubsection{ESPRESSO}
    \label{sec:ESPRESSO}

        The Echelle SPectrograph for Rocky Exoplanets and Stable Spectroscopic Observations (ESPRESSO; \citet{Pepe_espresso_vlt_2021}) is a fibre-fed, cross dispersed, ultra-stable, high-resolution spectrograph installed at the combined coudé focus at the Very Large Telescope (VLT) in ESO's Paranal Observatory, in Chile. The VLT is composed of four 8.2m telescopes called unit telescopes (UT). ESPRESSO can observe using light from any of the units (1-UT) or from the four telescopes simultaneously (4-UT), gathering as much light as a 16m telescope.
        It was designed and built by a European consortium with contributions from Swizerland, Portugal, Italy, and Spain, in collaboration with ESO\footnote{\url{https://www.eso.org/sci/facilities/paranal/instruments/espresso/overview.html}}.
        
        ESPRESSO is an improved version of HARPS on an 8.2 m telescope, aiming to reach an RV precision of 10\cms to detect Earth-sized exoplanets. It bridges the gap between 4m-class telescopes and the future Extremely Large Telescope (ELT), for which the need of an ultra-high-precision spectrograph had already been identified \citep{molaro_exploring_2006, pasquini_espresso_2009}.
        Furthermore, space-based transit searches such as \kepler, \ktwo,  or the - at the time - upcoming TESS mission identify thousands of promising transiting candidates, which need RV follow-up observations to be confirmed, and to measure their mass.
        
        The spectrograph covers the spectral range from 378.2 to 788.7 nm with a resolution of $R\sim140'000$ (HR; 1" fibre) or $190'000$ (UHR; 0.5" fibre) for 1-UT depending on the configuration, or $70'000$ (MR) for 4-UT. 
        ESPRESSO uses two fibres for observations, one for the science target (fibre A) and the second for either the sky or simultaneous calibration (fibre B). 
        The reference is achieved by combining a ThAr lamp, for accuracy, and a FP, for precision. An LFC is also available, but seldom used due to limited spectral coverage and reliability issues. 
        We refer to \citet{pepe_espresso_2014, megevand_espresso_2014, baldini_integration_2016, calderone_technical_2016, calderone_espresso_2018, gonzalez_hernandez_espresso_2018} and \citet{Pepe_espresso_vlt_2021} for a complete description of the instrument and its subsystems.

        ESPRESSO achieves an RV precision better than 25 cm/s during a single night \citep{Pepe_espresso_vlt_2021} and better than 45 cm/s over 3.5 years \citep{figueira_comprehensive_2025}. It is ideally suited to precisely determine the mass of small exoplanets.

        ESPRESSO's first light was on the 27$^{ \text{th}}$ November 2017. It officially started operations on the 1$^{ \text{st}}$ October 2018, 15 years after HARPS.
        ESO granted 273 nights of Guaranteed Time Observations (GTO) over four years to the ESPRESSO consortium, in exchange for funding and building the instrument. 
        The consortium dedicated 80\% of the GTO to search and characterise exoplanets, 10\% to study the possible variability of fundamental physical constants, and 10\% for "other science cases of interest".
        The GTO program was divided in Working Groups (WGs), dedicated to specific science cases.
        The WG1 was dedicated to a blind RV search of planets around bright, nearby stars. Thanks to the exquisite precision of ESPRESSO, Proxima Cen b was quickly confirmed \citep{suarez_mascareno_revisiting_2020}. Further observations improved its mass determination, and led to the detection of Proxima~d \citep{Faria2022_proxima}, a candidate planet recently confirmed with NIRPS \citep{suarez_mascareno_diving_2025}.
        The WG2 aimed to characterise the atmosphere of known exoplanets through transmission spectroscopy. 
        WG3 was dedicated to the follow-up of transiting exoplanet candidates detected by K2 and TESS.
        Finally, the WG4 was dedicated to the study of fundamental constants. These subprograms are described in detail in Sect. 5.1 of  \citet{Pepe_espresso_vlt_2021}.

        \textbf{ESPRESSO WG3 - RV follow-up of K2 and TESS transiting planets}

        During my thesis, I had the chance to be part of the WG3, taking part in the target selection and their analysis. The two main goals of the WG3 are the confirmation and characterisation of small transiting exoplanets, and probing the rocky-to-gaseous transition (Sect. \ref{intro:radius-valley}).
        The ESPRESSO GTO WG3 capitalized on the bright targets from K2 and the TESS missions. 
        The sample was initially selected from K2 or TESS confirmed or validated planet candidates with $R_{p}<2\, \mathrm{R}_\oplus$ with no precise mass measurement available, orbiting bright ($V\leq 14.5$) stars. The radius criterion was relaxed to $R_{p}<4\, \mathrm{R}_\oplus$ for planets in the 50-200 $S_\oplus$ instellation range, where sub-Neptunes and rocky super-Earths coexist \citep{Fulton2017}. 
        The WG3 sub-program led to the detection of 64 planets in 29 systems, with some more planets yet to be published.
        Combining photometry and high-precision RV allowed the detection of faint signals such as TOI-174 d, e, and f (Sect. \ref{sec:TOI-174}) with an RV semi-amplitude below 30 \cms \citep{Barros2022_TOI-174}.
        For a full overview of the WG3, we refer to \citet{hobson_small_2026} and references therein.

    

    \subsection{Photometry}   
    \label{sec:intro:precision:photometry}

    As for RV, the fundamental limit of precision photometry is photon noise, arising from the discrete nature of light. It is unavoidable. If $N$ photons are detected, the photon noise is $\sqrt{N}$. To improve precision, we need more photons, i.e. bigger telescopes\footnote{Assuming the same location, exposure time, bandpass, optical throughput, and detector efficiency.}.
        
        \subsubsection{From the ground\ldots{}}
        \label{intro:ground-based-photometry}
        
        Big transiting exoplanets can be detected from the ground with relative ease. \citet{Charbonneau2000_HD209458} used a 200mm telescope to detect the transit of the hot-Jupiter HD209458 b. 

        This opportunity motivated the creation of multiple large-scale photometric surveys. The general strategy is to combine multiple off-the-shelf instruments to monitor the brightness of stars over a wide field of view at a short cadence.
        Notable examples include: the Hungarian Automated Telescope \citep[HAT,][]{bakos_system_2002}; the Trans-Atlantic Exoplanet Survey \citep[TrES,][]{alonso_tres-1_2004};  the Wide Angle Search for Planets \citep[WASP,][]{pollacco_wasp_2006}; the Kilodegree Extremely Little Telescope \citep[KELT,][]{pepper_kilodegree_2007}; and HAT-South \citep{bakos_hatsouth_2013}. 
        
        For ground-based photometry, most flux variations come from the atmosphere. At short timescales, atmospheric turbulence causes variations that can be seen with the naked-eye; the so-called "twinkle" of the stars. This scintillation is caused by the variation of refractive index of the air \citep{young_photometric_1967}. 
        Other atmospheric factors can induce short term fluctuations in the stellar flux, such as changes in humidity, wind, temperature, clouds, dust, airglow or even light pollution.      

        Astronomers account for these effects by dividing the flux of the target star by the flux of nearby reference stars \citep{everett_technique_2001}. This method is called \textit{differential photometry}. It corrects for most systematics affecting both the target and reference (stable) stars. However, residual systematics still remain. They often correlate with airmass, seeing or background flux of the observations.

        The dominant noise source for bright targets from the ground is atmospheric scintillation, caused by refractive index fluctuations in the upper atmosphere \citep{young_photometric_1967, osborn_atmospheric_2015}. Its amplitude scales with telescope aperture $D$, exposure time $t$, and airmass. For a 2-metre telescope at a good site with a 30-second exposure near zenith, scintillation contributes $\sim$800~ppm of photometric noise \citep{osborn_conjugate-plane_2011}, already an order of magnitude larger than the 84~ppm transit depth of an Earth-sized planet around a Sun-like star. Differential photometry reduces but does not eliminate this noise floor, as scintillation affects the target and reference stars differently depending on their angular separation. Ground-based surveys are therefore effectively limited to transit depths of a few mmag, corresponding to planets of roughly Jupiter size or larger \citep{pollacco_wasp_2006, bakos_hatsouth_2013}.
        Ground-based surveys face other operational challenges. Daylight and adverse weather conditions restrict observation windows, often preventing complete coverage of long-duration transits and introducing gaps in monitoring baselines. The probability of catching a transit decreases with orbital period, and longer-period planets produce fewer transits per year, making them easy to miss during gaps in coverage. As a result, none of the three most productive ground-based transit surveys (WASP, HAT, and KELT) detected a transiting planet with an orbital period longer than 20~days \citep{yao_precovery_2019}. Taken together, these constraints confined ground-based photometric surveys almost exclusively to hot Jupiters on short-period orbits, motivating the development of space-based observatories free from atmospheric noise.
        
        \subsubsection{\ldots{} to space}
        \label{intro:space-based-photometry}
        
        Space-based instruments are not affected by the Earth's atmosphere. However, they are not immune to instrumental systematics. 
        These can come from pointing variations of the telescope, temperature-induced focus-shift, stray light from the Earth, the Moon, and even contamination by other satellites \citep{billot_-situ_2024}.
        
        CoRoT, the Convection Rotation Transits \citep{auvergne_corot_2009}, was the first space mission dedicated to exoplanet research. It was launched in 2006 and detected 35 exoplanets  in 7 years of operations, including CoRoT-7b \citep{leger_transiting_2009}, the first transiting super-Earth.

\subsubsection*{Kepler/K2}

\begin{figure}[h]
        \centering
        \includegraphics[width=\linewidth]{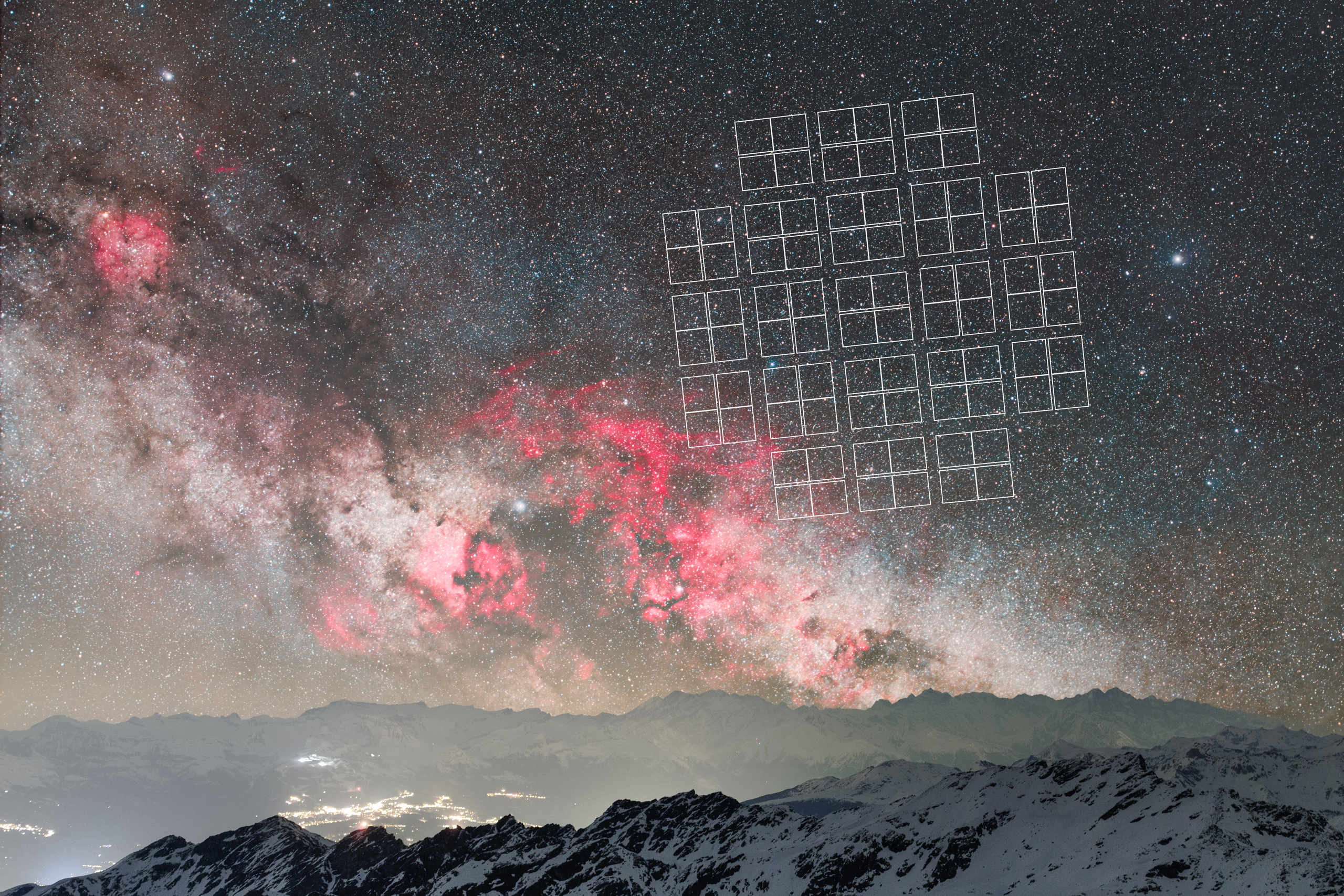}
        \caption{The Kepler field lies at the border between Cygnus and Lyra. White lines represent the borders of the CCDs. Picture: \href{https://joserodrigues.space}{José Rodrigues}.}
        \label{fig:keplerfield}
    \end{figure}

    Launched in March 2009, the \kepler mission \citep{Borucki_2010_Kepler} revolutionized exoplanet science. The spacecraft was a 0.95-metre Schmidt telescope equipped with 42 CCDs covering a 116~deg$^2$ field of view. The primary scientific goal was to detect Earth-like planets around Sun-like stars and measure their occurrence rate in the Galaxy. To achieve this, \kepler needed to observe a particular region of the sky for multiple years, to detect consecutive transits and confirm the periodicity of planet candidates. \kepler therefore observed a fixed field at the border between the Cygnus and the Lyra constellation for nearly four years (Fig. \ref{fig:keplerfield}). 

    \kepler observed approximately $150\,000$ stars continuously from 2009 until August 2013, when two of its four reaction wheels failed. The mission achieved photometric precision of tens of parts per million, enabling the detection of Earth-sized planets transiting Sun-like stars. The shallowest confirmed transit detected by \kepler is that of Kepler-37b at 11.9~ppm \citep{barclay_sub-mercury-sized_2013}, a sub-Mercury-sized planet smaller than Earth's Moon. Other notable discoveries include Kepler-11 \citep{lissauer_closely_2011}, the first compact multi-planet system with six transiting planets; Kepler-22b \citep{borucki_kepler-22b_2012}, the first planet in the habitable zone of a Sun-like star; and Kepler-186f \citep{quintana_earth-sized_2014}, the first Earth-sized planet in the habitable zone of a cool star. However, no Earth analogue was detected.
    
    \kepler's legacy extends far beyond individual discoveries. The mission detected $2\,783$ confirmed exoplanets, with $1\,979$ candidates yet to be confirmed.
    \kepler transformed our understanding of exoplanet demographics. Small planets are remarkably common: approximately 50\% of Sun-like stars host at least one planet with a radius between 1 and 4~$\mathrm{R}_\oplus$ and orbital periods shorter than 100 days \citep{petigura_prevalence_2013}, confirming earlier results from RV surveys \citep{Mayor2011_Harps}.
    \kepler data also revealed the radius valley \citep{Fulton2017, Fulton2018}, a gap in the planet radius distribution around 1.5--2~$\mathrm{R}_\oplus$ which provides crucial constraints on atmospheric evolution and planet formation (Sect.~\ref{intro:radius-valley}).
    
\begin{figure}
        \centering
        \includegraphics[width=0.9\linewidth]{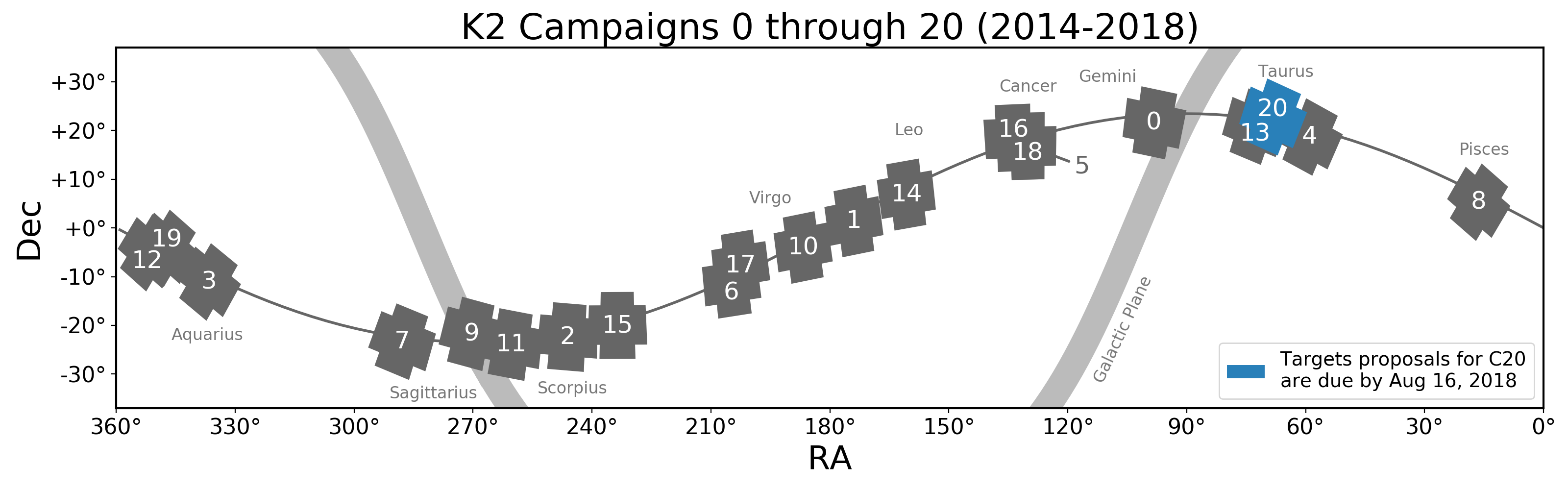}
        \caption{K2 fields of view for all 20 campaigns. Image from \url{https://archive.stsci.edu/k2/ffi_display.php}}
        \label{fig:K2-fields}
    \end{figure}

    After the reaction wheel failure in August 2013, the mission was repurposed as K2 \citep{Howell_2014_K2}. Using the Sun's radiation pressure as a third "reaction wheel," K2 observed multiple fields along the ecliptic plane for approximately 80 days each (Fig. \ref{fig:K2-fields}). K2 discovered $549$ confirmed planets from $1\,525$ candidates, targeting brighter stars in more accessible fields that facilitated ground-based follow-up observations \citep{Barros2016K2, lillo-box_masses_2020, FAP2022MNRAS.509.1075C}. 

    A significant limitation of both \kepler and K2 is that many observed stars are too faint for precise radial velocity follow-up, resulting in large numbers of planets without mass measurements. Instead, their planetary nature is established through statistical validation studies \citep{torres_modeling_2011, everett_high-resolution_2015, coughlin_planetary_2016} rather than dynamical confirmation.

\subsubsection*{TESS}
\label{intro:TESS}

    The Transiting Exoplanet Survey Satellite (TESS) represents NASA's next generation exoplanet survey mission, succeeding \kepler \citep{Ricker_2015_TESS}.
    
    One of the main results from Kepler was to find that small planets ($1\,\mathrm{R}_\oplus < R_\text{p} < 4\,\mathrm{R}_\oplus$) are plentiful, despite having no counterpart in our Solar System. However, relatively little was known about those planets as the majority of \kepler hosts are too faint for precise RV follow-up studies. 
    
    Unlike \kepler, the main objective of TESS is not statistical completeness. Instead, its goal is to discover more than $50$ transiting planets with $R<4~\mathrm{R}_\oplus$ with host stars bright enough for spectroscopic follow-up. This different scientific goal guided the observing strategy of the mission. Instead of observing a single fixed field of relatively faint stars, TESS was designed as an all-sky survey.

    Launched in April 2018, TESS employs four wide-field cameras to observe the sky \citep{sullivan2015, sullivan2017}. It focuses on bright, nearby stars, amenable to precise radial velocity follow-up with ground-based spectrographs \citep{Barclay2018_tess}.
    The aperture size of each TESS camera is 10 cm, chosen to ensure sufficient precision to detect super-Earths. The bandpass ranges from 600 to 1000 nm. The shift towards the red (with respect to \kepler) aims to increase the precision for small M-dwarfs. TESS can reach a 200 ppm photometric precision for a star with an apparent magnitude of 10 in the $I_C$-band in 1 hour, with a systematic noise below 60 ppm per hour \citep{Guerrero2021_tess}.

\begin{figure}
        \centering
        \includegraphics[width=\linewidth]{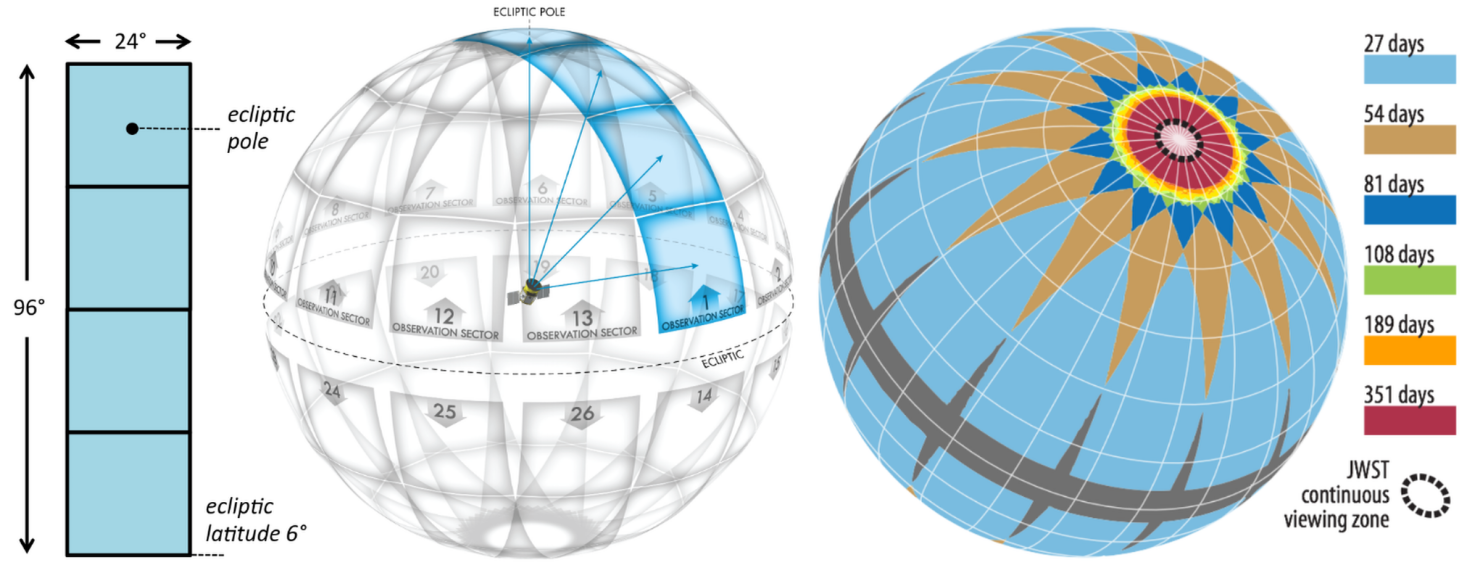}
        \caption{\textit{Left.} Field of view of the four TESS cameras. \textit{Middle.} TESS sectors projected onto the celestial sphere, 13 per hemisphere. \textit{Right.} Duration of observations on the celestial sphere in one cycle, accounting for overlaps between sectors.  The the ecliptic poles (dashed black circle) are a continuous viewing zone which JWST will be able to observe at any time From \citet{Ricker_2015_TESS} }
        \label{fig:TESS_FoV}
    \end{figure}

    TESS divides the sky into \textit{sectors}, each covering a field of view of $24^\circ \times  96^\circ$ and observed for approximately 27.4~days \citep{Ricker_2015_TESS}. An observation orbit lasts $\sim13.7$~days, after which the data is downlinked, leaving a gap in the data. After two orbits, the satellite rotates towards the East and starts observing the next sector, slightly overlapping with the previous one (Fig. \ref{fig:TESS_FoV}). 
    TESS methodically surveyed the southern ecliptic hemisphere in its first year before transitioning to the northern ecliptic hemisphere in the second year \citep{sullivan2015}. The observing strategy has evolved through its extended missions, alternating between hemispheres while systematically filling in previously unobserved regions near the ecliptic plane \citep{Guerrero2021_tess, Kunimoto2022_tess}. Over the two-year prime mission, approximately 75\% of the sky was covered by at least one sector, with a further 15\% observed in the overlap regions between adjacent sectors \citep{Barclay2018_tess}. By the end of the second extended mission, coverage reached at least 95\% of the sky \citep{Guerrero2021_tess}. Following the success of its initial two-year survey, the mission has received multiple extensions, securing operations through at least July 2026\footnote{\url{https://tess.mit.edu/tess-year-8-observations/}} \citep{Fausnaugh2021}.
    
    The continuous viewing zones (CVZs) near the ecliptic poles, where sectors overlap, provide extended temporal baseline observations up to 351 days \citep{Huang2018_tess}. This overlapping design proves particularly advantageous for detecting longer-period planets and characterizing stellar variability on extended timescales \citep{Barclay2018_tess}. 

    TESS takes exposures at a 2-second cadence. These observations are used for guiding and are not sent to the ground. Instead, they are stacked on-board the spacecraft to create different data products that are downlinked: Full Frame Images (FFIs) covering entire cameras, and pixel cutouts around pre-selected short-cadence targets (postage stamps). 
    
    TESS observations are processed by the Science Processing Operation Center (SPOC) \citep{Jenkins2016_SPOC} at NASA Ames Research Center into Target Pixel Files (TPFs) and then into light curves.
    TPFs are a time series of cut out "postage stamps" images centred around a single target star. The photometric aperture is automatically selected to maximize signal-to-noise ratio \citep{Bryson2010, Smith2020}, and Simple Aperture Photometry (SAP) is extracted. SAP is then processed using the Presearch Data Conditioning (PDC) algorithm, which removes systematics common to all stars on a given CCD \citep{PDCSAP2012, PDCSAP2012II, PDCSAP2014} and corrects for contamination.

    All TESS data are publicly available through the Mikulski Archive for Space Telescopes (MAST)\footnote{\url{https://mast.stsci.edu/portal/Mashup/Clients/Mast/Portal.html}}.  The FFI cadence was 30 minutes during the prime mission (Cycles 1 and 2), subsequently improved to 10 minutes (Cycles 3 and 4), and then 200 seconds (Cycles 5+). TPFs and their photometry are released with 2-minute cadence, with 20-second cadence available for selected bright asteroseismology targets \citep{Fausnaugh2021}.

    The Transiting Planet Search (TPS) algorithm identifies Threshold Crossing Events (TCEs) by characterizing the power spectral density of observation noise and estimating the likelihood of transit-like signals over a wide range of trial transit durations and orbital periods \citep{jenkins_impact_2002, jenkins_kepler_2020}. TCEs passing automated vetting become TESS Objects of Interest (TOIs), which are then subject to community scrutiny and follow-up observations to confirm their planetary nature. As of February 2026, TESS has discovered over $7\, 700$ TOIs, with more than 750 confirmed planets.




\section{Exoplanet Populations}
\label{intro:exopop}

    In three decades of exploration, astronomers have discovered more than $6\,100$ exoplanets, most without a counterpart in the Solar System. The large sample size now permits statistical analysis at the population level, while individual systems are better characterized thanks to the increased instrumental precision.
    
    The distribution of exoplanets in radius and mass, their occurrence rates, and how these parameters correlate with host star properties\footnote{After accounting for observational biases}, are the signature of their formation and evolution processes \citep{mordasini_planet_2024, parc_super-earths_2024}.
    Exoplanets are remarkably diverse and common; FGK stars host, on average, 1--2 planets with a radius 0.5-16 \Rearth at an orbital period below 400 days \citep{kunimoto_searching_2020, dattilo_unified_2023}. M dwarfs host 2--3 \citep{Dressing2015}.
    
    \begin{figure}
        \centering
        \includegraphics[width=\linewidth]{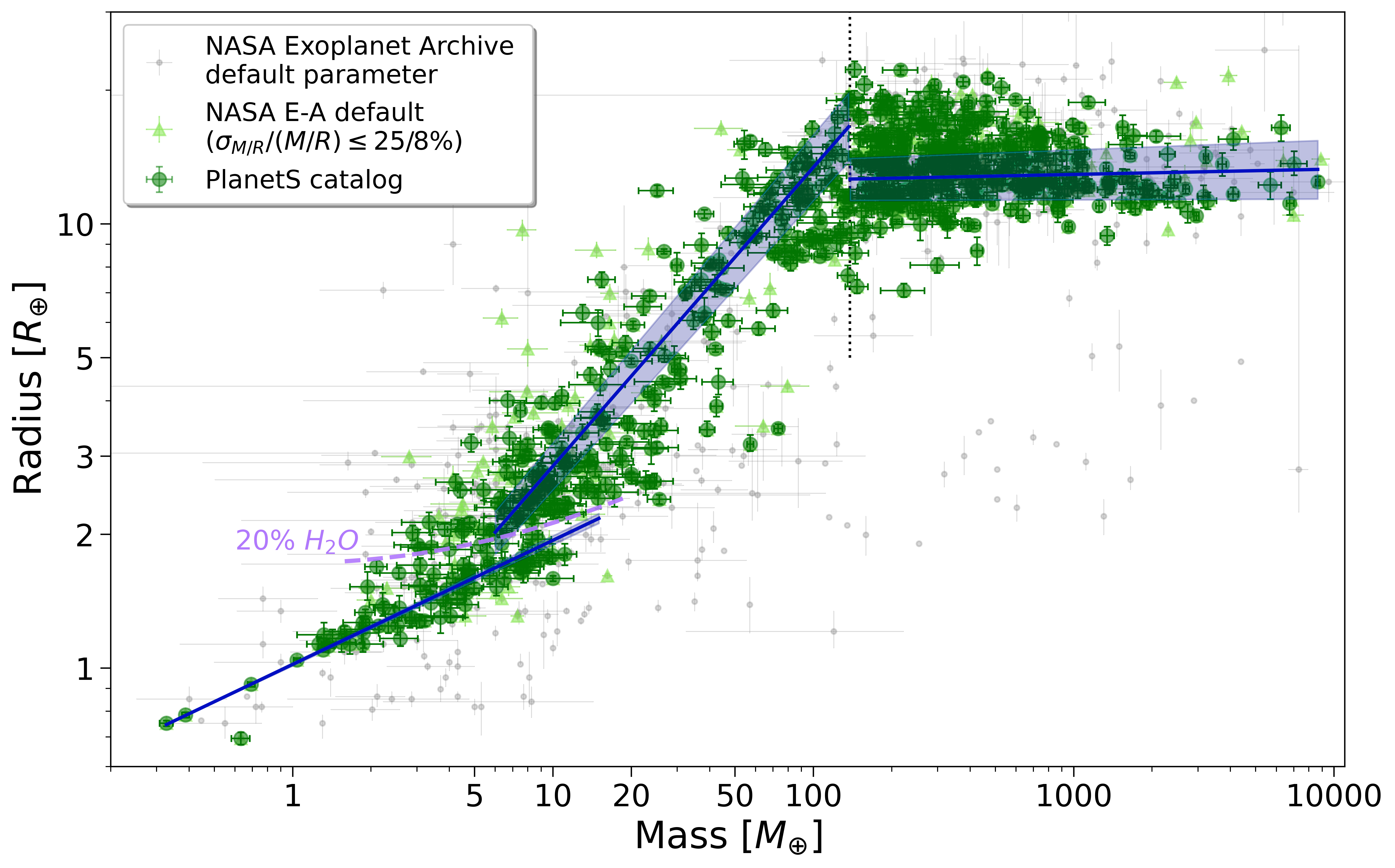}
        \caption{Mass-radius diagram of known exoplanets, with planets having the most precise parameter measurements shown in dark green. Adapted from \citet{parc_super-earths_2024}.}
        \label{fig:mr-planetS}
    \end{figure}

    Exoplanets can be classified depending on their size, mass, orbital parameters, and composition.
    There are three main size-based populations of exoplanets : small planets (super-Earths and sub-Neptunes), intermediate planets (Neptunes and sub-Saturns), and gas giants (Jupiters and super-Jupiters).

    Statistical studies of the mass-radius relationship identify three main exoplanet regimes (Fig.~\ref{fig:mr-planetS}) \citep{parc_super-earths_2024}. The breaks between regimes correspond to changes in composition, highlighting different formation and evolution processes. They correspond to rocky exoplanets, Neptunes, and gas giants. 
    These classifications are not exhaustive. As our understanding of exoplanet composition grows, new subpopulations continue to emerge.

\subsection{Gas Giants}

    Gas giants are the largest class of exoplanets, they are typically larger than Saturn, with radii \Rpl > 10 \Rearth and masses from 95\Mearth to $4\,100~\mathrm{M}_\oplus$ \footnote{$4\,100~\mathrm{M}_\oplus \approx 13~\mathrm{M}_\mathrm{J}$, the deuterium burning limit.}\citep{helled_mass_2023}. 
    They are mostly composed of a primordial hydrogen and helium envelope (H-He), similar to Jupiter and Saturn.
    
    The first exoplanet discovered, 51 Peg b \citep{MayorQueloz1995}, is a gas giant. It orbits its star in 4.2 days, it is a hot-Jupiter, a subclass of giant planets with no counterpart in the Solar System. As they orbit close to their star, they commonly reach equilibrium temperatures above 1000~K. Some, called ultra-hot Jupiters, reach equilibrium temperatures above 2000K \citep[e.g. WASP-76b,][]{west_three_2016}. For example, KELT-9b is hotter than 4000~K, making it as hot as a K-type star \citep{gaudi_giant_2017}.
    
    These close-in, giant planets are the easiest to detect despite their low occurrence rate; $0.4-1.2\%$ around Solar-type stars \citep{Mayor2011_Harps, Fressin_2013_FalsePositives, santerne_sophie_2016} and $~\sim0.3\%$ around M stars. Hot Jupiters dominated the landscape of exoplanets in the early years of the field \citep{charbonneau_detection_2002, queloz_coralie_2000, santos_coralie_2000, pepe_coralie_2002, bouchy_elodie_2005}. They are prime targets for transmission spectroscopy. Their large radii and inflated atmospheres produce deep transits and large atmospheric scale heights, maximising the amplitude of the transmission signal \citep{seager_theoretical_2000}. Their short orbital periods also allow many transits to be observed within a single observing season, facilitating signal co-addition. Many atomic and molecular species have been identified in them \citep{charbonneau_detection_2002, snellen_ground-based_2008, wyttenbach_spectrally_2015, mounzer_hot_2022, pelletier_vanadium_2023, vaulato_atmospheric_2025, pelletier_enriched_2026}.

    The two main formation theories for giant planets are core accretion and gravitational instability. In core accretion, a rocky proto-planet forms first through planetesimal accumulation, then, once the core exceeds a critical mass threshold of $\sim10~\mathrm{M}_\oplus$ , it rapidly accretes gas from the protoplanetary disk \citep{pollack_formation_1996, rafikov_atmospheres_2006, chabrier_giant_2014}.
    In gravitational instability, giant planets form directly from gravitational collapse of dense regions in the disk, bypassing the solid core phase \citep{boss_giant_1997, durisen_gravitational_2007}. For a complete review, we refer to \citet{ikoma_formation_2025} and references therein.
    
    Giant planets are more common around metal-rich stars \citep{santos_metal-rich_2001, santos_spectroscopic_2004}. As metallicity serves as a proxy for the protoplanetary disk's dust-to-gas ratio in the disk \citep{mordasini_characterization_2012}, this is often interpreted as evidence favouring core accretion.
    
    Gas giants can be separated into hot and cold according to their period; These two populations exhibit distinct characteristics. Cold Jupiters are more common; with occurrences around $\sim15\%$ \citep{Mayor2011_Harps} and up to $\sim40\%$ around stars hosting inner super-Earths \citep{bryan_excess_2019}. Cold Jupiters are comparatively more frequent around metal-poor stars than their warmer counterparts. However, despite some metal-poor stars harbouring cold-Jupiters, both populations are metal-rich compared with field stars \citep{Sousa_SweetCat2_2021}.

\subsection{Neptunes}

    Intermediate-sized planets (2~\Rearth < \Rpl < 10~\Rearth) show diverse compositions, consisting of both H-He envelopes and heavier elements. The two ice giants in our Solar System, Uranus and Neptune, both have H-He envelopes comprising $\sim10$--$20\,\%$ of their total mass \citep{helled_interiors_2020}, with the remainder consisting of water, ammonia, and methane ices \citep{morf_icy_2025}. For exo-Neptunes, however, the ratio between H-He and volatiles can vary significantly depending on formation conditions, resulting in a broad range of densities and radii.
    
    This population is underrepresented in exoplanet research, as Neptunes were beyond the detection capabilities of most early instruments. The first large-scale detections came with \kepler, whose precision enabled the discovery of numerous sub-Neptunes and super-Earths \citep{Borucki_2010_Kepler}. However, initial research efforts primarily focused on the smaller planets in these discoveries, leaving intermediate-sized planets as "forgotten planets" in the exoplanet landscape.

    The occurrence rate of intermediate-sized planets shows a moderate dependence on stellar metallicity. \citet{Petigura_2018} found that the occurrence of warm sub-Neptunes ($R_p = 1.7$--$4.0$~\Rearth) roughly doubles over the metallicity interval $-0.4$ to $+0.4$~dex, whereas the occurrence of warm super-Earths is essentially independent of metallicity over the same range. This positive but weaker-than-giant-planet correlation with metallicity is broadly consistent with a core accretion origin, but suggests that intermediate-sized planets can form across a wider range of disk conditions than gas giants (for an extensive review, we refer to \citealt{adibekyan_heavy_2019}).
    However, a fundamental question remains: why did gas accretion halt for these planets? The accepted mass threshold for triggering runaway gas accretion is $\sim10~\mathrm{M}_\oplus$, well below the expected core masses of intermediate-sized planets. \citet{mordasini_characterization_2012} and \citet{batygin_situ_2016} suggest that core accretion may have been halted by late core formation or early protoplanetary disk dissipation, though it remains unclear why these processes would occur so frequently.

\subsection{Sub-Neptunes and Super-Earths}

    Small planets (\Rpl < 4~\Rearth) are the most common type of exoplanets \citep{Mayor2011_Harps, thompson_planetary_2018}, they are also the most diverse. The traditional cut at 4~\Rearth corresponds to a drop of occurrence commonly called the "radius cliff" \citep{morbidelli_challenges_2016, Fulton2018, dattilo_unified_2024} identified in \kepler demographics.
    Small planets exist around stars with a wide range of metallicities \citep{sousa_spectroscopic_2008, sousa_spectroscopic_2011, buchhave_three_2014, chen_new_2025}, suggesting a different formation pathway between small and giant exoplanets.
    Small planets can be divided in (super-)Earths and sub-Neptunes, two subpopulations separated by the \textit{radius valley} (Sect. \ref{intro:radius-valley}), a lack of planets at $\sim 1.5-2$~\Rearth \citep{Fulton2017, Fulton_RadVel_2018}. Their characterisation is one of most active areas of study in the field of exoplanets. 

    Earths and super-Earths are rocky exoplanets (also called telluric or terrestrial). 
    They are composed of a silicate mantle with an iron core, akin to the Earth, Mercury\footnote{There is an emerging population of "super-Mercuries", denser rocky exoplanets \citep{santerne_earth-sized_2018, azevedo_silva_hd_2022, Barros2022_TOI-174}.}, Venus, and Mars. Telluric planets are common throughout the Galaxy. Proxima Centauri, the nearest star to the Sun, hosts at least two such worlds \citep{Faria2022_proxima, suarez_mascareno_diving_2025}. Super-Earths appear to have a maximal mass around 10~\Mearth \citep{petigura_california-kepler_2022, parc_super-earths_2024}.
    Rocky exoplanets are particularly interesting as the main candidates for hosting life, as they can sustain surface liquid water under appropriate atmospheric and orbital conditions \citep{kopparapu_habitable_2013, meadows_factors_2018, bhatnagar_climates_2026}.
    
    These planets likely host secondary atmospheres, formed by outgassing from their interiors \citep{dorn_secondary_2018} or through late accretion form the residual disk \citep{kral_formation_2020}. The Earth has both a secondary (N$_2$-dominated) and tertiary (caused by life) atmosphere.
    A subtype of rocky planets on ultra-short orbital periods ($P < 1$ day) exist as lava worlds, with dayside equilibrium temperatures exceeding $2\,000$~K. These objects potentially exhibit surface magma oceans and rock vapour atmospheres \citep{leger_extreme_2011, demory_map_2016, lichtenberg_super-earths_2025}.

    \begin{figure}
        \centering
        \includegraphics[width=0.75\linewidth]{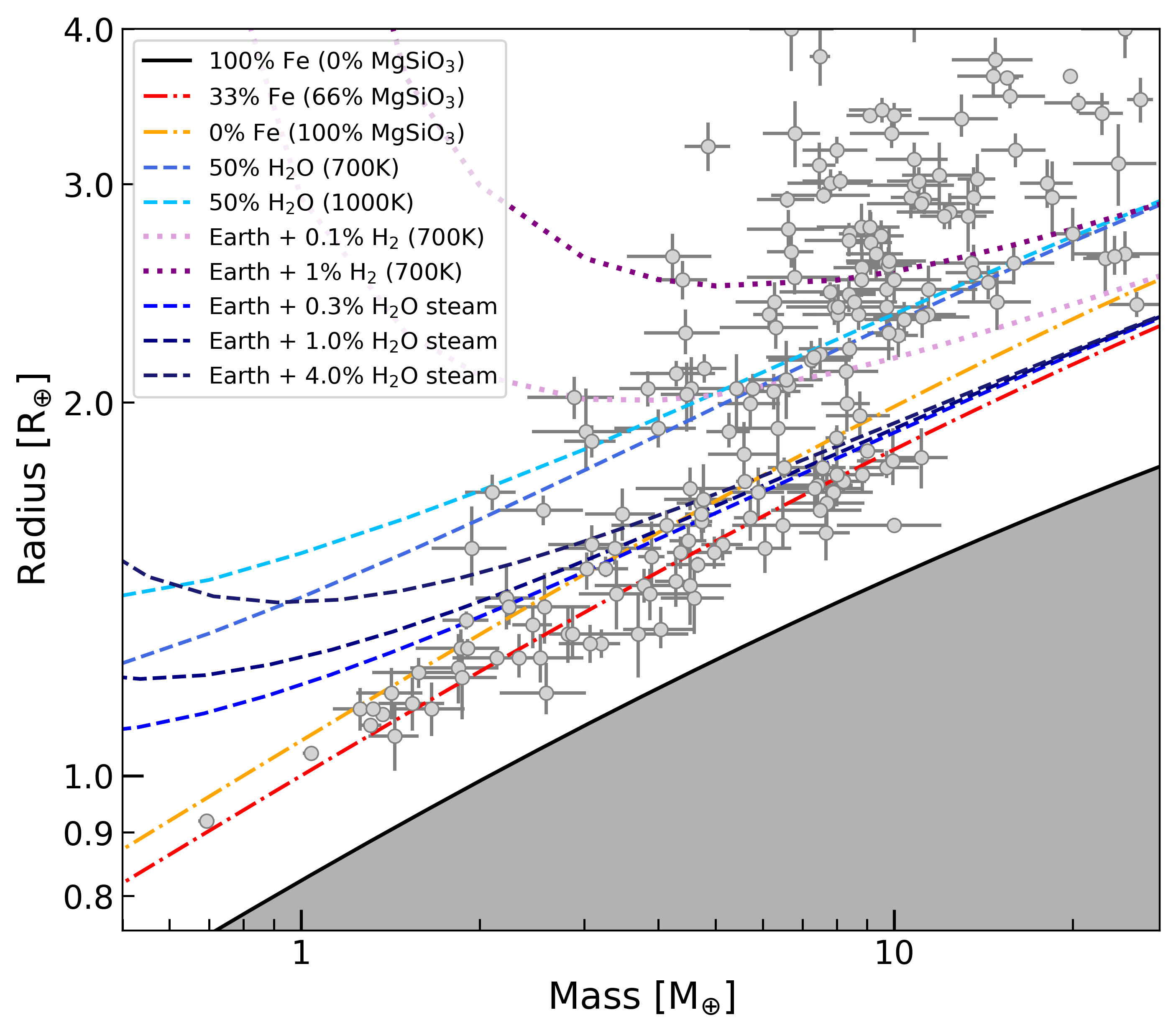}
        \caption{M--R diagram of small planets, showing different interior structure models \citep{Zeng2016,zeng_growth_2019, Turbet2020}}
        \label{fig:MR_small_planets}
    \end{figure}

    Sub-Neptunes are volatile-rich planets. They occupy a degenerate region in mass-radius space where multiple compositional scenarios can explain the observed bulk densities (Fig. \ref{fig:MR_small_planets}). Their composition can be explained by rocky cores surrounded by water \citep{leger_new_2004, aguichine_mass-radius_2021} (water-worlds) and/or H-He envelopes (mini-Neptunes) \citep{lopez_understanding_2014, rogers_conclusive_2023}. The physical state of water depends on the temperature and pressure profile within the planet. Water may exist as vapor in the outer envelope \citep{leger_new_2004, Turbet2020, turbet_primordial_2022}, as liquid with a steam atmosphere \citep{kuchner_volatile-rich_2003}, as deep oceans overlying high-pressure ice layers \citep{leger_new_2004, noack_water-rich_2016}, or as surface ice shells with subsurface liquid oceans analogous to Europa, Enceladus, or Titan \citep{Fu_interior_water_2010}. Water-rich interiors may additionally retain thin primordial H-He envelopes. Atmospheric characterisation is needed to distinguish between these compositional scenarios.

\subsection{The Neptune desert}
\label{intro:sec:Neptune_desert}

    Soon after the first \kepler results, astronomers identified a deficit of intermediate-sized planets ($\sim$2--4~\Rearth, 6--250~\Mearth) at short orbital periods ($P \lesssim 3$--4 days) around Sun-like stars \citep{szabo_short-period_2011, beauge_emerging_2013, lundkvist_hot_2016, west_ngts-4b_2019}. This feature, termed the Neptune desert, cannot be attributed to observational bias, as both transit and radial velocity methods readily detect close-in, relatively large planets. \citet{mazeh_dearth_2016} mapped the desert boundaries using an iterative process to maximize planet density contrast, defining a triangular region in period-radius and period-mass space.
    
    The origin of the Neptune desert remains debated. The leading explanation invokes atmospheric mass loss through photoevaporation, whereby X-ray and extreme ultraviolet (XUV) radiation from the host star strips the H-He envelopes of close-in planets \citep{kurokawa_mass-loss_2014, matsakos_origin_2016, owen_photoevaporation_2018}. This hypothesis is supported by observations of substantial atmospheric mass loss in close-in intermediate-sized planets \citep{ehrenreich_giant_2015, Bourrier_gj3470b_2018, vissapragada_upper_2022}.
    However, \citet{owen_photoevaporation_2018} found that photoevaporation alone cannot explain the upper boundary of the desert, which extends too high in radius and mass for this mechanism. They proposed that high-eccentricity migration (HEM) may also contribute: planets migrating inward must successfully circularize to avoid tidal disruption, creating a mass and radius dependent barrier. This interpretation is supported by the observed eccentricity distribution : warm Neptunes show lower eccentricities ($e \sim 0$--$0.2$) than warm Jupiters \citep{correia_why_2020}, and some close-in Neptunes at the desert edge retain non-zero eccentricities despite being easier to circularize than gas giants, possibly indicating recent arrival via high-eccentricity migration \citep{bourrier_orbital_2018, attia_jade_2021, attia_jade_2025}. 

    \begin{figure}
        \centering
        \includegraphics[width=0.75\linewidth]{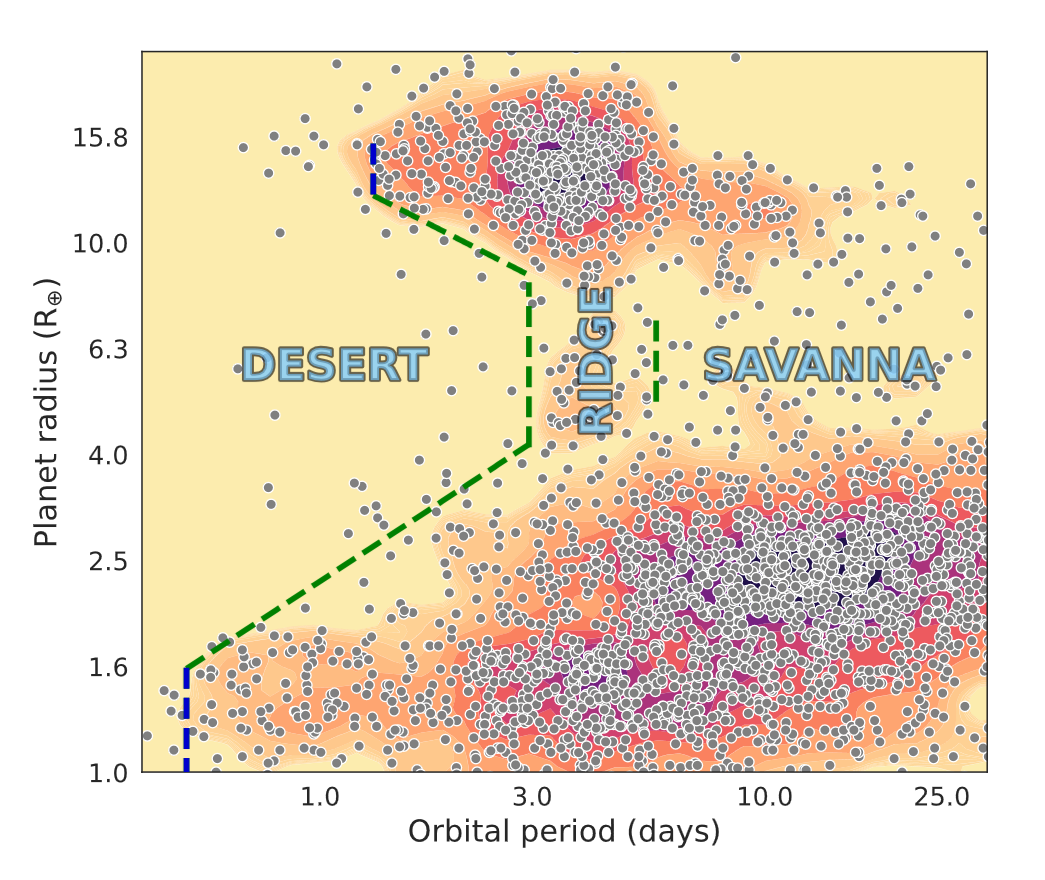}
        \caption{Planet radius as a function of orbital period for all known exoplanets. Adapted from \citet{Castro-Gonzalez-ridge-2024}}
        \label{fig:ridge}
    \end{figure}
    
    Since the inital definition by \citet{mazeh_dearth_2016}, an increasing number of planets have been discovered within the desert, leading \citet{Castro-Gonzalez-ridge-2024} to update its boundaries and unveil a surprising overdensity of warm Neptunes at the inner desert edge, the Neptunian "ridge" (Fig. \ref{fig:ridge}). Most planets populating this ridge have eccentric orbits \citep{correia_why_2020} coupled with substantial spin-orbit misalignments \citep{bourrier_dream_2023, Attia2023}. If all exo-Neptunes migrated early within their protoplanetary disks, the ridge should be dominated by circular and aligned systems, as tidal circularization and realignment are more effective at shorter periods. The ridge may therefore represent the stable endpoint of HEM transporting Neptunian worlds from their birthplace beyond the ice line, explaining both their survival despite atmospheric erosion and their dynamical properties. Other notable desert survivors include massive, dense cores \citep{west_ngts-4b_2019, jenkins_ultrahot_2020, armstrong_remnant_2020, osborn_toi-332_2023, carleo_toi-3862_2026}, which challenge conventional formation and evolution models.

\subsection{The Radius Valley}
    \label{intro:radius-valley}
    
\begin{figure}
            \centering
            \includegraphics[width=0.75\linewidth]{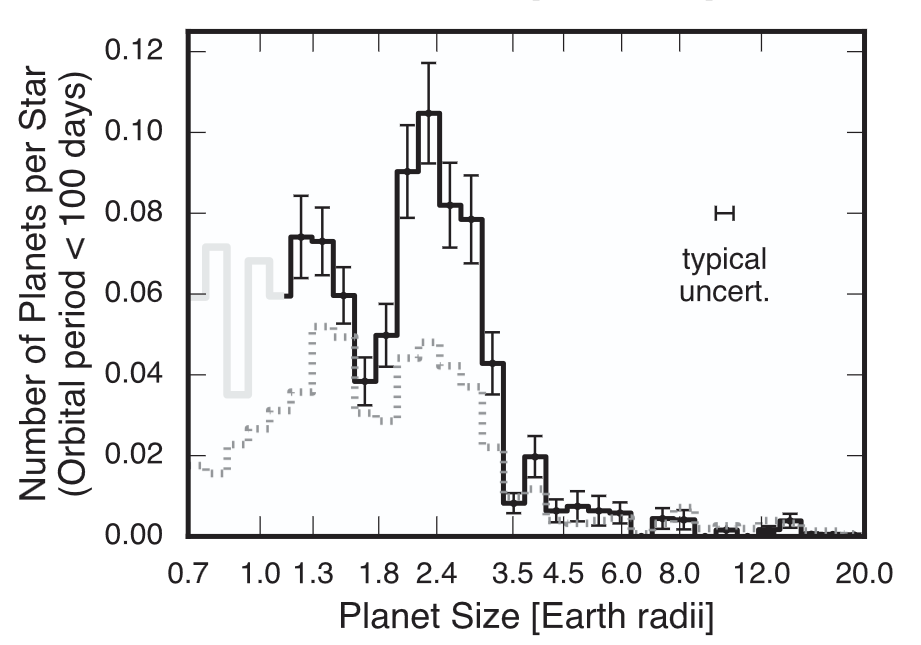}
            \caption{The distribution of close-in planet sizes for FGK stars observed by \kepler. The solid line shows the number of planets per star with orbital periods less than 100~days as a function of planet size. Adapted from \citet{Fulton2018}}
            \label{intro:fig:radiusvalley}
        \end{figure}

        The radius valley (Fig. \ref{intro:fig:radiusvalley}) is a deficit in planet occurrence near $\sim1.5$--$2~$\Rearth, first identified by \citet{Fulton2017}. This bi-modality separates predominantly rocky super-Earths from volatile-rich sub-Neptunes, providing a key observational constraint on planetary formation and evolution.

        Multiple physical mechanisms have been proposed to explain the origin of the radius valley.
        In the photoevaporation model, high-energy X-ray and ultraviolet (XUV) radiation from the host star heats up the higher atmosphere of the exoplanet to high temperatures ($\sim 10^4$ K), causing an outflow of the gasses \citep{Lopez2013photoevap, owen_photoevaporation_2018}. Planets with sufficiently thin envelopes lose their atmospheres entirely, transitioning to the super-Earth population, while those with more massive envelopes survive as sub-Neptunes.
        In the core-powered mass loss model, the heating comes from the cooling planetary interior \citep{Ginzburg2016corepowered, GuptaSchlichting2019, GuptaSchlichting2020Corepowered}. In this scenario, infrared radiation from the contracting rocky core drives atmospheric escape. Both mechanisms share the same fundamental physics : atmospheric heating producing hydrodynamic outflow, but differ in the energy source.
    
        These pure evolution models require rocky cores to reproduce the valley's observed location \citep{owen_evaporation_2017, GuptaSchlichting2019}, implying formation inside the water ice line for both populations. Recent work combining formation and evolution processes into unified frameworks challenged this view. \citet{Venturini2020} predict that pebble accretion naturally produces a bimodal core mass distribution: smaller rocky cores form inside the ice line, while larger water-rich cores form beyond it where icy pebbles stick more efficiently.
        Photoevaporation then strips the primordial H-He envelopes of young planets and reveals the radius valley marking the transition between the two core populations.
        \citet{burn_radius_2024} reached similar conclusions using planetesimal rather than pebble accretion, highlighting the role of steam atmospheres in the emergence of the radius valley. 
        
        In this interpretation, sub-Neptunes are predominantly water worlds assembled beyond the ice line, while super-Earths formed closer in. \citet{Venturini2024} extended these models across stellar masses, showing how migration affects the valley's prominence around M dwarfs and how water phase transitions influence its sharpness. 

        Planets below the valley exhibit densities consistent with rocky compositions, while those above require substantial volatile envelopes \citep{luque_density_2022, rogers_conclusive_2023}. The location of the valley varies with stellar mass, metallicity, and age \citep{kamulali_revisiting_2026}. Pure atmospheric loss scenarios struggle to explain the stellar-dependent valley location, while combined formation-evolution models naturally predict these variations through differences in core composition and migration histories across stellar populations.

    \subsection{The Lack of Low-Mass Planets}

    Despite the impressive evolution of instruments, the detection of small planets at moderate to long orbital periods remains challenging. While \kepler and \tess demonstrated that such planets are common, individual detections through radial velocity remain scarce. The primary limitation is stellar activity rather than instrumental precision.

\begin{figure}
        \centering
        \includegraphics[width=\linewidth]{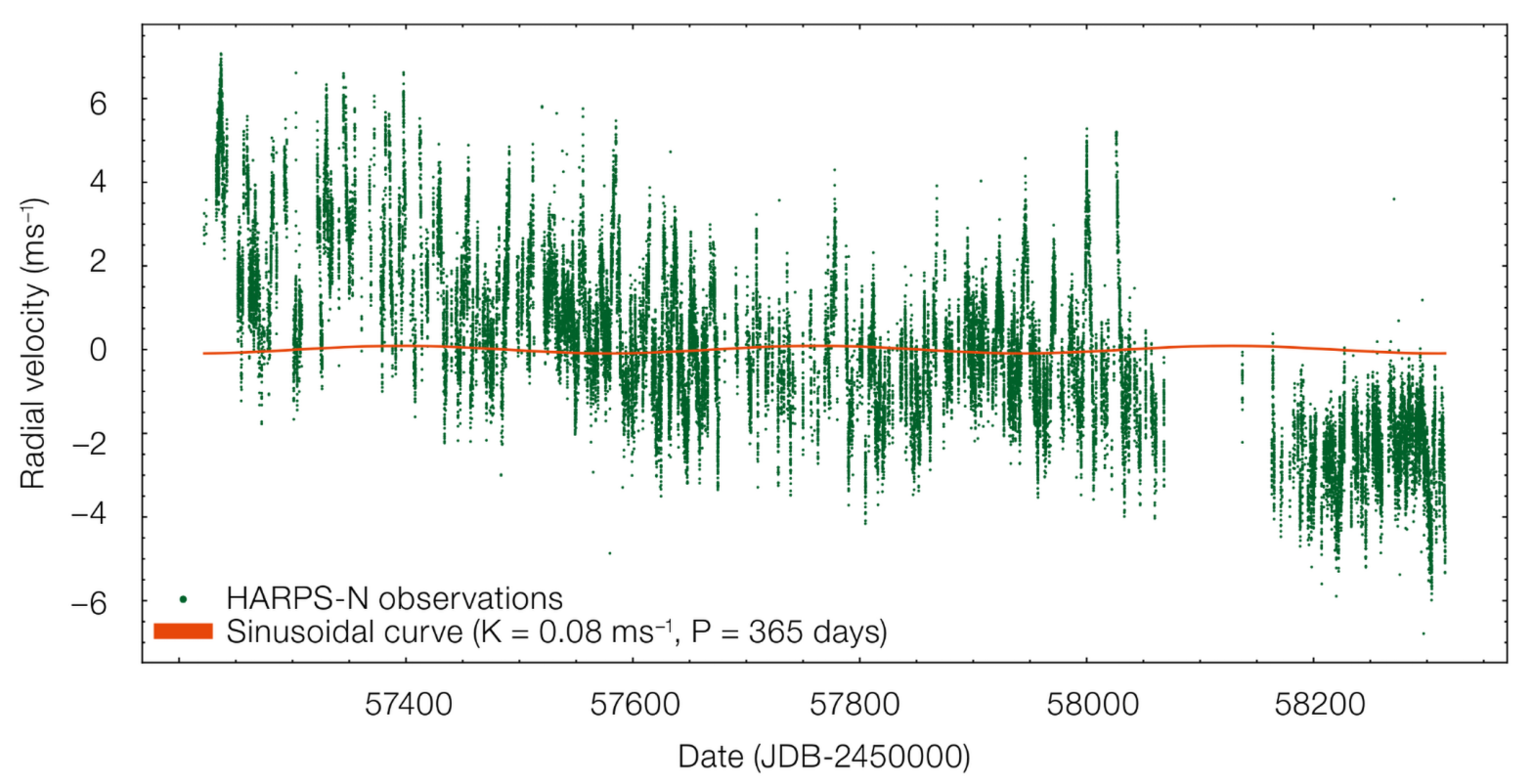}
        \caption{Radial velocity time series of the Sun (green points) obtained with the HARPS-N solar telescope \citep{Dumusque2021_HARPS-N}, compared with the expected signature of an Earth-like planet orbiting a Sun-like star (red curve). Adapted from \citet{santos_poet_2025}.}
        \label{fig:SolarActivity}
    \end{figure}

    Stellar magnetic activity induces radial velocity variations that mimic or mask planetary signals. These variations arise from surface features such as spots, faculae, and convective motions, which modulate the stellar spectrum through Doppler shifts, line profile distortions, and flux variations \citep{Queloz_BIS_2001, BoisseLogRHK_2010}. The amplitude of activity-induced signals can reach several meters per second, comparable to or exceeding the signal from small planets. An Earth analogue orbiting a Sun-like star produces a radial velocity signal of only $\sim 9~\mathrm{cm\,s^{-1}}$ over a one-year period. Figure~\ref{fig:SolarActivity} illustrates this challenge: the radial velocity time series of the Sun, obtained with the HARPS-N solar telescope \citep{Dumusque2021_HARPS-N}, exhibits variations of several meters per second due to activity, dwarfing the expected signal from an Earth-mass planet at 1~AU.

    Current detection limits reflect our ability to model and remove stellar activity signals, not the noise floor of our instruments. The most stable spectrographs already reach an internal precision below the amplitude of an Earth analogue, yet no Earth twin has been found around a Sun-like star. The obstacle is no longer the instrument but the star. Granulation, supergranulation, magnetic activity, and the rotation of active regions all imprint radial velocity signals that are comparable to, or larger than, the planetary one, and that overlap with it in both amplitude and timescale. Separating the planet from the star has therefore become the central problem in the search for small planets around bright stars, and it is the problem around which this thesis is built.
 
    This work approaches that problem from two complementary directions: making the most of the photometry that selects our targets, and understanding the stellar activity that limits their characterisation.
 
    Chapter~\ref{chap:stellar_activity} examines stellar activity itself, the physical phenomena at the stellar surface, the timescales on which they act, the diagnostics used to trace them, and the methods developed to mitigate their effect on radial velocities. Chapter~\ref{chapter:Fulmar} presents \fulmar, a pipeline built to analyse TESS light curves, to detect and characterise transiting candidates, and to prioritise them for radial velocity follow-up, with applications to systems in which it recovered planets missed by the standard pipelines. Chapter~\ref{chapter:TOI512} brings these threads together in the discovery and characterisation of the super-Earth TOI-512b, combining TESS photometry with ESPRESSO radial velocities to measure the planet's properties, to model its interior, and to assess a second candidate that the data do not support. Chapter~\ref{chap:conclusion} draws these results together and looks ahead to the facilities and methods that will carry the field towards the detection of Earth analogues.

%% file: Chapters/StellarActivity.tex


\chapter{Stellar Activity: The limiting factor}
\label{chap:stellar_activity}
 
As the precision of transit and radial velocity observations increases, stellar intrinsic variability becomes the dominant limitation in the study of exoplanets. Stellar activity can induce radial velocity variations that dilute or even mimic the signature of a planet, and can bias the inferred parameters of transiting companions through photometric contamination. These effects act at different physical levels and characteristic timescales, from minutes to years. The characterisation of stellar activity and its mitigation constitute a central challenge for modern exoplanet science.

\begin{figure}[h]
    \centering
    \includegraphics[width=\linewidth]{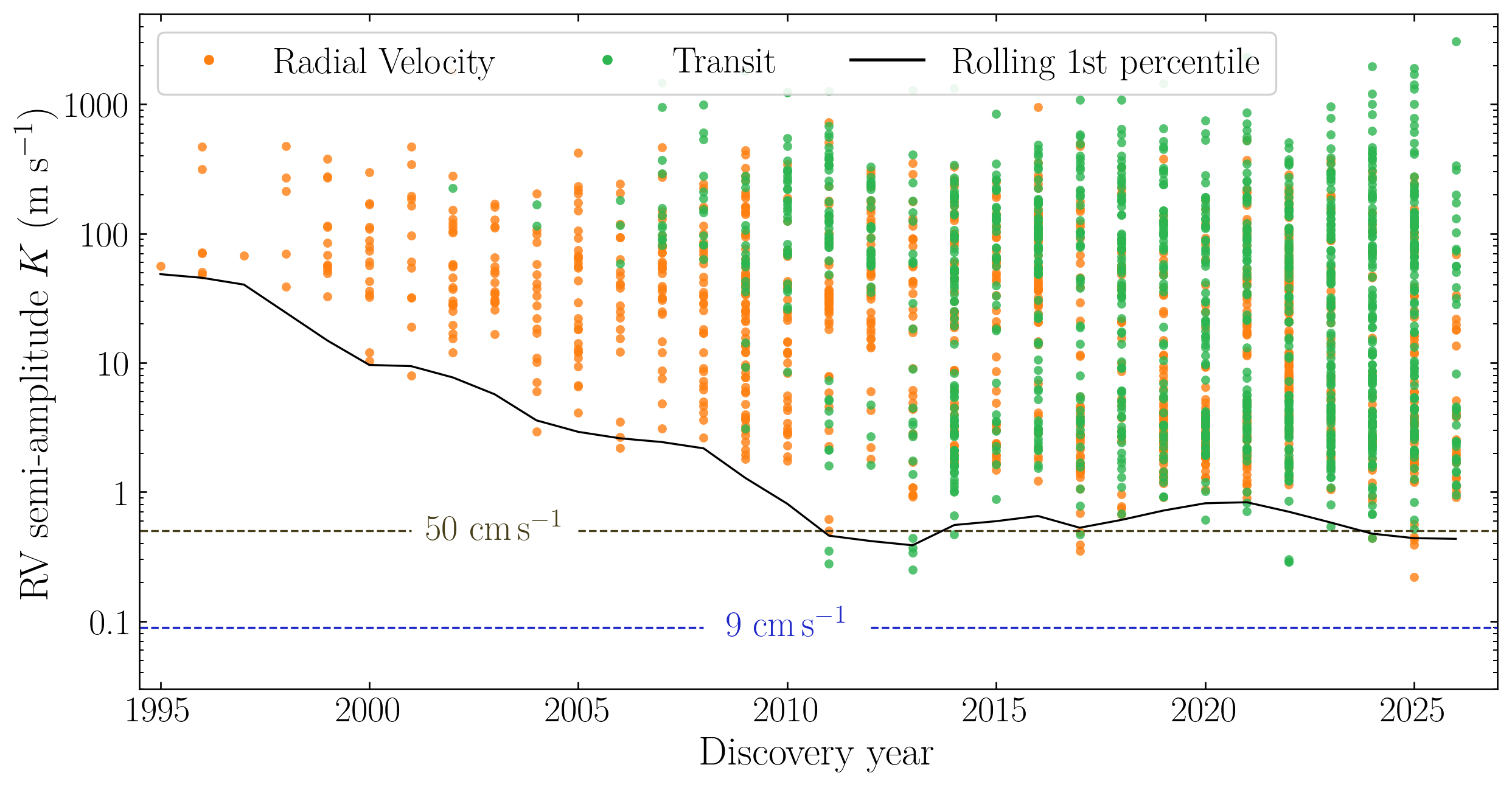}
    \caption{Rv semiamplitude as a function of discovery year for exoplanets discovered by the transit method (green) or RV (orange). The $9$\cms threshold corresponds to an Earth-analogue. Data from the \href{https://exoplanetarchive.ipac.caltech.edu/}{NASA Exoplanet Archive}.}
    \label{fig:rv_k_year}
\end{figure}

Despite instruments reaching internal precisions below $30$~cm\,s$^{-1}$ \citep{Pepe_espresso_vlt_2021, gibson_system_2024}, RV planet discovery has stalled near $0.5$--$1$~m\,s$^{-1}$ since approximately 2010 \citep{fischer_state_2016, collier_cameron_sun_2024}. Stellar activity signals spanning timescales from minutes to decades dominate at precisely this level, preventing the detection of the $9$~cm\,s$^{-1}$ reflex motion induced by an Earth-mass planet in the habitable zone of a Sun-like star (Fig. \ref{fig:rv_k_year}).

\section{The Sun as a Laboratory}
\label{sec:sun_laboratory}
 
    \begin{figure}[h]
        \centering
        \includegraphics[width=0.8\linewidth]{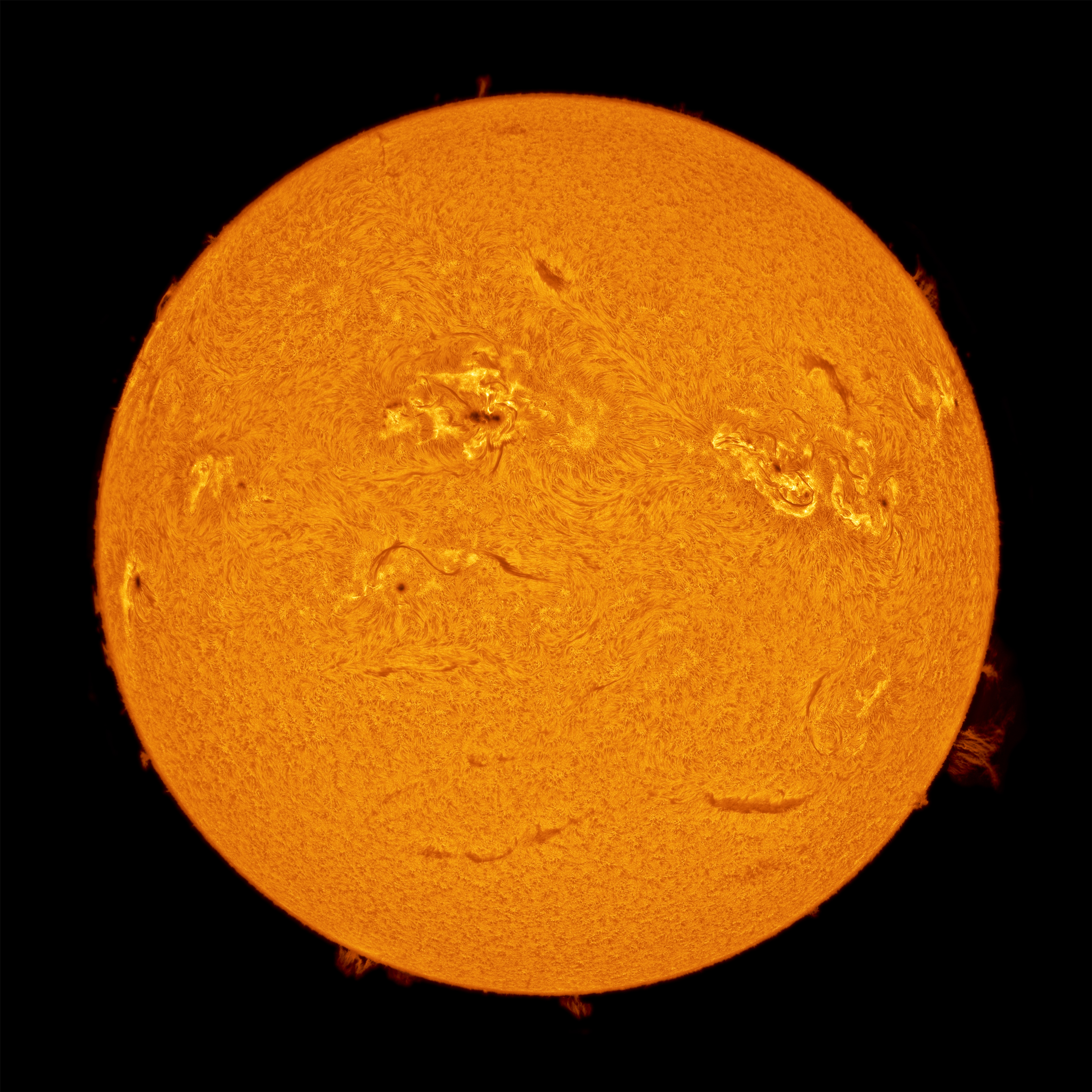}
        \caption{H$\alpha$ image of the Sun showing active regions, spots, and eruptions. Picture: José Rodrigues}
        \label{fig:sun}
    \end{figure}
 
Most of our understanding of stellar surface physics comes from centuries of resolved solar observations, from sunspot drawings to modern helioseismology \citep{2000ssma.bookSchrijver}. However, the use of disk-integrated solar radial velocity data as a benchmark for activity mitigation techniques is a recent development: before the commissioning of the HARPS-N solar telescope in 2015, the development and validation of correction methods proceeded without access to a ground-truth stellar RV time series. Since then, solar radial velocity data have become the primary testbed for mitigation frameworks \citep{Dumusque2021_HARPS-N, zhao_extreme_2023, bouchy_recent_2026}, and the Sun serves as the reference against which our understanding of how activity signals propagate into photometric and radial velocity measurements is calibrated \citep{Haywood2016_rev, aigrain_gaussian_2023}.
 
\subsection{Sun-as-a-star Observations}
\label{ssec:sun_as_star}
 
State-of-the-art solar monitoring is conducted by feeding sunlight into high-resolution spectrographs through dedicated solar telescopes, using an integrating sphere to scramble the spatially resolved solar disk into a uniform, disk-integrated beam. The HARPS and HARPS-N solar feeds have produced multi-year, high-cadence radial velocity time series of the disk-integrated Sun \citep[e.g.][]{Dumusque2021_HARPS-N, AlMoulla_2023}. These data sets are unique in that the ground truth orbital solution is known, enabling direct calibration and testing of activity mitigation methods. The integrating sphere design has since been adopted by most state-of-the-art extreme-precision spectrographs, with solar feeds now operational at HARPS \citep{AlMoulla_2023}, HARPS-N \citep{Dumusque2021_HARPS-N}, NIRPS \citep{bouchy_nirps_2025}, NEID \citep{lin_observing_2022}, EXPRES \citep{llama_observing_2022}, and KPF \citep{rubenzahl_staring_2023}, and the ESPRESSO spectrograph through the PoET telescope \citep{santos_poet_2025}.
 
The HARPS-N solar data have been used to characterise activity indicators \citep{maldonado_temporal_2019, thompson_spectral_2020, cretignier_stellar_2024}, to compare magnetic activity simulations with spectral and radial velocity observations \citep{milbourne_harps-n_2019, meunier_confrontation_2024, barka_modelling_2026}, and to develop mitigation frameworks e.g. SCALPELS \citep{collier_cameron_mitigating_2022}, YARARA \citep{cretignier_yarara_2021, cretignier_yarara_2023}, and neural-network approaches \citep{de_beurs_identifying_2022, zhao_improving_2024}. The solar telescope also serves as a calibrator for instrumental systematics, as the nearly continuous sampling reveals drifts that would remain hidden in sparse stellar observations \citep{Dumusque2021_HARPS-N, cretignier_yarara_2023}.
 
\section{Stellar Surface Phenomena} 
\label{sec:stellar_surface}
 
The photosphere and chromosphere of solar-type stars host a variety of magnetically driven structures that modulate both the total flux and the spectral line profiles \citep{Haywood2016_rev, aigrain_gaussian_2023}. Understanding each of these phenomena is necessary for interpreting their signatures in photometric and radial velocity time series \citep{fischer_state_2016, crass_extreme_2021}.
 
\subsection{Granulation and Convection}
\label{ssec:granulation}
 
The outer envelopes of cool stars are convective. Hot plasma rises from the interior, radiates energy at the photosphere, and sinks back as cooler, denser material. The resulting convective cells, visible at the solar surface as a granular pattern, produce a net blueshift of spectral lines: the brighter, upwelling cell centres contribute more flux than the darker, downwelling intergranular lanes, so the flux-weighted line centroid is shifted toward shorter wavelengths \citep{dravins_photospheric_1982}. This convective blueshift is a fundamental source of systematic errors in high-precision radial velocity measurements. It varies in time as the pattern of convective cells and magnetic regions on the stellar surface evolves, introducing a stochastic, correlated noise component that can mimic or obscure planetary signals \citep{dravins_photospheric_1982, Meunier2010aMagn}.
 

Two regimes of convective structures are distinguished by their spatial scale and lifetime. \textbf{Granulation} cells have diameters below $2\,000$~km and lifetimes up to 25~min \citep{DelMoro04}. 
\textbf{Supergranulation} acts on timescales of 24--48~h, with typical horizontal extents of $30\,000$--$35\,000$~km  \citep{Dum2011oscGran, rincon_suns_2018}. Averaged over the solar disc, ogether, these convective phenomena produce stochastic radial velocity variations reaching $0.3$ and $0.7$~m\,s$^{-1}$ for granulation and supergranulation respectively \citep{AlMoulla_2023}. Supergranulation may dominate the variability of the magnetically quiet Sun near activity minimum \citep{lakeland_magnetically_2024,osullivan_measuring_2025}. In photometry, granulation acts on timescales from about 20~min to days, with amplitudes reaching a few hundred ppm \citep{barros_improving_2020}, comparable to the transit depth of an Earth-sized planet ($86$~ppm for the Earth transiting the Sun). Because these signals are driven by the inherently random evolution of convective cells, they cannot be modelled using a simple deterministic correction and instead contribute a correlated noise floor that is challenging to separate from planetary signals. 

\subsection{Starspots}
\label{ssec:starspots}

\begin{figure}
        \centering
        \includegraphics[width=0.78\linewidth]{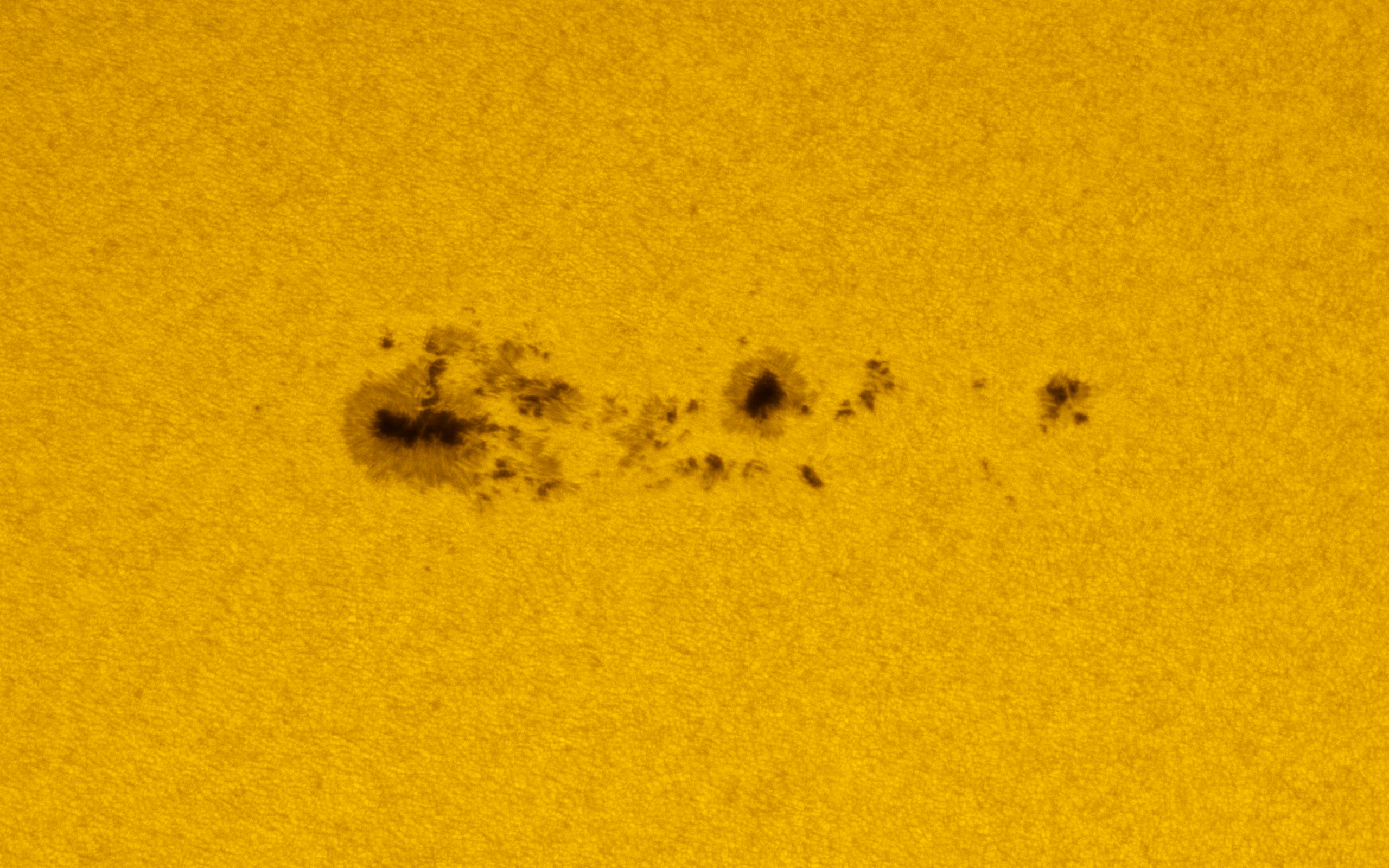}
        \caption{White light image of AR4420. Picture: José Rodrigues.}
        \label{fig:sunspot}
    \end{figure}

Stellar magnetic fields inhibit convection locally, creating regions where the energy flux from the interior is suppressed. These regions appear darker than their surroundings due to their lower effective temperature (Fig. \ref{fig:sunspot}): on the Sun, spot umbrae reach temperatures of roughly $3\,700$~K compared to the photospheric value of $5\,778$~K.

Spots affect photometric time series by reducing the total flux as they transit the stellar disk. Their projected area, contrast, and position determine the depth and shape of the resulting modulation. In the context of transiting exoplanet observations, spots introduce two distinct complications. First, unocculted spots on the visible hemisphere reduce the out-of-transit flux, causing the transit depth to be overestimated and the inferred planetary radius to be biased upward \citep{Czesla2009, Barros2013}. Second, if the planet occults a spot during transit, a brief flux increase is superimposed on the transit light curve (a {spot-crossing event; Fig. \ref{fig:Spot-Crossing-3884}), which can bias the derived transit parameters \citep{Barros2013, Oshagh2013Spots, chakraborty_changing_2025} .
 
\begin{figure}[h]
    \centering
    \includegraphics[width=\linewidth]{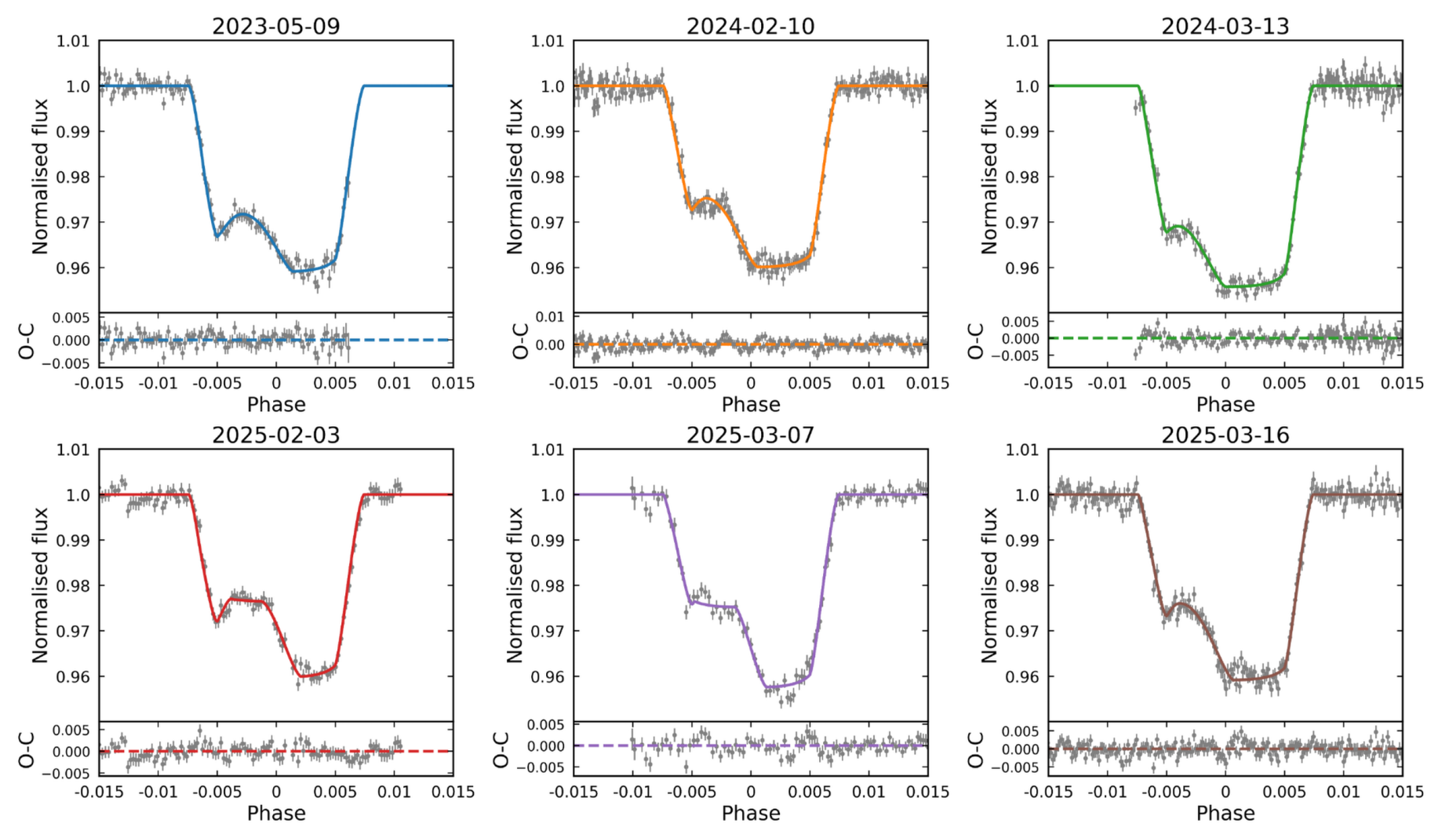}
    \caption{"Phase-folded EulerCam light curves of TOI-3884 b. Top panels: normalised flux corrected for instrumental systematics. The best-fit \texttt{PyTranSpot} models, obtained using the second approach (i.e. spin-spot misalignment), are overlaid. Lower panels: model residuals." Caption and figure from \citet{chakraborty_changing_2025}.}
    \label{fig:Spot-Crossing-3884}
\end{figure}
 
In radial velocity measurements, the broken flux symmetry between the approaching (blueshifted) and receding (redshifted) limbs of the rotating star produces an apparent velocity signal (Fig. \ref{fig:RVSPOT}). The amplitude and phase of this signal depend on the spot filling factor, contrast, $v\sin i$, and latitude, and it repeats at the stellar rotation period. This can mimic the reflex motion of a planet on an orbit commensurate with the rotation period \citep{Santos2014Rotation, Robertson2020ROT}, leading to false detections or biased planetary mass estimates. Furthemore, spots suppress the convective blueshift
 
\begin{figure}[h]
    \centering
    \includegraphics[width=0.85\linewidth]{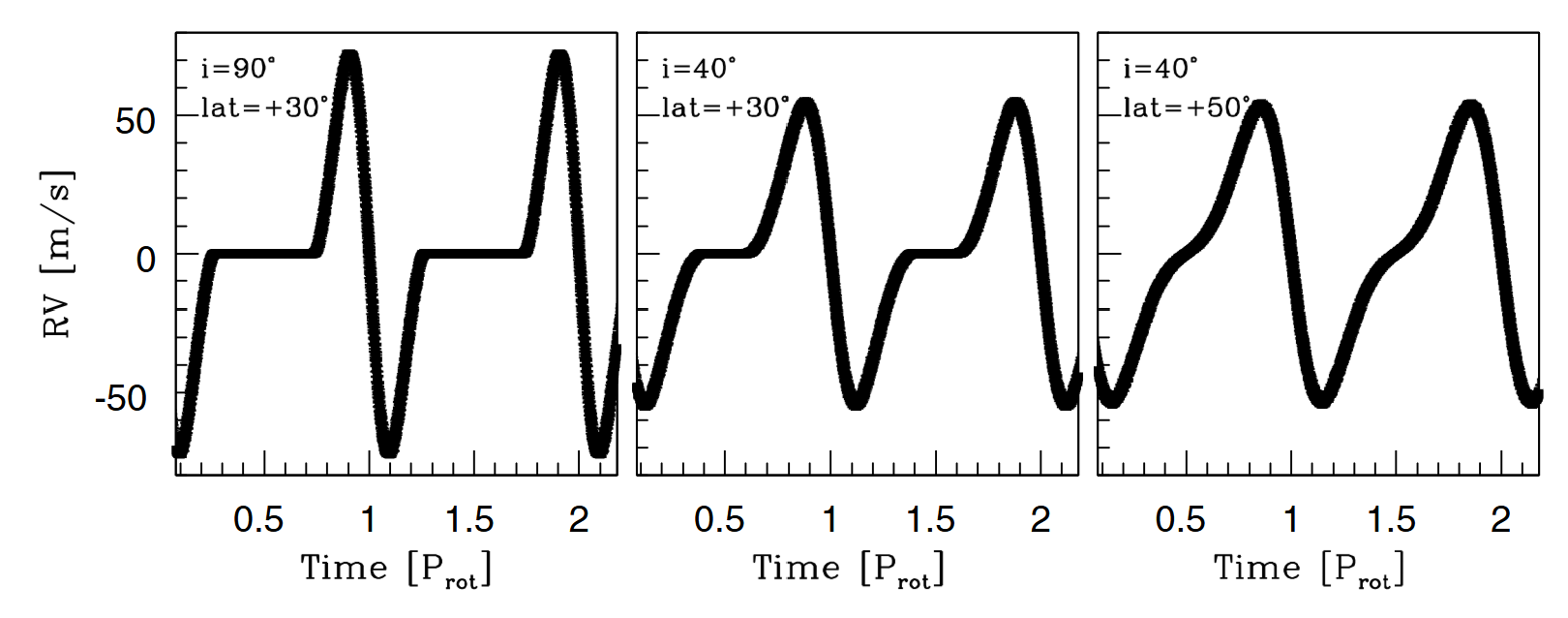}
    \caption{"RV modulations due to one spot as a function of time (expressed in rotational period unit). At t = 0, the dark spot of 1\% of the visible stellar surface is in front of the line of sight. The shape of the signal changes with the inclination $i$ of the star and the latitude $lat$ of the spot, labelled in the top left of each panel". From \citet{boisse_disentangling_2011}.}
    \label{fig:RVSPOT}
\end{figure}
 
\subsection{Faculae and Plages}
\label{ssec:faculae}
 
Faculae are bright magnetic concentrations that surround active regions at the photospheric level; their chromospheric counterparts are called plages. Unlike spots, faculae appear brighter than the quiet photosphere because the evacuated magnetic flux tubes allow observers to see deeper, hotter layers. They are longer-lived than spots and, at the activity levels typical of the Sun, cover a larger fraction of the stellar surface.
 
The primary radial velocity effect of faculae is the suppression of convective blueshift: within magnetised regions, convection is inhibited and the upflow velocities are reduced, shifting the local line centroid toward longer wavelengths relative to the quiet photosphere \citep{Meunier2010aMagn}. As facular regions rotate across the stellar disk, this suppression is modulated, generating a radial velocity signal at the rotation period that can reach several m\,s$^{-1}$ for moderately active stars. For the Sun, simulations indicate that the facular contribution to the activity-induced radial velocity signal dominates over that of spots, particularly at solar minimum \citep{Meunier2010aMagn, Dumusque2021_HARPS-N}.
 
\subsection{Flares}
\label{ssec:flares}
 
Flares are impulsive releases of magnetic energy in the chromosphere and corona, producing brief increases in broadband flux and strong emission in chromospheric lines. Their photometric signature is a rapid rise followed by an exponential decay on timescales of minutes to hours. For solar-type and hotter stars, flares are relatively rare and their contribution to long-term variability is modest. They become increasingly significant for late K and M dwarfs, where the higher magnetic activity levels can produce flares large enough to mimic or mask transit events \citep{davenport_kepler_2016}. In radial velocity measurements, flares introduce a localised chromospheric emission excess that distorts line profiles. The effect is generally transient \citep{reiners_activity-induced_2009, pietrow_comparative_2024}.
 
\section{Timescales of Stellar Variability}
\label{sec:timescales}
 
Stellar variability relevant to exoplanet observations spans more than seven orders of magnitude in timescale (Fig. \ref{fig:timescales}). It is useful to group the contributing processes into four regimes, each with characteristic amplitudes and distinct mitigation strategies.

\begin{figure}[h]
    \centering
    \includegraphics[width=\linewidth]{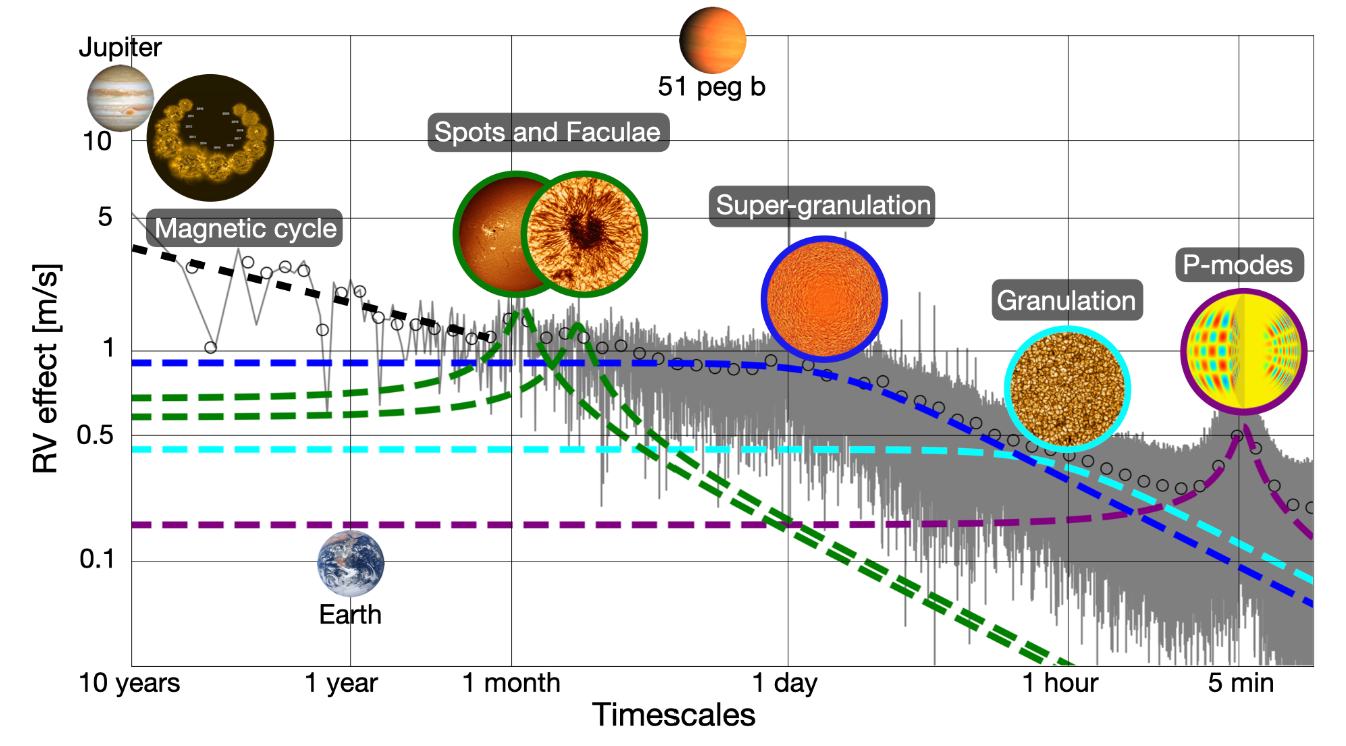}
    \caption{"Summary of the approximate timescales and RV semi-amplitudes of the stellar phenomena that most directly impact EPRV science efforts for a Sun-like star, with the RV semi-amplitudes of Earth, Jupiter, and 51 Peg b for reference. These phenomena span timescales from minutes to decades and RV semi-amplitudes of \cms to dozens of \ms. The background grayscale image represents the solar power spectrum density from \citep{AlMoulla_2023} with fitted contributions for the different stellar phenomena as colored dashed lines. Adapted from \citep{AlMoulla_2023} and a figure concept from Ryan Rubenzahl." Figure and caption adapted from \citet{burt_precise_2025}.}
    \label{fig:timescales}
\end{figure}
 
\subsection{Stellar Oscillations}
\label{ssec:oscillations}
 
The external envelopes of GK dwarfs undergo coherent radial and non-radial pulsations driven by pressure waves (\textit{p}-modes). These oscillations have periods of a few minutes for solar-type stars and produce radial velocity amplitudes of $0.1$--$4$~m\,s$^{-1}$ \citep{2000ssma.bookSchrijver}, with photometric amplitudes in the $100$--$300$~ppm range \citep{Carter2012}. The mode frequencies increase with the square root of the mean stellar density, and their amplitudes scale approximately with the luminosity-to-mass ratio \citep{2004SoPh..220..137C}. The study of these oscillations forms the basis of asteroseismology.
 
For radial velocity planet searches, the standard mitigation strategy is to adopt exposure times of at least 15~min, sufficient to average over several oscillation cycles and reduce their contribution to the photon-noise floor \citep{Dum2011oscGran}.
 
\subsection{Granulation and Supergranulation}
\label{ssec:timescale_granulation}
 
As described in Section~\ref{ssec:granulation}, convective phenomena introduce correlated noise on timescales ranging from minutes (granulation) to tens of hours (supergranulation). Unlike oscillations, supergranulation cannot be averaged out with longer exposure times, and its lack of correlation with spectroscopic activity indicators makes it challenging to model. It may set a fundamental noise floor for radial velocity planet detection around quiet solar-type stars with disc-integrated amplitudes of $0.5$--$1$~m\,s$^{-1}$ predicted from simulations \citep{MeunierLagrange2020} and confirmed by eight years of HARPS-N solar observations yielding $\sigma_\mathrm{SG} \approx 0.75$--$0.83$~m\,s$^{-1}$ \citep{klein_investigating_2024, osullivan_measuring_2025}.
 
\subsection{Rotation-modulated Activity}
\label{ssec:rotation_activity}
 
Spots and faculae corotate with the stellar surface, generating quasi-periodic signals in both photometry and radial velocity on the timescale of the stellar rotation period \Prot, typically days to weeks for main-sequence FGK stars (Fig. \ref{fig:119_rotmod}). The radial velocity amplitude from rotation-modulated activity can reach several tens of m\,s$^{-1}$ for active stars \citep{boisse_disentangling_2011}, and $1$--$2$~m\,s$^{-1}$ for a star at solar activity levels \citep{klein_investigating_2024}, far exceeding the reflex motion of an Earth-mass planet in the habitable zone ($K \approx 9$~cm\,s$^{-1}$).
 
\begin{figure}[h]
    \centering
    \includegraphics[width=.96\linewidth]{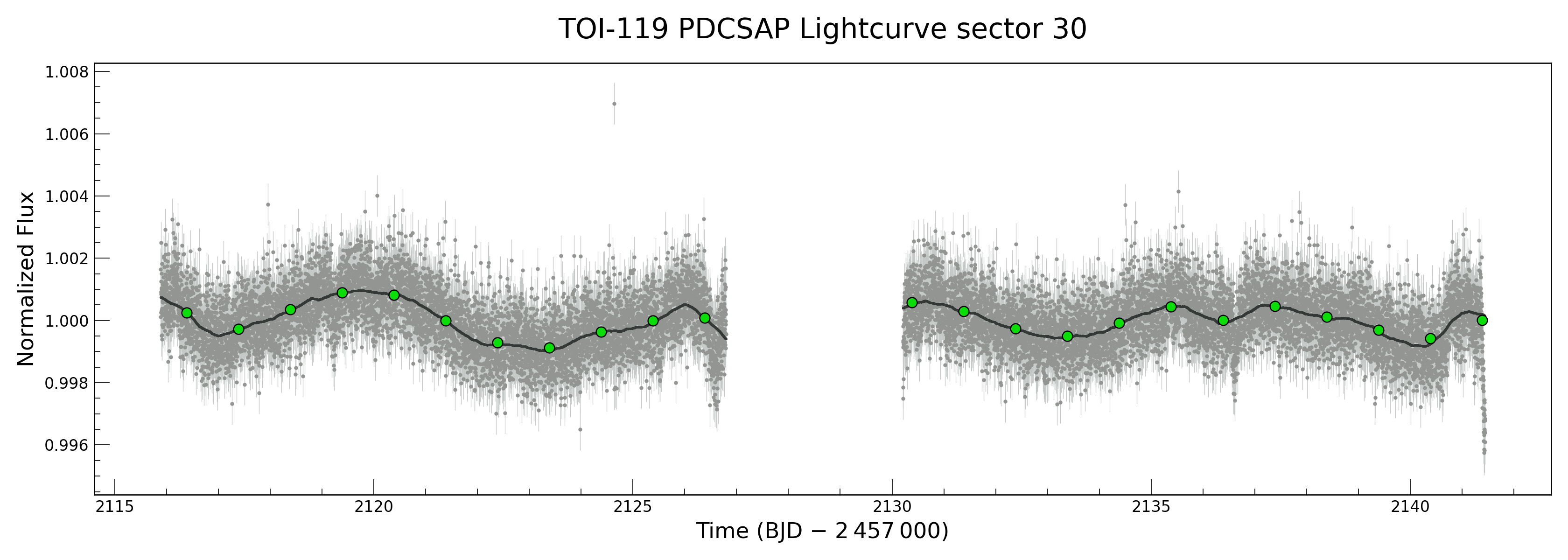}
    \caption{PDCSAP lightcurve of TOI-119 showing rotation-modulated variablity.}
    \label{fig:119_rotmod}
\end{figure}

The signal is quasi-periodic rather than strictly periodic because active regions evolve in area and position over their lifetimes. Variability at this timescale can both mask planetary signals and generate false detections at periods commensurate with \Prot or its harmonics \citep{Santos2014Rotation, Robertson2020ROT}.

\subsection{Magnetic Cycles}
\label{ssec:magnetic_cycles}
 
On timescales of years to decades, stars undergo magnetic activity cycles analogous to the solar 11-year cycle (Fig.~\ref{fig:solar_cycle}). As the activity level rises, a larger fraction of the stellar surface is covered by active regions. The associated increase in facular coverage suppresses convective blueshift over a larger area, producing a long-term drift in the radial velocity \citep{Santos2010magn, Lanza2016Magn}.

\begin{figure}
    \centering
    \includegraphics[width=\linewidth]{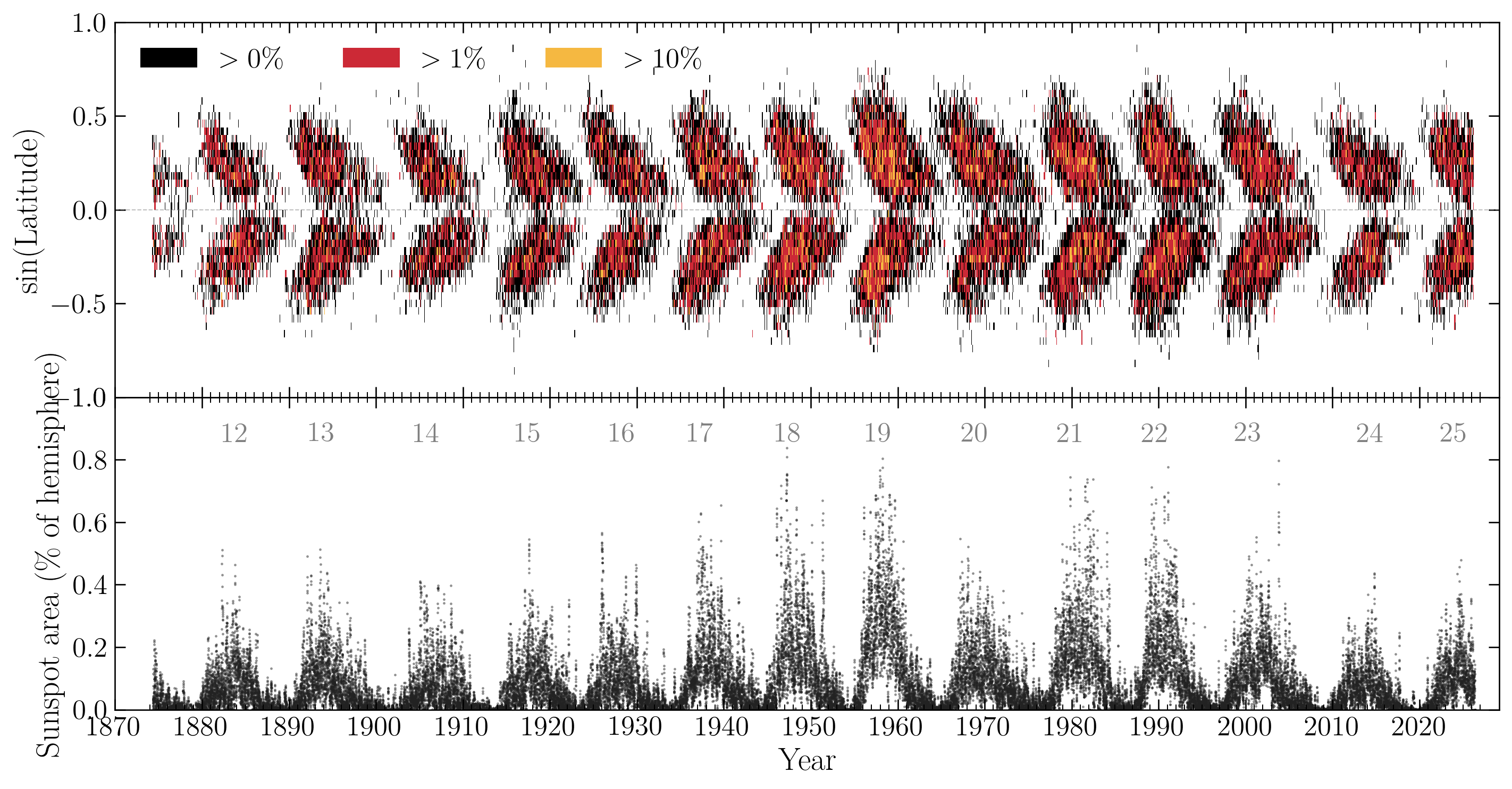}
    \caption{Solar butterfly diagram (top) and average daily sunspot area (bottom) from 1874 to present, based on the combined RGO/USAF/NOAA dataset \citep{hathaway_unified_2025}. The butterfly diagram, first created by astronomer Edward Walter \citet{maunder_note_1904}, shows the distribution of sunspot area as a function of heliographic latitude and time. Each solar cycle begins with spots emerging at mid-latitudes and drifting equatorward as the cycle progresses. Solar cycle numbers are indicated in grey.}
    \label{fig:solar_cycle}
\end{figure}

For the Sun, the radial velocity amplitude of this effect over one magnetic cycle is $8$--$10$~m\,s$^{-1}$ \citep{Meunier2010aMagn}, which is comparable to the signal of a Jupiter-mass planet on a multi-year orbit. The concurrent variation in chromospheric emission indices (Section~\ref{sec:activity_indicators}) provides a long-term tracer of the magnetic cycle that can be used to correct or detrend this signal \citep{Desort07, Santos2010magn}.
 
\section{Activity Indicators}
\label{sec:activity_indicators}
 
Disentangling planetary signals from stellar activity requires observational diagnostics that track the level and geometry of magnetic activity independently of the radial velocity measurement itself. A concrete illustration of why this matters is the CoRoT-7 system: depending on the activity correction method applied to the same dataset, different teams reported the presence of one \citep{leger_transiting_2009, Pont2011, Hatzes2011}, two \citep{queloz_corot-7_2009, boisse_disentangling_2011, Haywood2014Corot7b, Faria2016}, or three \citep{Hatzes2010, john_impact_2022} planets. This disparity underscores that the choice of activity mitigation strategy is not neutral: it directly determines the inferred planetary architecture. Activity indicators can be grouped into chromospheric emission indices, spectroscopic line-shape diagnostics, and photometric proxies.
 
\subsection{Chromospheric Emission Indicators}
\label{ssec:chromospheric_indicators}
 
The Ca\,\textsc{ii} H\,\&\,K doublet at 3968 and 3934~\AA{} (Fig. \ref{fig:HKLINES}) has a complex structure: the broad absorption wings are formed in the photosphere, while the line cores originate in the chromosphere and their emission is enhanced by magnetic heating above active regions \citep{linsky_stellar_2017}. Systematic monitoring of these lines was initiated at Mount Wilson Observatory by \citet{wilson_probable_1963, wilson_chromospheric_1978}, establishing the S-index as the first long-baseline stellar activity diagnostic. The S-index measures the ratio of chromospheric emission in the line cores to that in adjacent continuum bandpasses, but retains a dependence on the photospheric colour of the star.
To overcome this, \citet{Noyes_S-Index_1984} introduced the $\log R'_\mathrm{HK}$ index, defined as the fraction of bolometric luminosity emitted in the H\,\&\,K lines after subtraction of the photospheric contribution. This index provides a dimensionless, colour-corrected measure of magnetic activity independent of stellar magnitude and spectral type, and remains one of the most widely used activity diagnostics in radial velocity surveys \citep{Lovis_S-index_2011}. The \Halpha{} line at $6563$~\AA{} and the Ca\,\textsc{ii} infrared triplet (IRT) at 8498, 8542, and 8662~\AA{} serve as complementary chromospheric tracers, particularly useful for cooler stars where the H\,\&\,K lines fall in a region of low instrumental throughput \citep{GomesDaSilva2011}.

\begin{figure}[h]
    \centering
    \includegraphics[width=0.8\linewidth]{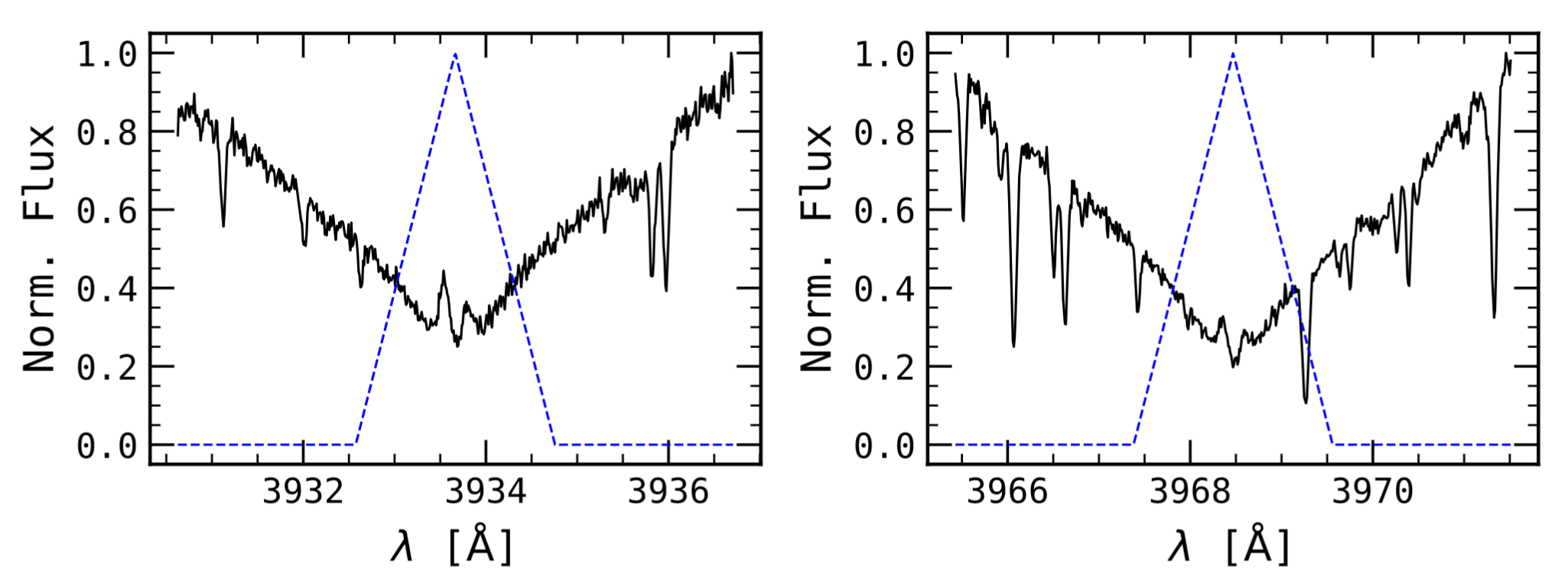}
    \caption{Ca II K line (left) and Ca II H line (right) of $\tau$ Ceti. Adapted from \citet{GomesDaSilva2011}}
    \label{fig:HKLINES}
\end{figure}

A complementary indicator accessible from high-resolution spectra is the differential effective temperature, $\Delta T_\mathrm{eff}$, introduced by \citet{artigau_line-by-line_2022, artigau_measuring_2024} within the line-by-line (LBL) framework. Rather than relying on pre-identified chromospheric lines, $\Delta T_\mathrm{eff}$ is constructed from the temperature sensitivity of the full spectrum: spectral lines with different temperature sensitivities respond differently to the passage of active regions, and their differential response traces the surface temperature modulation associated with spots and faculae. \citet{artigau_measuring_2024} demonstrated sub-Kelvin temperature sensitivity, recovering the rotation periods of Barnard's star, AU~Mic, and $\epsilon$~Eridani. As an indicator derived directly from the same spectra used for radial velocity measurements, $\Delta T_\mathrm{eff}$ requires no additional observations and is particularly useful for targets where the Ca\,\textsc{ii} H\,\&\,K lines fall in a region of low instrumental throughput or where standard CCF asymmetry diagnostics have insufficient sensitivity.
 
\subsection{Spectroscopic Line-shape Indicators}
\label{ssec:lineshape_indicators}
 
Stellar activity modifies not only the centroid but also the shape of spectral lines. The cross-correlation function (CCF) represents the mean line profile of the observed star, and any process that deforms individual line profiles will deform the CCF accordingly. Active regions break the flux symmetry of the rotating stellar disk and suppress convective blueshift locally, producing an asymmetric CCF that biases the centroid-derived radial velocity \citep{Santos2000, Oshagh2018}.
 
Several indicators have been developed to quantify these shape changes:
The full width at half maximum (FWHM) of the CCF is sensitive to changes in the stellar line profiles. A CCF that remains constant in width over time is consistent with a Doppler shift of planetary origin, whereas a varying FWHM indicates that the line profiles themselves are changing, as expected from stellar activity or the presence of an unresolved binary companion. The FWHM varies with the filling factor and temperature contrast of active regions and is routinely computed by instrument pipelines \citep{Queloz_BIS_2001, queloz_corot-7_2009, kemmer_carmenes_2025}.
The contrast of the CCF measures the variation in line depth rather than width, and provides a complementary shape diagnostic \citep{malavolta_atmospheric_2017}.
 
\begin{figure}[h]
    \centering
    \includegraphics[width=\linewidth]{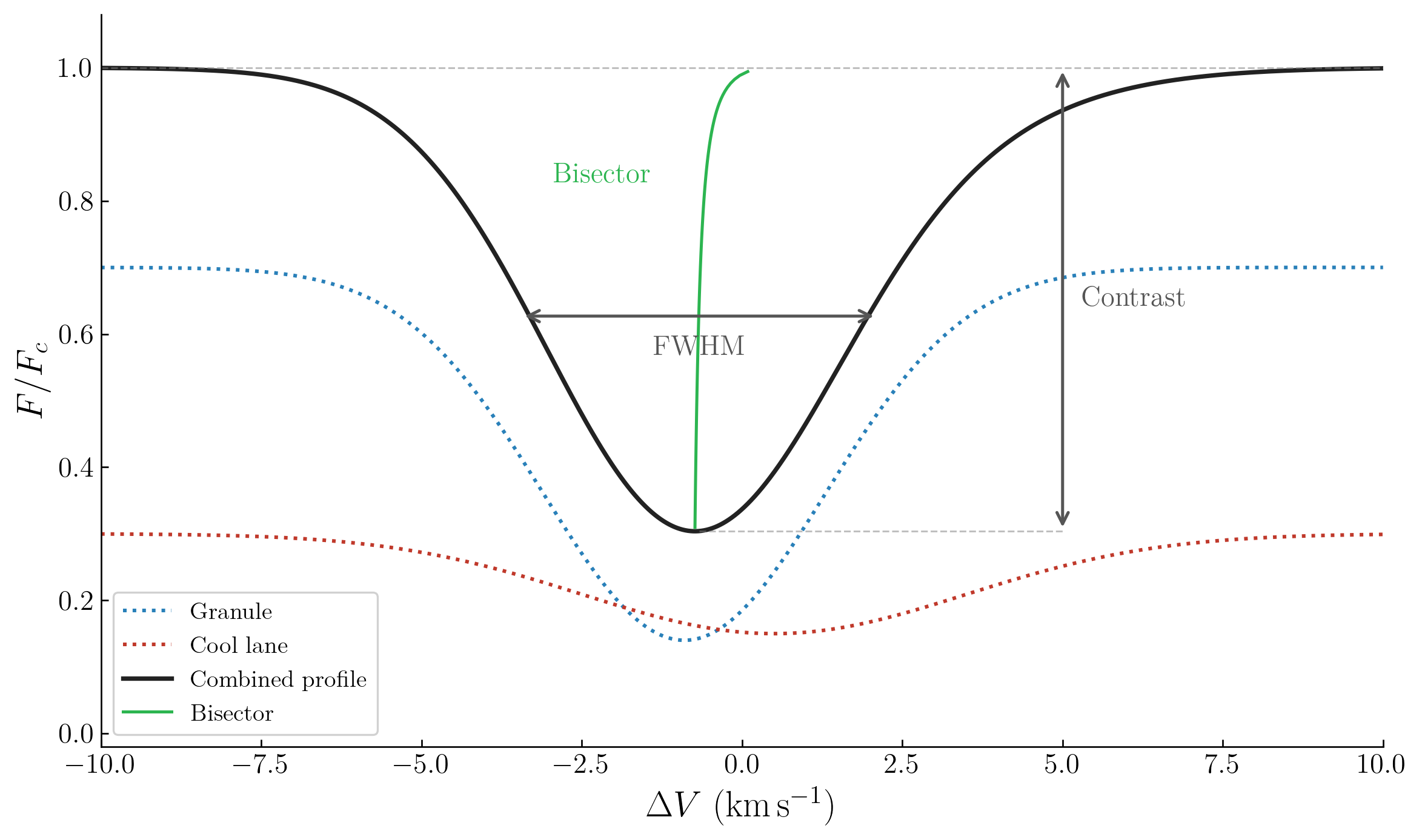}
    \caption{Schematic CCF showing the exaggerated contributions from the blueshifted hot granules and the redshifted cool intergranular lanes. The resulting combined profile displays a characteristic C-shaped bisector. The contrast and full width at half maximum (FWHM) are indicated.}
    \label{fig:ccf_bisector}
\end{figure}

The bisector of a line profile connects the midpoints of its two wings at each flux level, and so traces any asymmetry as a function of line depth (Fig.~\ref{fig:ccf_bisector}). In a quiet solar-type star it has a characteristic "C"-shape due to granulation \citep{dravins_photospheric_1982}. Blue-shifted granules are brighter, and cover more surface area than the red-shifted intergranular lanes, therefore causing a net convective blueshift.

The bisector inverse slope \citep[BIS;][]{Queloz_BIS_2001, Santos_BIS_2002} quantifies the velocity difference between the upper and lower halves of this bisector ($\mathrm{BIS} = V_\mathrm{high} - V_\mathrm{low}$). When active regions alter the surface granulation pattern or introduce additional flux asymmetries through spots or faculae, the bisector shape changes and the BIS varies accordingly. A temporal correlation between the BIS and the radial velocity is therefore a strong indicator that the velocity signal has an activity origin rather than a Keplerian one.

 
Line-shape variations can be used not only to diagnose activity-induced radial velocity variations but also to correct them. Methods exploiting CCF shape information to separate activity from planetary signals are discussed in Section~\ref{ssec:other_approaches}.
 
However, these diagnostics are not universally reliable. For slowly rotating stars including the Sun, the amplitude of bisector variation induced by active regions can fall below the measurement noise, and the correlation between BIS or FWHM and the activity-driven radial velocity is not always clearly established \citep{Santos_BIS_2002, Desort07, anglada-escude_no_2016}. This motivates the more sophisticated approaches discussed in Section~\ref{sec:mitigation}.
 
\subsection{Photometric Proxies}
\label{ssec:photometric_proxies}
 
Photometric monitoring provides independent estimates of the stellar rotation period through the quasi-periodic flux modulation induced by active regions. The rotation period derived from photometry serves as an informative prior when modelling activity signals in radial velocity data. \citet{aigrain_simple_2012} proposed a physically motivated method for predicting the activity-induced radial velocity directly from simultaneous photometry: the FF$'$ method uses the observed flux F and its time derivative F$'$ as proxies for the spot filling factor and its rate of change, constructing a linear combination that traces both the suppression of convective blueshift and the flux imbalance across the rotating disk \citep{aigrain_simple_2012, Haywood2014Corot7b}.
 
Importantly, photometrically quiet stars can still exhibit significant activity-induced radial velocity noise \citep{bastien_radial_2014}: spot models of observed Kepler light curves underpredict the measured RV variations by factors of up to three orders of magnitude.
This decoupling depends on stellar properties: for slowly rotating, quiet stars similar to the Sun, faculae dominate the activity-induced radial velocity signal through convective blueshift suppression, yet produce only a weak photometric signature \citep{Meunier2010aMagn, aigrain_simple_2012}. For more active or faster rotating stars, spots contribute more strongly to both photometric and radial velocity variations, making the two observables more correlated \citep{Meunier2010aMagn}. Independent spectroscopic monitoring of activity indicators therefore remains important across a range of stellar types, but is particularly critical for the quiet, Sun-like stars that are primary targets for Earth-analogue searches.
 
\section{Mitigation Strategies}
\label{sec:mitigation}
 
Accounting for activity-induced noise is necessary to detect low-mass planets, yet determining the appropriate correction strategy is itself a challenge. As illustrated by the CoRoT-7 system discussed in Section~\ref{sec:activity_indicators}, different mitigation approaches applied to the same data can yield irreconcilable conclusions about the planetary architecture of a system \citep{queloz_corot-7_2009, boisse_disentangling_2011, Haywood2014Corot7b, Hatzes2010, Barros2014}. The approaches available span a wide range of complexity, from simple observational practices to sophisticated statistical frameworks, and are most powerful when combined.
 
\subsection{Observational Strategies}
\label{ssec:observational_strategies}
 
The simplest mitigation strategy for stellar oscillations is the choice of exposure time. Adopting exposures of at least 15~min averages over several \textit{p}-mode oscillation cycles and reduces their contribution below the photon-noise floor for most targets \citep{Dum2011oscGran, chaplin_filtering_2019}. Granulation noise can be partially mitigated by combining observations taken several hours apart within a single night \citep{Dum2011osgranstrat}, though supergranulation operates on timescales comparable to Earth's day-night cycle and cannot be averaged out in this way.
 
Chromatic radial velocity measurements exploit the wavelength dependence of spot contrast: the flux deficit produced by a dark spot relative to the photosphere is larger at shorter wavelengths, so the activity-induced radial velocity signal decreases toward the infrared, whereas the Doppler shift produced by an orbiting planet is achromatic \citep{Desort07, huelamo_tw_2008, reiners_detecting_2010}. Near-infrared spectrographs such as NIRPS, operating simultaneously with HARPS via a dichroic beam splitter, offer a direct observational handle on this chromaticity \citep{bouchy_recent_2026}. Contemporaneous photometry and radial velocity monitoring provides a direct measure of the photometric modulation concurrent with the spectroscopic observations, enabling joint modelling and constraining the spot filling factor independently of the spectroscopic data \citep{Haywood2014Corot7b}.
 
Once a correlation is found between an activity indicator and the radial velocity measurements, the indicator can be used as a proxy for the activity-induced jitter. A standard approach is to compare the periodograms of the indicator time series and the radial velocity time series: coincident periodicities suggest an activity origin. A linear detrending of the radial velocity against the indicator can then be applied to remove the correlated component \citep{boisse_stellar_2009, Dumusque19}. A related approach uses a white-noise jitter term whose amplitude is tied to the $\log R'_\mathrm{HK}$ variations \citep{diaz_harps_2016}, absorbing residual activity scatter without requiring a detailed model of its structure.
 
\subsection{Gaussian Processes Regression}
\label{ssec:gp}
 
Stellar activity produces correlated noise: measurements taken close in time are more similar than those separated by intervals comparable to the active region lifetime or the rotation period. A white-noise approximation discards this structure and leads to biased parameter estimates, as demonstrated explicitly for transiting systems by \citet{pont_effect_2006} and \citet{gillon_transiting_2007}.

Gaussian process (GP) regression provides a principled framework for modelling time-correlated noise by specifying a covariance function, or kernel, that encodes assumptions about the temporal structure of the activity signal \citep{rasmussen_gaussian_2006, aigrain_gaussian_2023}.
 
The quasi-periodic (QP) kernel is the most widely used covariance function for rotation-modulated stellar activity \citep{aigrain_simple_2012, Haywood2014Corot7b}. Its functional form is the product of a squared-exponential envelope, which controls the coherence time of the signal, and a periodic term that enforces recurrence at the rotation period:
\begin{equation}
k(\tau;\,\varphi) = \alpha^2 \exp\!\left[
-\frac{\tau^2}{2\,\lambda^2}
- \Gamma\,\sin^2\!\!\left(\frac{\pi\tau}{P_\mathrm{rot}}\right)
\right],
\label{eq:qp_kernel}
\end{equation}
Where $\tau = |t_i - t_j|$ is the time separation between two observations, and $\varphi = \{\alpha, \lambda, \Gamma, P_\mathrm{rot}\}$ are the \textit{hyperparameters} of the model. These are distinct from the physical \textit{parameters} of interest, such as the planetary orbital elements and RV semi-amplitude $K$: the hyperparameters do not describe the planet but instead control the statistical properties of the activity noise. Specifically, $\alpha$ sets the overall amplitude, $\lambda$ is the evolutionary timescale of active regions, $P_\mathrm{rot}$ is the stellar rotation period, and $\Gamma$ controls the harmonic complexity of the signal, meaning how sharply the activity varies within each rotation cycle.
A common approach is to first train a GP on activity indicator time series alone and then use its posterior as a prior for the RV fit. However, this serial strategy is prone to absorbing genuine planetary signals, as the GP is optimised independently for each dataset and retains the flexibility to fit residual variations of any origin \citep{lamontagne_nirps_2026}. Without careful modelling, GPs can overfit the data and inadvertently suppress true Keplerian signals \citep{damasso_biases_2019, blunt_overfitting_2023}.
 
Informative priors on $\lambda$ and $P_\mathrm{rot}$ anchored to independent estimates from photometric monitoring or chromospheric indicators can reduce the risk of overfitting, but do not always provide sufficient constraints, particularly when the activity signal is weak, evolving, or when its periodicity is close to the planetary orbital period \citep{Barros2022_TOI-174}. This is one of the key motivations for the multi-dimensional GP framework described below, which uses simultaneous activity indicator time series to break the degeneracy between the stellar noise model and the planetary signal more robustly than priors alone \citep{hobson_toi-2322_2025}.
 
\subsubsection*{Multi-dimensional Gaussian Processes}
 
A 1D GP applied to the radial velocity time series can model both a Keplerian signal and activity-induced correlated noise, but the two are difficult to separate: a sufficiently flexible GP can absorb a genuine planetary signal, and conversely a Keplerian term can absorb power belonging to the activity model. The data alone do not always favour one decomposition over another. \citet{rajpaul_gaussian_2015} addressed this by proposing a multi-dimensional framework in which the radial velocity and activity indicators are modelled as different linear projections of a common underlying latent GP $G(t)$ and its time derivative $G'(t)$. The physical motivation is that a single evolving pattern of active regions on the stellar surface drives all observable manifestations of activity simultaneously: the RV jitter, the line-shape distortions measured by the BIS, and the chromospheric emission measured by $\log R'_\mathrm{HK}$. Formally, the time series are related to the latent GP by:
\begin{equation}
\begin{aligned}
\Delta\mathrm{RV}           &= V_c\,G(t) + V_r\,G'(t) \\
\mathrm{BIS}                &= B_c\,G(t) + B_r\,G'(t) \\
\log R'_\mathrm{HK}         &= L_c\,G(t)
\end{aligned}
\label{eq:multi_gp}
\end{equation}
where $V_c$, $V_r$, $B_c$, $B_r$, and $L_c$ are free amplitude coefficients fitted simultaneously with the GP hyperparameters and the planetary parameters \citep{rajpaul_gaussian_2015, barragan_pyaneti_2022}. The mathematical basis for this rests on the fact that linear operations on a GP, including differentiation, yield another GP with a covariance that can be computed analytically from the original kernel \citep{aigrain_gaussian_2023}, providing a direct link to the FF$'$ method of \citet{aigrain_simple_2012}.
 
The key advantage over a 1D GP fit is that the activity indicator time series provide independent constraints on the hyperparameters, breaking the degeneracy between the activity model and the planetary signal. The $\log R'_\mathrm{HK}$ index, coupling only to $G(t)$, constrains the facular component, while the BIS constrains the spot-driven derivative component. Analysis of eight years of HARPS-N solar data confirms that multi-dimensional GPs combining RVs with the FWHM or $S_\mathrm{HK}$ index provide the most reliable planetary mass recovery across all activity levels, outperforming 1D GP fits especially at long orbital periods and low semi-amplitudes \citep{klein_investigating_2024}. The framework generalises to any number of simultaneous datasets and activity indicators \citep{barragan_pyaneti_2022}, and is the current state-of-the-art for RV analyses of active stars.
 
The framework is implemented in \texttt{pyaneti} \citep{barragan_pyaneti_2022}, which generalises the original two-indicator formulation of \citet{rajpaul_gaussian_2015} to an arbitrary number of activity indicators, each modelled as a linear combination of $G(t)$ and $G'(t)$. In this work, we adopt \texttt{PyORBIT} \citep{malavolta_gaps_2016, malavolta_ultra-short_2018}, which implements the same multi-dimensional formalism with no restriction on the number of simultaneous datasets. \texttt{PyORBIT} evaluates the standard QP kernel through the \texttt{tinygp} backend, and additionally supports the exponential-sine periodic (ESP) kernel, a semiseparable approximation to the QP kernel provided by the S+LEAF package \citep{delisle_efficient_2020, delisle_efficient_2022}, which reduces the computational cost from $\mathcal{O}(N^3)$ to $\mathcal{O}(N)$ in the number of measurements and is advantageous for large multi-instrument datasets.
 
A limitation of the QP kernel is that its hyperparameters have no direct physical interpretation. The FENRIR framework \citep{hara_fenrir_2025} addresses this by deriving the GP covariance function from a physical forward model of active region evolution and rotation, tying the hyperparameters to quantities such as the spot decay timescale and differential rotation rate. This approach is promising but computationally more demanding, and the QP kernel remains the standard choice for most RV analyses.
 
\subsection{Spectral Analysis Methods}
\label{ssec:other_approaches}
 
Beyond GP regression, several approaches operate directly on the spectral time series rather than on derived radial velocity measurements. Line-by-line radial velocity analysis \citep[LBL;][]{dumusque_measuring_2018, artigau_line-by-line_2022, san_nicolas_martinez_tilara_2026} computes the velocity contribution of individual spectral lines separately, exploiting the fact that different lines respond differently to activity-induced distortions. Lines that are strongly affected by magnetic fields or temperature inhomogeneities can be identified and down-weighted, reducing their contamination of the combined radial velocity. A related strategy corrects the spectral time series at the pixel level before computing radial velocities, removing systematic patterns associated with telluric contamination, instrumental drifts, and stellar activity; one example of such a pipeline is YARARA \citep{cretignier_yarara_2021}. Both approaches were developed and validated on the HARPS-N solar data set \citep{Dumusque2021_HARPS-N, AlMoulla_2023}, underlining the central role of solar monitoring in advancing mitigation techniques.
 
Other techniques address the correction of stellar activity by working on the line-shape information directly, separating the activity-driven component from the Doppler shift without relying on a separate activity-indicator time series. The SCALPELS framework \citep{collier_cameron_separating_2021, collier_cameron_mitigating_2022} separates the line-shape-driven component of the radial velocity from the true Doppler shift in the wavelength domain, by projecting the CCF autocorrelation time series onto a basis of shape-driven components identified through singular value decomposition. Because it relies solely on line-shape changes and not on time-domain information, this approach is particularly effective for stars where standard CCF asymmetry diagnostics such as the BIS have insufficient sensitivity, and it allows planetary signals to be recovered even when they fall close to the stellar rotation period. Neural-network approaches have also been applied to the HARPS-N solar data, with \citet{de_beurs_identifying_2022, zhao_improving_2024} demonstrating that, with sufficient training data, injected planetary signals well below the m\,s$^{-1}$ level can be recovered after activity removal. These data-driven methods are complementary to the physically motivated approaches described above, and are likely to become increasingly powerful as solar and stellar monitoring data sets continue to grow.

%% file: Chapters/Fulmar.tex
\chapter{Searching for planetary transits in light curves}
\label{chapter:Fulmar}

Confirming and characterising transiting exoplanet candidates requires ground-based follow-up. Wide-field photometric surveys deliver large samples of candidate signals, but planetary masses, refined radii, and false-positive rejection rely on high-resolution spectroscopy. Ground-based surveys such as HATNet \citep{bakos_system_2002}, WASP \citep{pollacco_wasp_2006}, and KELT \citep{pepper_kilodegree_2007} established this workflow at survey scale, predominantly for hot Jupiters around bright stars. CoRoT \citep{auvergne_corot_2009} and Kepler \citep{Borucki_2010_Kepler} extended transit photometry to space, pushing sensitivity down to sub-Neptune and Earth-sized regimes at the cost of fainter targets. K2 \citep{Howell_2014_K2} and the Transiting Exoplanet Survey Satellite \citep[TESS;][]{Ricker_2015_TESS} returned to bright, nearby stars optimised for radial velocity follow-up.

TESS observations have led to the confirmation of $895$ planets, $\sim14\%$ of known planets, with a further $7\,931$ candidates awaiting validation\footnote{NASA Exoplanet Archive, \url{https://exoplanetarchive.ipac.caltech.edu/docs/counts_detail.html}, accessed May 2026.}.

Most of these candidates cannot realistically be observed using ground-based spectrographs due to the high instrumental time required for an efficient radial velocity follow-up, particularly for small planets around faint stars. Target selection is further complicated by limitations in automated detection pipelines.
The TESS Science Processing Operations Center (SPOC) pipeline \citep{Jenkins2016_SPOC} optimises a single best-fit detection per target and applies fixed masking around identified transits, which can leave additional planets undetected in compact multi-planet systems \citep{Barros2022_TOI-174, Damasso2023-TOI-469}, or produce false positives \citep{TOI-512}. We illustrate both failure modes for TOI-174 (sect.~\ref{sec:TOI-174}), TOI-469 (sect.~\ref{sec:TOI-469}), and the TOI-512 chapter (chap. \ref{chapter:TOI512}).

Efficient prioritisation of candidates for follow-up campaigns therefore requires careful, target-by-target vetting beyond the disposition flags provided by the pipeline. A detailed look at each candidate serves multiple purposes. Refining the transit parameters (orbital period, transit depth, and duration) confirms that the candidate falls within the scientific sample of interest, for example by verifying the planetary radius against the selection threshold. Identifying obvious false positives, such as eclipsing binaries, or systematics misidentified as transits, prevents wasted spectrograph time on targets that will not yield a planet detection. Characterising the stellar variability sets realistic expectations for the radial velocity precision achievable on each target and feeds directly into observing strategy.

\section{\href{https://github.com/astrojose9/fulmar-companion}{FULMAR}: a user-friendly tool to analyse light curves}
\label{sec:fulmar_workflow}


To address these needs, I developed our own pipeline for analyzing light curves. We wanted it to be user-friendly, flexible and built in a modular way, to add functionalities as needed. We called it \fulmar, like the seabird.
It facilitates target selection for radial velocity follow-up by providing transit detection, parameter characterization, and diagnostic outputs that enable informed observing decisions. \fulmar only requires one parameter: a target. Optional parameters can be adjusted to provide more adaptability. \fm is available at \url{https://github.com/astrojose9/fulmar-companion}.

\subsection{Selecting targets}

    Before running \fm, the user can select suitable targets based on the scientific objectives of the study. 
    Given a target or list of targets, \fulmar downloads and analyses the available TESS light curves automatically (see Sect.~\ref{fulmar:target_selection} for examples of target selection in the context of the ESPRESSO WG3 and HARPS-NOMADS programmes).
    
    The user can typically start from established catalogues such as the TESS Objects of Interest (TOI) catalogue\footnote{\url{https://exofop.ipac.caltech.edu/tess/view_toi.php}} or the NASA Exoplanet Archive\footnote{\url{https://exoplanetarchive.ipac.caltech.edu/cgi-bin/TblView/nph-tblView?app=ExoTbls&config=PS}}. We filter targets based on various stellar and planetary parameters to match our science goals. Common selection criteria include orbital period, planetary radius, instellation flux, stellar effective temperature, magnitude, and metallicity.

    
    For TESS candidates specifically, the TOI disposition flag distinguishes between planetary candidates (PC) and confirmed planets (CP), allowing us to prioritize targets based on validation status.
    
    Once the target list is created, it can be analysed with \fm, either in a Jupyter notebook or as script.
    A single target is run with \verb|python fulmar.py -t TARGET|, or a list passed as a \verb|.txt| or \verb|.yaml| file: \verb|python fulmar.py TARGLIST|.
    
\newpage
\subsection{Workflow}

\begin{figure}[htpb]
        \centering
        \includegraphics[width=.9\linewidth]{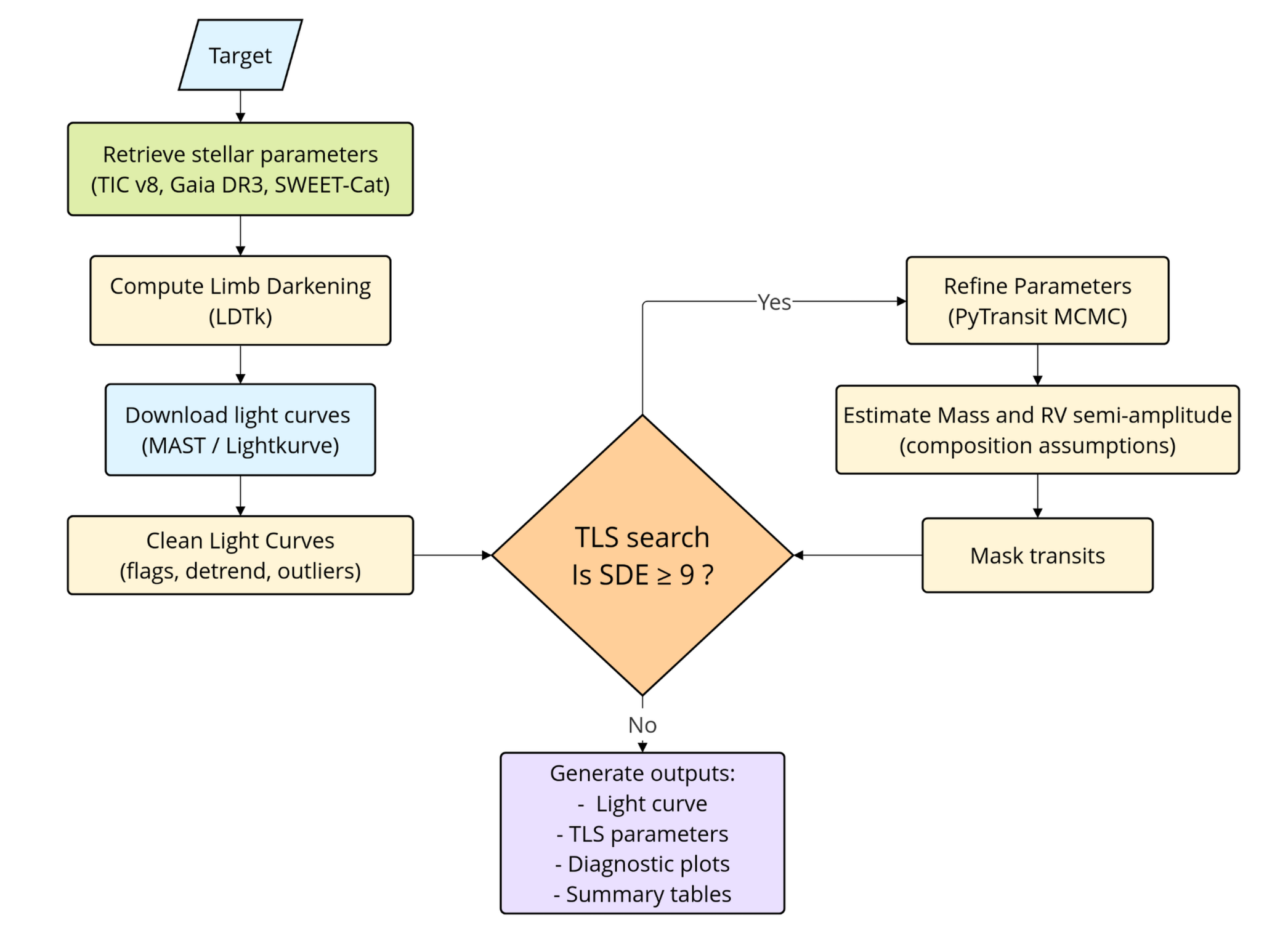}
        \caption{\fulmar workflow overview}
        \label{fig:fulmar-flowchart}
    \end{figure}

    The \fulmar workflow is summarised in Fig.~\ref{fig:fulmar-flowchart}. Starting from a target name, \fulmar first retrieves stellar parameters from TIC~v8 \citep{Stassun2019_TIC}, Gaia~DR3 \citep{Gaia_DR3_2021}, and SWEET-Cat \citep{Sousa_SweetCat2_2021} in order of increasing precision, then computes limb darkening coefficients using LDTk \citep{Parviainen2015_ldtk}.
    
    It downloads the available TESS light curves from MAST using \lk \citep{Lightkurve2018} and cleans them by removing flagged observations, detrending stellar variability with \wt \citep{hippke_wotan_2019}, and removing outliers. It then runs an iterative transit search using TLS \citep{HippkeTLS2019}: if a significant signal is found (SDE~$\geq 9$), it is subjected to automated vetting checks including odd/even transit depth consistency, individual transit depth scatter, and a secondary eclipse test at phase 0.5.
    
    Signals that pass vetting have their transit parameters refined with a PyTransit \citep{Parviainen2015} MCMC fit, a planet mass and RV semi-amplitude are estimated from composition assumptions, and the transit is masked before the next iteration. A phase-folded transit plot is generated for visual inspection. The loop continues until no significant signal remains, at which point the remaining outputs are generated.
    
    
\subsection{Stellar parameters}
\label{sec:fulmar_stellar_params}


    Stellar parameters inform transit analysis and planetary characterization. The transit shape is affected by limb darkening, which depends on the stellar effective temperature \teff, surface gravity \logg, and metallicity \feh. The parameter space for plausible orbits is constrained by the Roche limit, which depends on \rstar and \mstar. In addition, derived planetary parameters scale directly with the stellar parameters.

    \subsubsection{Retrieval from catalogues}

    We retrieve stellar parameters from multiple sources using \texttt{astroquery} \citep{astroquery2019} to ensure reliability and completeness. Our approach follows a hierarchical strategy that prioritizes high-quality spectroscopic parameters when available, while maintaining broad coverage through photometric catalogues. Alternatively, the user can enter the parameters manually.
        
    \textbf{TESS Input Catalog}
    
        The TESS Input Catalog (TIC v8) is an all-sky catalogue of stellar properties compiled specifically for TESS target selection and data processing \citep{Stassun2019_TIC} . It combines photometry from multiple surveys (Gaia DR2, 2MASS, WISE, etc.) with stellar models to provide fundamental parameters including \teff, \logg, \Rstar, \Mstar, and \feh for over 1 billion stars. When available, TIC incorporates spectroscopic parameters from the literature.        
        However, as described in \citet{Stassun2019_TIC}, TIC parameters have known limitations. The catalogue relies on photometric estimates and model-dependent relations, which can introduce systematic uncertainties. For FGK stars, TIC parameters are generally reliable within $\sim$200\,K in \teff\ and $\sim$20\% in radius, but uncertainties can be larger for cooler stars. Furthermore, TIC does not always reflect the most recent spectroscopic measurements available in the literature.

    \textbf{Gaia DR3}
    
        We then query Gaia DR3 \citep{Gaia_DR3_2021} to supplement and improve upon TIC parameters. From the \texttt{astrophysical\_parameters} table, we retrieve \teff, \logg, and stellar radius derived by the GSP-Phot module \citep{Andrae2023, Fouesneau2023}. GSP-Phot analyzes BP/RP spectra combined with parallax and apparent magnitude using forward modelling with stellar atmosphere models.
    
        Gaia DR3 provides parameters for over 470 million sources \citep{Fouesneau2023}, offering much broader coverage than spectroscopic surveys. For FGK stars, Gaia parameters are generally reliable, with typical uncertainties of $\sim$100-200\,K in $T_{\text{eff}}$ and $\sim$5-10\% in radius.

        Gaia spectroscopic parameters can be less reliable for cool stars ($T_{\text{eff}} < 4000$\,K). Systematic offsets and increased uncertainties arise from the limited information content in low-resolution BP/RP spectra \citep{Fouesneau2023}. In such cases, we retain TIC parameters.
    
    \textbf{SWEET-Cat}
    
        Finally, we query SWEET-Cat \citep{Sousa_SweetCat2_2021}, a catalogue of stellar parameters derived from high-resolution spectroscopy for exoplanet host stars. SWEET-Cat provides homogeneously analyzed parameters primarily from HARPS, ESPRESSO, and similar high-precision spectrographs. When available, SWEET-Cat parameters supersede those from Gaia and TIC, as they typically achieve superior precision: $\sim$50\,K in $T_{\text{eff}}$, $\sim$0.05\,dex in $\log g$, and $\sim$0.03\,dex in [Fe/H].
    
        While SWEET-Cat coverage is limited compared to all-sky surveys, it provides the most reliable parameters available for confirmed exoplanet hosts and high-priority RV targets.

    \subsubsection{Computing limb darkening coefficients}

        We compute Limb darkening coefficients using the LDTk package \citep{Parviainen2015_ldtk}. LDTk infers coefficients for a given LD law using synthetic stellar spectra \citep{Husser2013}, the instrument bandpass, and stellar parameters (\teff, \logg, \feh) with their uncertainties to calculate probability distributions for the LD coefficients. We compute coefficients in both the standard quadratic parametrization (for Transit Least Squares (TLS)) and the triangular sampling parametrization \citep{Kipping2013} (for PyTransit). The triangular parametrization ensures physically plausible coefficient combinations by enforcing constraints that prevent unphysical limb brightening (Sect. \ref{intro:limb-darkening}).

    All retrieved stellar parameters are stored in a dictionary structure with keys indicating their source, ensuring traceability for subsequent analysis.

\subsection{Downloading the light curves}

    While \fulmar can also be used for Kepler and K2 observations, and will be easily adapted to PLATO data, we will focus on the analysis of TESS photometry in this work.
    
    TESS observations are processed by the Science Processing Operation Center (SPOC) \citep{Jenkins2016_SPOC} at NASA Ames Research Center and are publicly available in the TESS archive of the Mikulski Archive for Space Telescopes (MAST). We retrieve light curves using the \lk Python package \citep{Lightkurve2018}.

    We use the Pre-search Data Conditioning Single Aperture Photometry (PDCSAP) which corrects instrumental systematics common to all stars in the same CCD \citep{PDCSAP2012, PDCSAP2012II, PDCSAP2014}. 
    For selected targets, the SPOC pipeline produces light curves at multiple cadences: 20-second for asteroseismology and 2-minute for exoplanet studies. We use 2-minute cadence data, which provides sufficient temporal resolution to detect planetary transits while maintaining manageable data volumes \citep{Ricker_2015_TESS}.

\subsection{Pre-processing the light curves}
\label{fulmar:proprocess}

    Before searching for transits, we apply several cleaning steps to remove low-quality data and correct for trends caused by stellar variability or residual systematics. We begin by removing observations flagged by the SPOC pipeline as potentially problematic\footnote{\url{https://outerspace.stsci.edu/spaces/TESS/pages/14563420/2.0+-+Data+Product+Overview}}. The SPOC quality flags identify (QFs) issues such as spacecraft momentum dumps, cosmic ray hits, stray light from Earth or the Moon, and detector anomalies. We exclude all observations with non-zero quality flags to ensure we analyse only high-quality photometry.
    
    Light curves commonly show variability caused by stellar activity and residual instrumental systematics. These variations typically occur on timescales longer than typical planetary transits, allowing us to remove them while preserving transit signals. 
    We detrend each sector using the robust time-windowed bi-weight method implemented in the \wt package \citep{hippke_wotan_2019}. The window length is set to three times the maximum transit duration for a central circular orbit at the longest searchable period, ensuring the transit signal is not suppressed by the detrending. When no maximum period is specified, a default window of 0.75~days is used, which is appropriate for periods up to $\sim$40~days around a Sun-like star.
    We record the standard deviation of the light curve before and after detrending to quantify the stellar variability level, which aids in prioritizing targets for radial velocity follow-up.
    
    Outliers may remain after detrending. We identify outliers as data points deviating by more than 5$\sigma$ from the median flux level. While removing upper outliers is straightforward through sigma clipping, applying the same approach below the light curve risks removing genuine transit signals. Sequences of three or more consecutive low outliers are extremely unlikely to occur by chance and are therefore assumed to be of physical origin. We preserve these sequences while removing isolated low outliers.
    
\subsection{Iterative transit search}

\begin{figure}[h!]
        \centering
        \includegraphics[width=\textwidth]{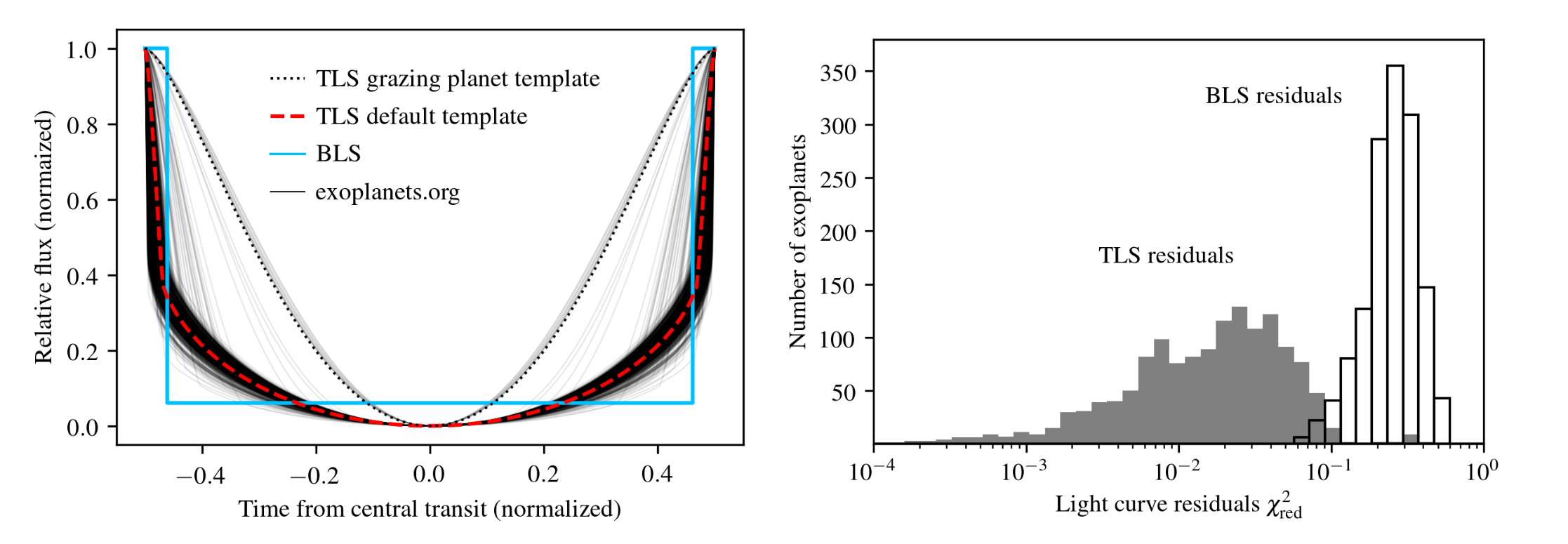}
        \caption{"\textit{Left panel}: transit light curves for all 2346 transiting Kepler planets from the Exoplanet Orbit Database (as of 1 November 2018) with $R_p/R_s<0.05\sim5.4R_\oplus/R$(black lines, one per planet). The default template for TLS is shown with a red dashed line and the optional grazing planet template is shown with a black dotted line. The best-fitting box is shown as a light blue solid line for comparison. \textit{Right panel}, gray histogram: reduced $\chi^2$ residuals between the TLS default (median) transit template and the real transit light curves in the left panel. Open histogram: reduced $\chi^2$ residuals between the box and the real transit light curves. The separation between the two histograms confirms that the TLS default transit template is a substantially better match to the observations than a box in $>99$\% of the cases". From \citet{HippkeTLS2019}}
        \label{fig:TLS_BLS_res}
    \end{figure}

    We search for periodic transit signals using the Transit Least Squares (TLS) algorithm\footnote{We use the implementation by Geert Jan Talens. \url{https://github.com/talensgj/tls}. It corrects a bad behaviour of TLS that can happen for very short periods. \url{https://github.com/hippke/tls/issues/110}} \citep{HippkeTLS2019}. TLS improves upon the traditional Box Least Squares (BLS) method \citep{Kovacs2002BLS} by incorporating realistic transit shapes from the \citet{Mandel2002} model rather than box-shaped signals, and by computing detection statistics that account for the number of transit events and their phase coverage. This approach reduces false positives from systematic features, making TLS more reliable than BLS for detecting any type of transiting planet, and small planets in particular (Fig. \ref{fig:TLS_BLS_res}). 

    For each iteration, we run TLS on the light curve using the stellar radius, stellar mass, and limb darkening coefficients retrieved earlier. These parameters optimize the search grids for period and transit duration, with the Roche limit setting the minimum searchable period. TLS folds the light curve and fits the folded data with a transit model for each trial period.
    For each candidate signal, TLS computes a Signal Detection Efficiency (SDE), defined as the peak of this spectrum normalised by its standard deviation, providing a measure of detection significance relative to the noise floor. We consider signals with $SDE>9$ as candidate detections. Empirical thresholds for transit detection range from SDE > 6 \citep{Dressing2015}, SDE > 6.5 (Livingston et al. 2018a), SDE > 7 \citep{Siverd12}, SDE > 9 \citep{Crossfield2016_K2_SDE, Vanderburg2016_K2_SDE, Hippke2019_TLS_survey}, to SDE > 10 \citep{Wells2018}.

\begin{figure}[h]
        \centering
        \includegraphics[width=0.62\linewidth]{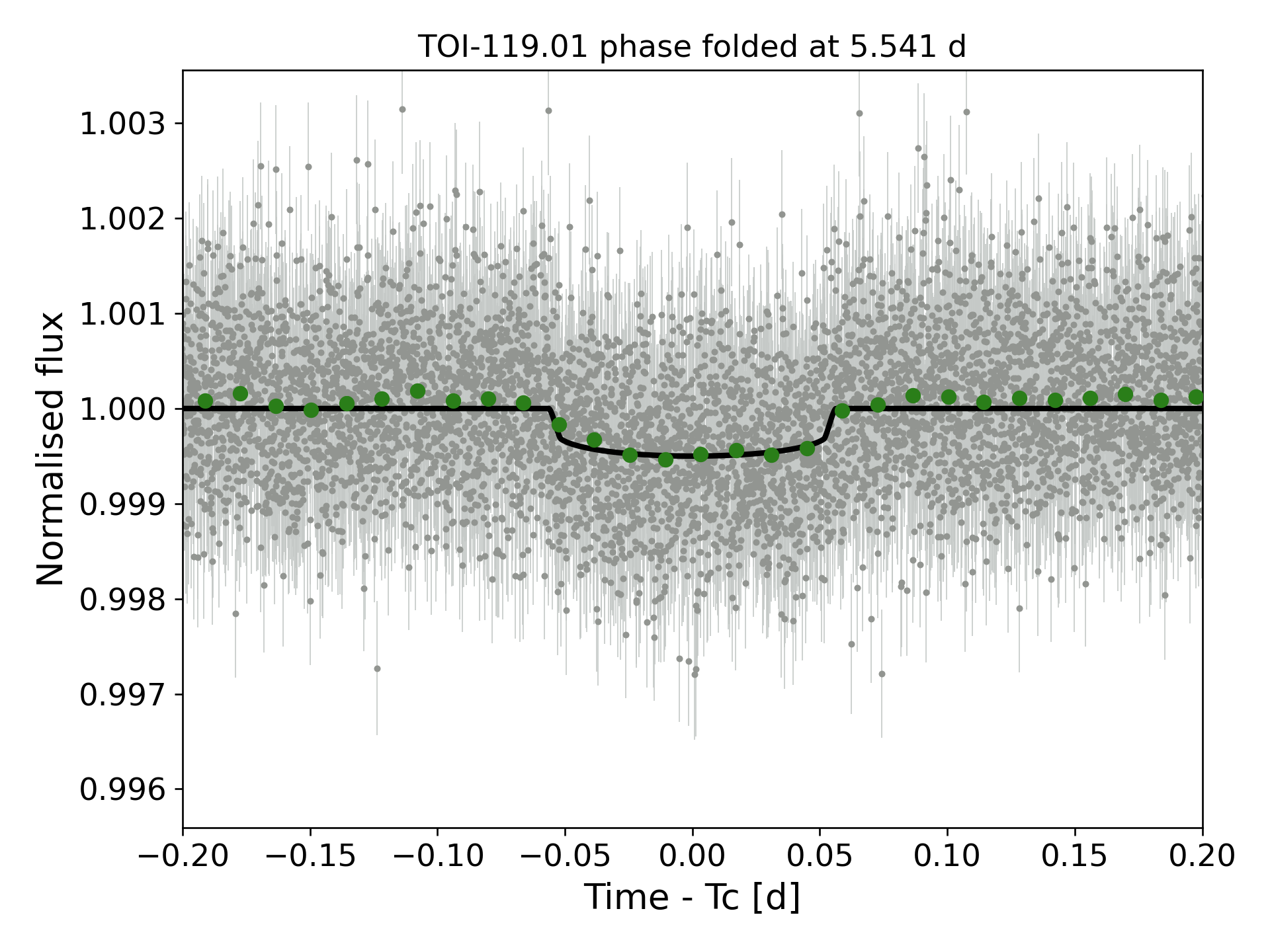}
        \caption{Auto-generated phase-folded transit plot of the first detection in the TOI-119 system.}
        \label{fig:toi-119_01}
    \end{figure}

    While TLS excels at transit detection, its grid-based duration optimization can underestimate transit durations. Once a significant transit is detected, we refine all transit parameters using PyTransit \citep{Parviainen2015}, which computes transit light curves with quadratic limb darkening and performs Markov Chain Monte Carlo sampling to derive posterior distributions for the transit parameters. We assume circular orbits for this initial characterization, fitting for the mid-transit time $T_0$, orbital period $P$, planet-to-star radius ratio $k$, and impact parameter $b$. The limb darkening coefficients are treated as Gaussian priors centered on the q-space LDTk values with their uncertainties, while we place uniform priors on $k^2$ (the square of the planet-to-star radius ratio, proportional to the transit depth) and stellar density $\rho_\star$ (which, combined with the orbital period, constrains the scaled semi-major axis via Kepler's third law). These results are used to estimate the planet mass and predicted RV semi-amplitude from composition assumptions. A phase-folded transit plot is saved for each detection to allow visual inspection of the fit quality and to identify any remaining systematics before proceeding (Fig. \ref{fig:toi-119_01}).

    After fitting each candidate, we mask the in-transit data with a buffer of 1.4 $\times$ the fitted duration to ensure complete removal of the transit signal, and iterate the search to detect additional planets in the system. The process repeats until no significant signal remains (SDE <9), with a maximum of 10 iterations as a safety measure to prevent runaway searches. 

\subsection{Outputs}
\label{sec:fulmar_outputs}

    For each target, \fulmar produces a set of outputs organised into four directories.
    
    \textbf{Plots} (\texttt{plots/}) contains a per-sector light curve showing the PDCSAP flux, the detrending trend, and the 1-day binned flux (Sect.~\ref{sec:fulmar_workflow}). For each detected signal, a TLS periodogram is saved at full period range and zoomed to 40~days for readability. A phase-folded transit plot from the PyTransit fit is also produced for each candidate.
    
    \textbf{TLS} (\texttt{tls/}) contains the full TLS result for each iteration serialised as a JSON file, including the period grid, SDE spectrum, folded light curve, and transit parameters. These files allow the search to be reproduced and inspected without re-running the analysis.
    
    \textbf{PyOrbit} (\texttt{pyorbit/}) contains the light curve files and configuration needed to proceed directly to a joint photometric and radial velocity fit. Four light curve files are exported in the \texttt{ascii.commented\_header} format expected by \texttt{PyORBIT} \citep{malavolta_gaps_2016, malavolta_ultra-short_2018}: the detrended PDCSAP flux used for the transit search, the normalised PDCSAP flux, the normalised SAP flux, and the out-of-transit normalised SAP and PDCSAP fluxes binned to a 4-hour cadence. The latter are useful as a photometric activity baseline in the joint fit. A \texttt{PyORBIT} YAML configuration file is also generated, pre-populated with the orbital period and transit epoch as Gaussian priors and boundaries derived from the PyTransit fit, for each detected planet.
    
    \textbf{Summary} (\texttt{summary.txt}) is a human-readable table listing the detected planets with their periods, radii, and estimated RV semi-amplitudes for two composition assumptions. It provides a quick overview of the system to inform the radial velocity observing strategy.
    A machine-readable version of the same results is also saved as an ECSV file, containing the full set of TLS and PyTransit parameters with their uncertainties for all detected candidates.

\subsection{Application: Target selection for ESPRESSO and HARPS-NOMADS}
    \label{fulmar:target_selection}

        The main goal of the WG3 (Sect. \ref{sec:ESPRESSO}) was to follow-up the most interesting K2 and TESS exoplanet candidates to probe the transition range between rocky and gas-rich exoplanets (Sect. \ref{intro:radius-valley}) .
        The sample was initially selected from K2 or TESS confirmed or validated planet candidates with $R_{p}<2\, R_\oplus$ with no precise mass measurement available, orbiting bright ($V\leq 14.5$) stars \citep{Pepe_espresso_vlt_2021}. The radius criterion was relaxed to $R_{p}<4\, R_\oplus$ for planets in the 50-200 $S_\oplus$ instellation range, where sub-Neptunes and rocky super-Earths coexist \citep{Fulton2017}. 
        We used \fulmar to select suitable targets before each ESO period.
        The WG3 sub-program led to the detection of 64 planets in 29 systems, with some more planets yet to be published \citep{hobson_small_2026}.


    The HARPS-NOMADS program (programs 108.21YY.001 and 108.21YY.002; PI Armstrong) aims to significantly increase the number of planet confirmations in the Neptune desert (see Sect. \ref{intro:sec:Neptune_desert}) with precise masses and radii. It uses HARPS to follow-up TESS candidates inside and around the Neptune desert, aiming to characterise them in a homogeneous and statistically significant way. The HARPS-NOMADS collaboration led to the study and analysis of systems in a previously underexplored region of the exoplanet parameter space. 
    As part of our involvement in the HARPS-NOMADS collaboration, \fulmar was used during the target selection process. This observing program is aimed at validating, characterizing, and conducting comprehensive statistical analyses of Neptune-sized exoplanets in tight orbital configurations identified by the \tess mission \citep{armstrong_discovery_2023, hawthorn_toi-908_2023, lillo-box_toi-969_2023, osborn_toi-332_2023, hacker_toi-2374_2024, Castro-Gonzalez2024-TESS-cont}.

\subsection{Application: HD~23472}
\label{sec:TOI-174}

We used \fulmar to explore the HD~23472 system, later published in \citet{Barros2022_TOI-174}. We detected a fifth transiting planet that was missed by the official TESS pipeline. TOI-174 is a high-proper motion K3.5V star \citep{gray_contributions_2006} with $V = 9.72$~mag \citep{Tycho-2Hipparcos}. TESS observed TOI-174 (TIC~425997655, HD~23472) in Sectors 1, 2, 3, 4, and 11 during the first year, and in Sectors 29, 30, 31, and 34 of the extended mission.

\begin{figure}[h!]
    \centering
    \includegraphics[width=\textwidth]{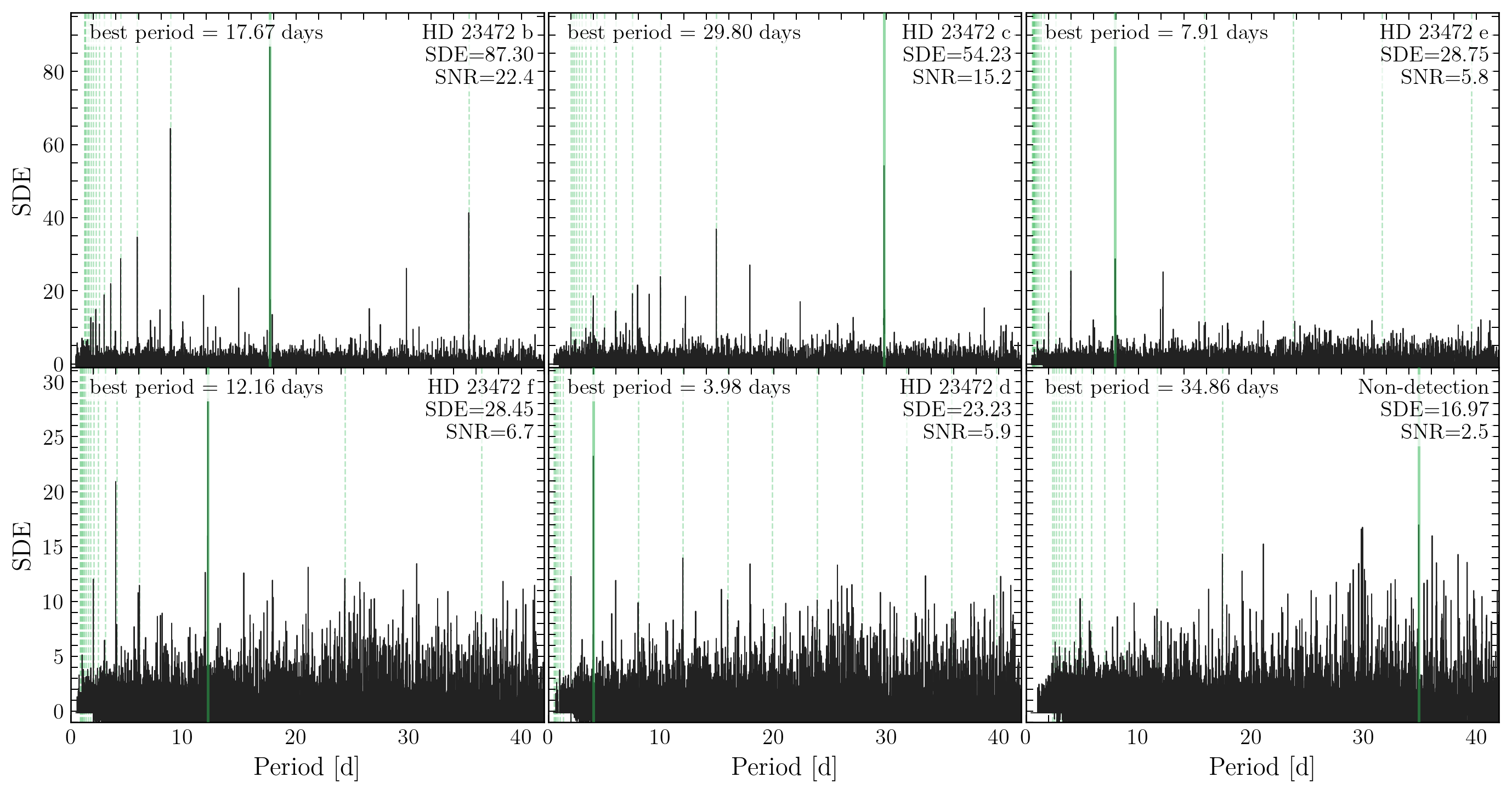}
    \caption{SDE periodograms from the iterative TLS transit search on HD~23472, shown after masking each previously detected transit. Panels 1--5 correspond to the five detected planets in detection order (b, c, e, f, d); the final panel shows the first non-detection, rejected based on insufficient signal-to-noise ($\mathrm{SNR} = 2.5$) at $P = 34.863$~days. The period axis is cut at 42~days as all detected signals have $P < 40$~days.}
    \label{fig:TLS-40d}
\end{figure}

We analysed the light curve iteratively using TLS, recovering five periodic signals with $\mathrm{SDE} > 9$. The detections proceeded in the following order: HD~23472b ($P = 17.667$~days, $\mathrm{SDE} = 87.30$), HD~23472c ($P = 29.798$~days, $\mathrm{SDE} = 54.23$), HD~23472e ($P = 7.908$~days, $\mathrm{SDE} = 28.75$), HD~23472f ($P = 12.162$~days, $\mathrm{SDE} = 28.45$), and HD~23472d ($P = 3.977$~days, $\mathrm{SDE} = 23.23$). The first two correspond to HD~23472b and HD~23472c, previously confirmed with HARPS \citep{Trifonov2019}. The signals at 12.162 and 3.977~days were flagged as planetary candidates by the TESS project (TOI~174.03 and TOI~174.04). The fifth signal recovered by \fulmar, HD~23472e at 7.908~days, was the planet missed by the official TESS pipeline; its proximity to HD~23472d's transit and near 2:1 resonance with it made it particularly challenging to detect with fixed-mask approaches. The first non-detection, at $P = 34.863$~days, was rejected on the basis of insufficient signal-to-noise ($\mathrm{SNR} = 2.5$), confirming that no further significant periodic transit signals are present in the data. Figure~\ref{fig:TLS-40d} shows the SDE periodograms from each iteration.

The iterative masking strategy is key to detecting all five signals. After each detection, the in-transit data are masked using parameters optimised by the PyTransit MCMC fit, and TLS is run again on the remaining data. Precise masking is critical in compact multi-planet systems: HD~23472e has a period approximately twice that of HD~23472d, so masking with an incorrectly estimated duration risks suppressing part of the shorter-period signal as well. The official SPOC pipeline applies a fixed mask based on a single best-fit detection, which we suspect led to the non-detection of HD~23472e. By refining the transit duration with an MCMC fit before masking, \fulmar avoids unnecessary removal of out-of-transit data and preserves the sensitivity of subsequent iterations.

The best-fitting parameters for all five planets from the \fulmar analysis are listed in Tables~\ref{tab:TOI-174_plan_params1} and~\ref{tab:TOI-174_plan_params2}. Following the subsequent confirmation of all five planets by \citet{Barros2022_TOI-174}, we adopt the designations HD~23472b through HD~23472f as defined in that work throughout this thesis.

\begin{figure}[h!]
    \centering
    \includegraphics[width=\textwidth]{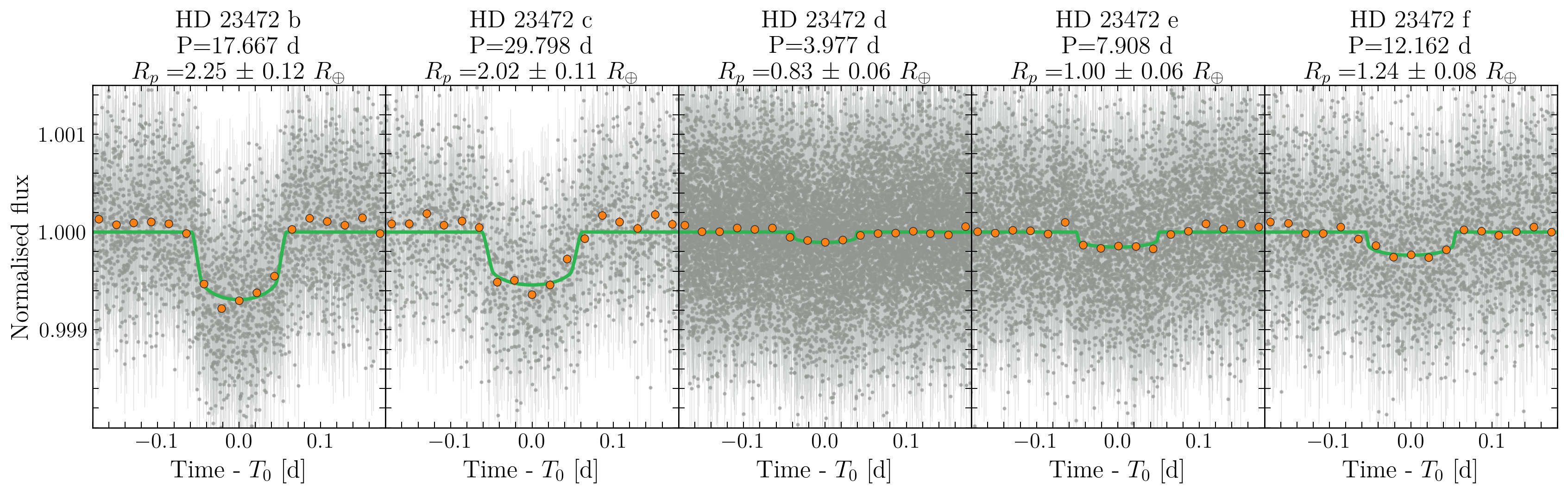}
    \caption{Phase-folded transits of the five planets in the HD~23472 system, from left to right: HD~23472b, HD~23472c, HD~23472d, HD~23472e, and HD~23472f. Grey points show the 2-minute cadence TESS photometry, orange points show the data binned to 25 phase bins, the green line shows the best-fit PyTransit model.}
    \label{fig:phasefolded}
\end{figure}

\begin{table}[h!]
    \caption{Characterisation of the planets around HD~23472 from \fulmar PyTransit MCMC fitting. Part 1.}
    \centering
    \begin{tabular}{l c c c}
    \hline
    \hline
        Parameter & HD~23472b & HD~23472c & HD~23472d \\
    \hline
        Fitted:\\
        Period [d]
            & $17.667131 \pm 0.000046$
            & $29.797567 \pm 0.000173$
            & $3.976664 \pm 0.000032$ \\\\
        $T_0$ [BTJD]
            & $1325.3280 \pm 0.0015$
            & $1340.3039 \pm 0.0021$
            & $1326.0241 \pm 0.0044$ \\\\
        $R_p/R_\star$
            & $0.02827 \pm 0.00122$
            & $0.02534 \pm 0.00117$
            & $0.01040 \pm 0.00063$ \\\\
        Duration [h]
            & $2.804 \pm 0.078$
            & $2.973 \pm 0.107$
            & $1.906 \pm 0.169$ \\\\
        $b$
            & $0.878 \pm 0.044$
            & $0.892 \pm 0.031$
            & $0.774 \pm 0.076$ \\\\
        Depth [ppm]
            & $799 \pm 69$
            & $642 \pm 59$
            & $108 \pm 13$ \\\\
        Derived:\\
        $R_p$ [$\mathrm{R}_\oplus$]
            & $2.251 \pm 0.122$
            & $2.017 \pm 0.114$
            & $0.828 \pm 0.057$ \\\\
    \hline
    \end{tabular}
    \label{tab:TOI-174_plan_params1}
\end{table}

\begin{table}[h!]
    \caption{Characterisation of the planets around HD~23472 from \fulmar PyTransit MCMC fitting. Part 2.}
    \centering
    \begin{tabular}{l c c c}
    \hline
    \hline
        Parameter & HD~23472e & HD~23472f & \\
    \hline
        Fitted:\\
        Period [d]
            & $7.907603 \pm 0.000087$
            & $12.162234 \pm 0.000076$ & \\\\
        $T_0$ [BTJD]
            & $1330.8340 \pm 0.0080$
            & $1335.7457 \pm 0.0041$ & \\\\
        $R_p/R_\star$
            & $0.01250 \pm 0.00059$
            & $0.01555 \pm 0.00084$ & \\\\
        Duration [h]
            & $2.524 \pm 0.212$
            & $2.705 \pm 0.115$ & \\\\
        $b$
            & $0.773 \pm 0.073$
            & $0.777 \pm 0.058$ & \\\\
        Depth [ppm]
            & $156 \pm 15$
            & $242 \pm 26$ & \\\\
        Derived:\\
        $R_p$ [$\mathrm{R}_\oplus$]
            & $0.995 \pm 0.057$
            & $1.238 \pm 0.078$ & \\\\
    \hline
    \end{tabular}
    \label{tab:TOI-174_plan_params2}
\end{table}

    \subsubsection{Impact}
    
    The discovery of HD~23472e, missed by the official TESS pipeline, proved consequential for the characterisation of the system. The subsequent joint analysis with ESPRESSO radial velocities \citep{Barros2022_TOI-174} revealed that HD~23472 hosts two of only eight known super-Mercuries: planets d and e have iron core mass fractions of 30--60\%, with Si/Fe and Mg/Fe ratios significantly lower than those of the host star.
    By contrast, the three outer planets have core mass fractions below 20\%, consistent with Earth-like compositions. This compositional gradient within a single compact system is unusual and continues to motivate planet formation modelling.
    
    Within the ESPRESSO WG3 sample, HD~23472 d, e, and f hold the record for the smallest RV semi-amplitudes detected, all at $29$--$30$~cm\,s$^{-1}$ \citep{hobson_small_2026}, demonstrating both the precision of ESPRESSO and the importance of identifying all transiting signals before committing to an intensive follow-up campaign. As of December 2025, \citet{Barros2022_TOI-174} has accumulated 35 citations.

\subsection{Application: TOI-469/HIP 29442}
\label{sec:TOI-469}

    We analysed the TESS light curve of the K-type main sequence star HIP~29442 (TIC~33692729, TOI-469) as part of the study published in \citet{Damasso2023-TOI-469}. The system had been identified as a host of a single planetary candidate (TOI-469.01, $P = 13.6$~days, $R_p = 3.3$~\rearth) by \citet{Giacalone2021}, with a preliminary mass of $5.8 \pm 2.4$~\Mearth\ from Keck-HIRES radial velocities \citep{akana_murphy_tess-keck_2023}. The properties of this short-period sub-Neptune sized planet made it a compelling target for additional characterization using ESPRESSO within the framework of the Guaranteed Time Observations (GTO) Consortium. The analysis of the ESPRESSO radial velocity data not only confirmed TOI-469.01's planetary status but also revealed evidence for two additional periodic signals in the system which were not detected by previous analyses, motivating a detailed re-analysis of the TESS light curve with \fulmar.


    HIP~29442 was observed by \tess during Sector~6 (2018 December 11 -- 2019 January 7) and Sector~33 (2020 December 17 -- 2021 January 13) on Camera~2 at 2-minute cadence. The observations were processed by the SPOC pipeline \citep{Jenkins2016_SPOC} and retrieved through \lk \citep{Lightkurve2018}. We used the PDCSAP flux \citep{PDCSAP2012, PDCSAP2012II, PDCSAP2014}, removing all observations with non-zero quality flags. The resulting light curve comprises 32\,149 two-minute exposures with a median uncertainty of 533~ppm.
    
\begin{figure}
        \centering
        \includegraphics[width=1\linewidth]{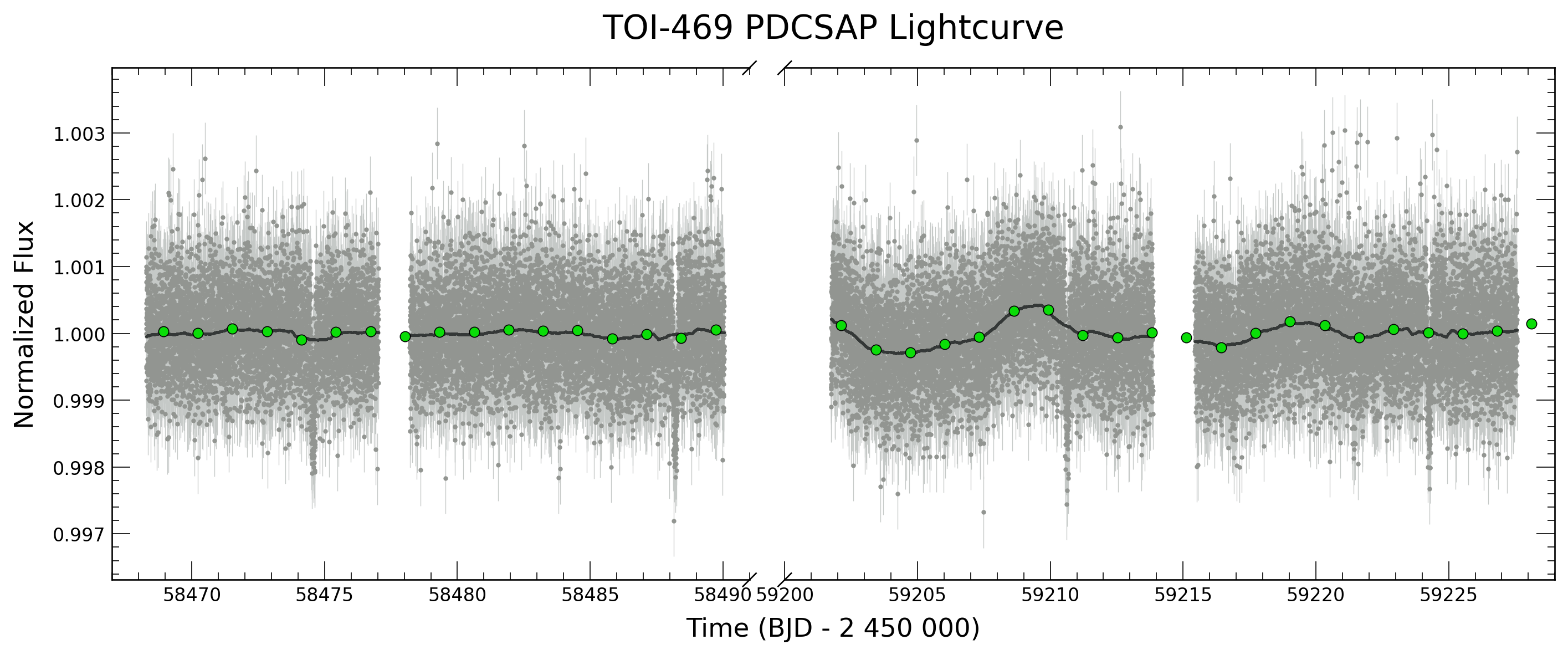}
        \caption{Raw TESS PDCSAP Lightcurve of TOI-469 in S6 and S33, with 2 minute data shown in light gray and 1.3-day binned data shown in green. The GP model used to detrend the stellar activity is shown in dark gray.}
        \label{fig:TOI-469_lc}
    \end{figure}

    Some stellar variability is present. To account for this, we modelled the activity using an earlier version of \fulmar that implemented GP detrending via a \texttt{RotationTerm} kernel \citep{celerite1, celerite2} combining two SHO terms to capture stochastic variability and rotational modulation sampled with the NUTS sampler \citep{Hoffman2011_NUTS} through the \texttt{exoplanet} package \citep{exoplanet:joss} using two chains with 2500 tuning steps and 2500 draws each. The model was trained on a 44-minute binned version of the PDCSAP light curve to avoid fitting short-period variations, and the best-fit trend was interpolated and subtracted from the original cadence data.
    This detrending was performed using an earlier version of \fulmar that relied on \texttt{PyMC3} \citep{exoplanet:pymc3} for GP sampling. This functionality has not yet been ported to the current version.
    The light curve and GP trend are shown in Fig.~\ref{fig:TOI-469_lc}.
    
    As this initial correction does not account for transits, it can deform or suppress them and cannot be used for full transit parameter characterisation \citep{barros_improving_2020}.
    
    

    An iterative TLS search on the GP-detrended light curve recovers the TOI-469b signal with SDE~$= 29.16$. We modelled the transit using \texttt{starry} \citep{starry2019} with a quadratic limb darkening law \citep{Kipping2013}, fitting a circular orbit to data within 0.25~days of each mid-transit time. After masking the TOI-469b transits, a second TLS search reveals a signal at $P \sim 3.54$~days with SDE~$= 12.31$. A third search, after masking those transits as well, yields a peak at $P \sim 6.43$~days with SDE~$= 7.06$. Although this falls below our standard threshold of SDE~$> 9$, the signal is independently detected in the ESPRESSO radial velocity data, providing the corroboration needed to accept it as a genuine detection. The first non-detection yields a forest of peaks above 17~days with SDE~$= 6.46$ and no counterpart in the radial velocity data.

    \begin{figure}
        \centering
        \includegraphics[width=0.328\linewidth]{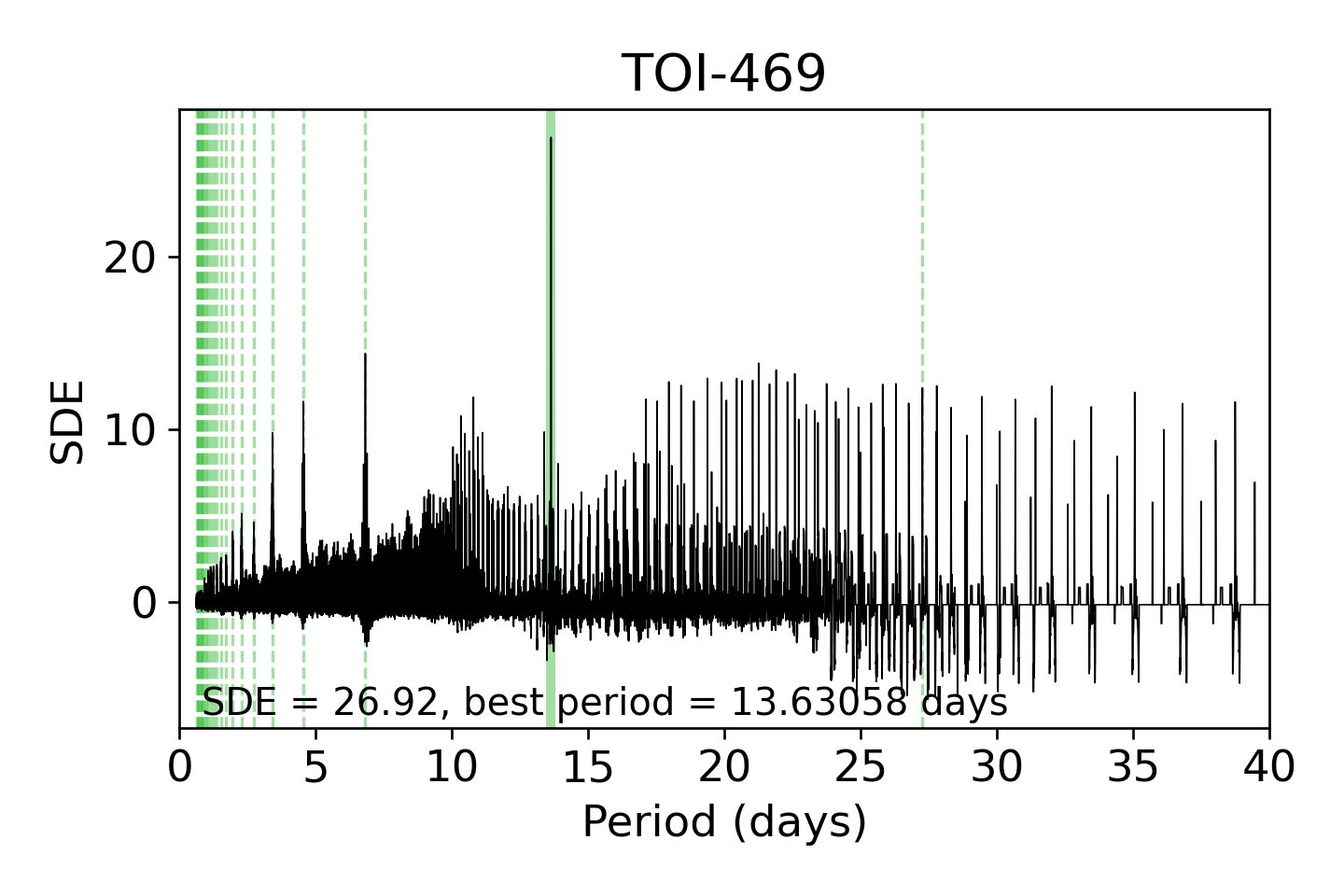}
        \includegraphics[width=0.328\linewidth]{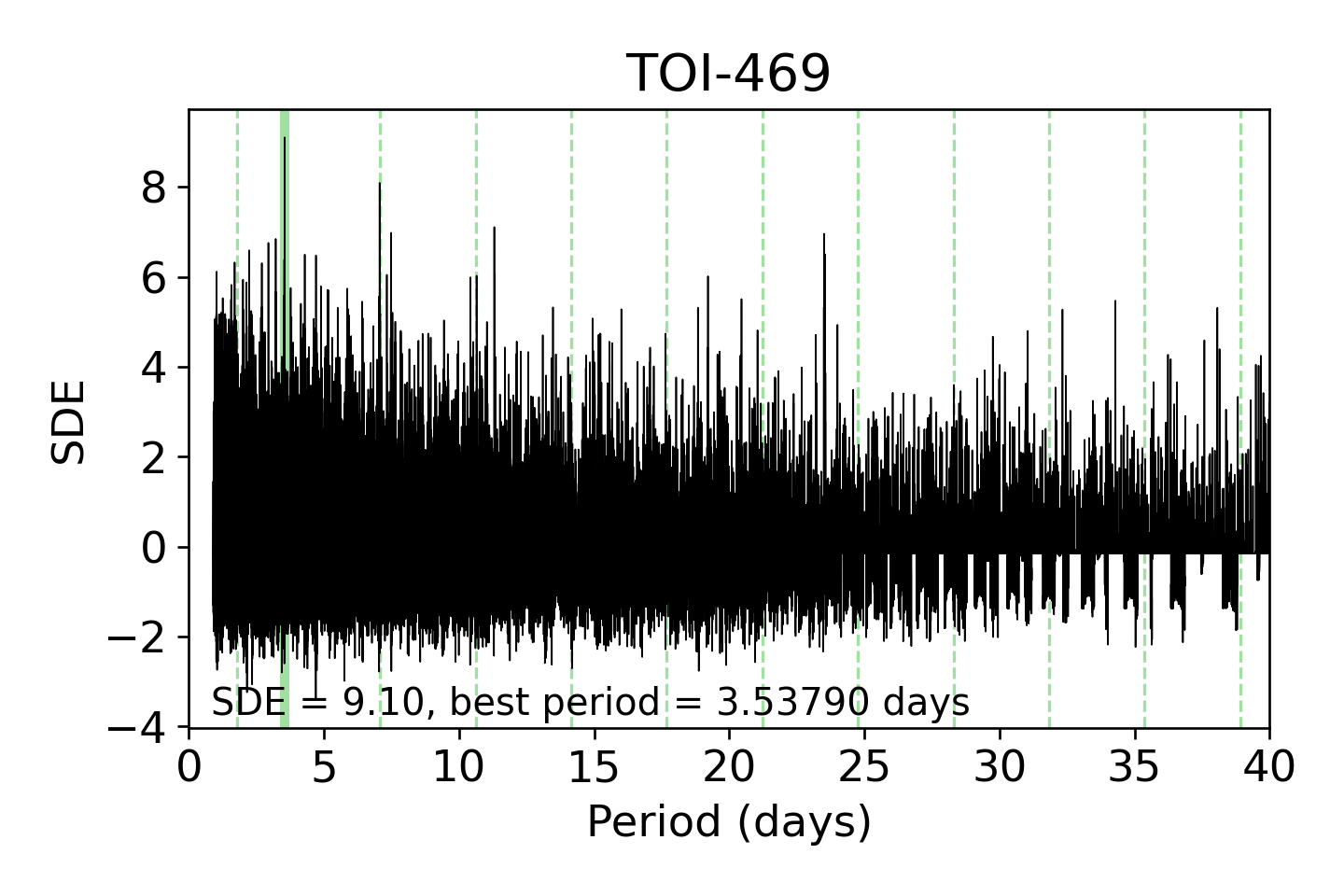}
        \includegraphics[width=0.328\linewidth]{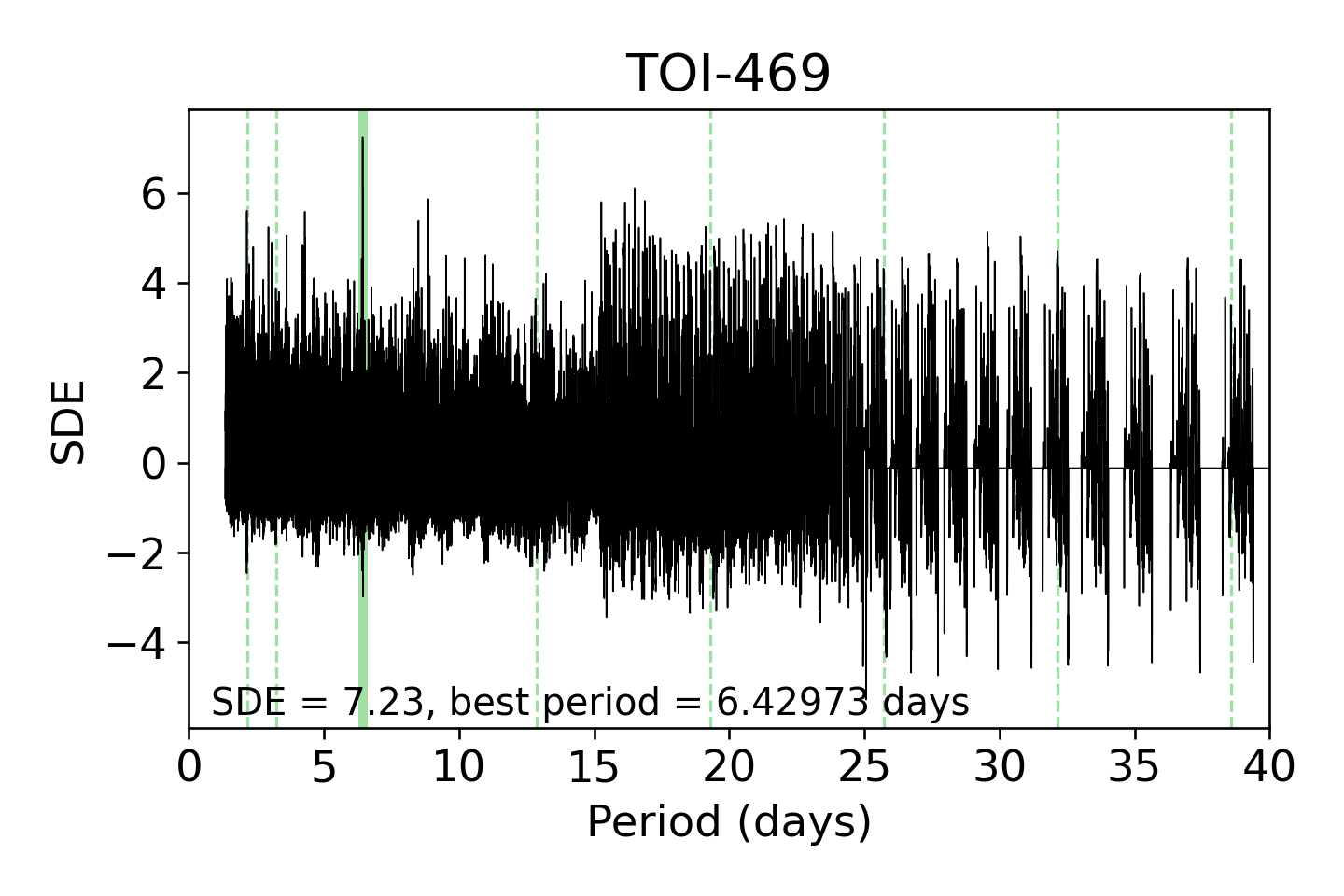}
        \caption{Iterative TLS periodograms of the detrended TESS light curve for the three planets. The green dashed lines correspond to the harmonics of the orbital periods.}
        \label{fig:TLS TOI-469}
    \end{figure}
    

    To mitigate the effect of the GP detrending on the transit shapes, all the detected transits were masked, and the stellar activity was modelled again using the approach as above, interpolating across the gaps. The final TLS periodograms, run on this transit-masked and redetrended light curve, are shown in Fig.~\ref{fig:TLS TOI-469}. The SDE of the signals at $P = 3.54$~days and $P = 6.43$~days increased to 18.4 and 8.9 respectively, confirming both detections. TOI-469b has a radius of $\sim 3.6$~\Rearth, placing it above the radius valley as a sub-Neptune. The two inner planets, TOI-469c ($1.55~$\Rearth) and TOI-469d ($1.42~$\Rearth), lie below the gap in the super-Earth regime. Their orbital periods are in perfect agreement with the periods identified in the ESPRESSO radial velocity analysis. Hereafter, we label TOI-469c and TOI-469d  the planets with the shortest and intermediate orbital periods, respectively.

    \begin{table}[h]
    \label{tab:TOI-469}
    \centering
    \caption{Planetary parameters of the transiting planets in the TOI-469 system}
    \begin{tabular}{l c c c}
    \hline
    \hline
        Parameter & TOI-469b & TOI-469c & TOI-469d \\
        \hline
        Fitted: & & &\\
        Period [days] & $13.630855 \pm 2.7 \cdot 10^{-5}$ & $3.537943_{-3.1\cdot10^{-5}}^{+3.3\cdot 10^{-5}}$ & $6.42976 \pm 1.6\cdot 10^{-5}$ \\

        Radius ratio [$R_p / \mathrm{R}_\star$] & $0.03170_{-0.00056}^{+0.00077}$ & $0.01415_{-0.0014}^{+0.00096}$ & $0.01292_{-0.0012}^{+0.0015}$\\

        Impact parameter $b$ & $0.28_{-0.19}^{+0.23}$ & $0.48_{-0.34}^{+0.38}$ & $0.50_{-0.33}^{+0.34}$ \\

        $T_0$ [rjd] & $58474.5690 \pm 0.0010$ & $58471.3547_{-0.0036}^{+0.0049}$ & $58472.9766_{-0.0093}^{+0.0084}$\\
        
        Derived:& & &\\
        Radius $R_p$ [$\mathrm{R}_\oplus$] & $3.57_{-0.05}^{+0.04}$ & $1.55_{-0.1}^{+0.15}$ & $1.42_{-0.16}^{+0.12}$\\

        depth [ppm] & $1005_{-35}^{+49}$ & $200_{-26}^{+41}$ & $167_{-30}^{+41}$ \\

        Inclination [$^\circ$] & $89.39_{-0.67}^{+0.47}$ & $87.4_{-4.5}^{+1.9}$ & $87.8_{-3.8}^{+1.5}$\\

        \hline
        
    \end{tabular}
    
    \end{table}

    \subsubsection{Impact}

    The detection of two additional transiting companions in the HIP~29442 system, prompted by signals identified in the ESPRESSO radial velocities and confirmed through the \fulmar light curve analysis, substantially changed the scientific value of the target. The three planets span the radius valley. TOI-469b is a sub-Neptune above the gap, while TOI-469c and TOI-469d are Earth-sized planets below it, making the system one of the most complete observational probes of the rocky-to-gaseous transition around a single star.
    
    The shallow transits of the two inner planets ($\sim$200 and $\sim$167~ppm respectively) motivated an intensive follow-up campaign with CHEOPS, which provided the precise radii needed for  a full Bayesian interior structure analysis and comparison with planet formation tracks from the Bern model \citep{egger_unveiling_2024}. HIP~29442 is now one of the best characterised multi-planet systems straddling the radius valley.
    As of December 2025, \citet{Damasso2023-TOI-469} has accumulated 17 citations.

%% file: Chapters/TOI-512.tex

\chapter{Discovery and Characterization of the Super-Earth TOI-512b}


\label{chapter:TOI512}

We present the confirmation and characterisation of TOI-512b, a super-Earth transiting a K0V star (V = 9.74), based on 37 ESPRESSO radial velocity measurements combined with TESS photometry from three sectors. The joint analysis yields a planetary radius of $1.54 \pm 0.10$~\Rearth, a mass of $3.57_{-0.55}^{+0.53}$~\Mearth, and a bulk density of $1.02_{-0.23}^{+0.29}$~\rhoearth, marginally below that expected for an Earth-like interior at this mass and therefore requiring either some water or a thin volatile envelope. The second candidate reported by TESS, TOI-512.02, is recovered neither in the photometry nor in the radial velocities, and we find no evidence that it exists. We evaluate prospects for atmospheric characterisation and Rossiter--McLaughlin observations, and discuss the planet's interior structure in the context of atmospheric evolution models.
 
This chapter is adapted from \textit{TOI-512: A Super-Earth transiting a K-type star discovered by TESS and ESPRESSO} \citep{TOI-512}. Speckle imaging observations were acquired and analysed by C.~Ziegler, the stellar parameters were computed by S.~Sousa and V.~Adibekyan, and the Bayesian interior modelling was made by J.~Davoult.

\section{Introduction}
\label{sec:intro}
 
Transiting exoplanets are especially valuable as their geometry enables us to derive accurate planetary properties, including their mass and radius. The field has evolved substantially from the early successes of radial velocity surveys \citep{Mayor2011_Harps} to the transformative impact of space-based photometric missions, the progression from Kepler \citep{Borucki_2010_Kepler} through K2 \citep{Howell_2014_K2} to TESS \citep{Ricker_2015_TESS} having expanded the census of planetary systems into the thousands (Sect.~\ref{intro:TESS}). Transit photometry yields the planetary radius directly, while the mass requires radial velocity follow-up, with the notable exception of multi-planet systems where transit timing variations (TTVs) provide a dynamical mass \citep{holman_use_2005}. Transit surveys are moreover subject to astrophysical false positives \citep{Fressin_2013_FalsePositives, FAP2021MNRAS.508..195D, FAP2022AJ....163..244C, FAP2022MNRAS.509.1075C}, so dedicated follow-up is required to establish the planetary nature of a candidate.

We applied the vetting and follow-up strategy developed in the previous chapter (Chap.~\ref{chapter:Fulmar}) within the ESPRESSO GTO Working Group~3 (Sect.~\ref{sec:ESPRESSO}), whose aim is to measure precise masses for small transiting planets uncovered by K2 and TESS \citep{Pepe_espresso_vlt_2021, hobson_small_2026} and so to probe the rocky-to-volatile transition across the radius valley (Sect.~\ref{intro:radius-valley}). TOI-512 is one such target. In 2020, ExoFOP reported two candidates in the system, TOI-512.01 and TOI-512.02, with radii of $1.53~$\Rearth and $1.74~$\Rearth and instellations of $112$ and $57$ times that of Earth, respectively, placing both within the valley where rocky super-Earths and volatile-rich sub-Neptunes coexist \citep{Fulton2017, Fulton2018}. The combination of a bright K0V host and two candidates spanning this regime made TOI-512 a natural target for ESPRESSO follow-up. However, only TOI-512.01 is confirmed and characterised as the super-Earth TOI-512b, whereas TOI-512.02 is recovered neither in the photometry nor in the radial velocities. We therefore treat TOI-512.02 throughout as an unconfirmed signal whose planetary nature the present data do not support, and return to its non-detection in Sect.~\ref{sec:RV_analysis} and Sect.~\ref{sec:conclusion}.

\section{Observations}
\label{sec:obs}

\subsection{TESS photometry}
 
TOI-512 (TIC 119292328, CD--38 2650, Gaia DR3 5574111674620962688) was observed by TESS during sector 6 (2018 December 11 to 2019 January 7), sector 7 (2019 January 8 to 2019 February 1) and sector 33 (2020 December 17 to 2021 January 13) on camera 2, in the 2-min cadence mode ($t_{exp} = 2$~min). The observations were processed using the Science Processing Operations Center (SPOC) pipeline \citep{Jenkins2016_SPOC}. We retrieved the data through the \texttt{lightkurve} Python package \citep{Lightkurve2018}. For our analysis, we used the Presearch Data Conditioning Simple Aperture Photometry (PDCSAP) flux \citep{PDCSAP2012, PDCSAP2012II, PDCSAP2014}, which has common instrumental trends removed. The light curve was constructed and analysed using the \texttt{FULMAR} Python package (Chap.~\ref{chapter:Fulmar}).
 
The PDCSAP light curve consists of $48\,492$ 2-min exposures with a median uncertainty of 596~parts per million (ppm). We identify outliers as data points deviating by more than $5\sigma$ from the median flux level. While removing upper outliers is straightforward through sigma clipping, applying the same approach below the light curve risks removing genuine transit signals. Sequences of three or more consecutive low outliers are extremely unlikely to occur by chance and are therefore assumed to be of physical origin; we preserve these sequences while removing isolated low outliers. The individual sector light curves were normalised before being combined into the final light curve. Observations flagged by the pipeline as low-quality were removed (Sect.~\ref{fulmar:proprocess}).
  
\begin{figure}[htpb]
    \centering
    \includegraphics[width=0.7\linewidth]{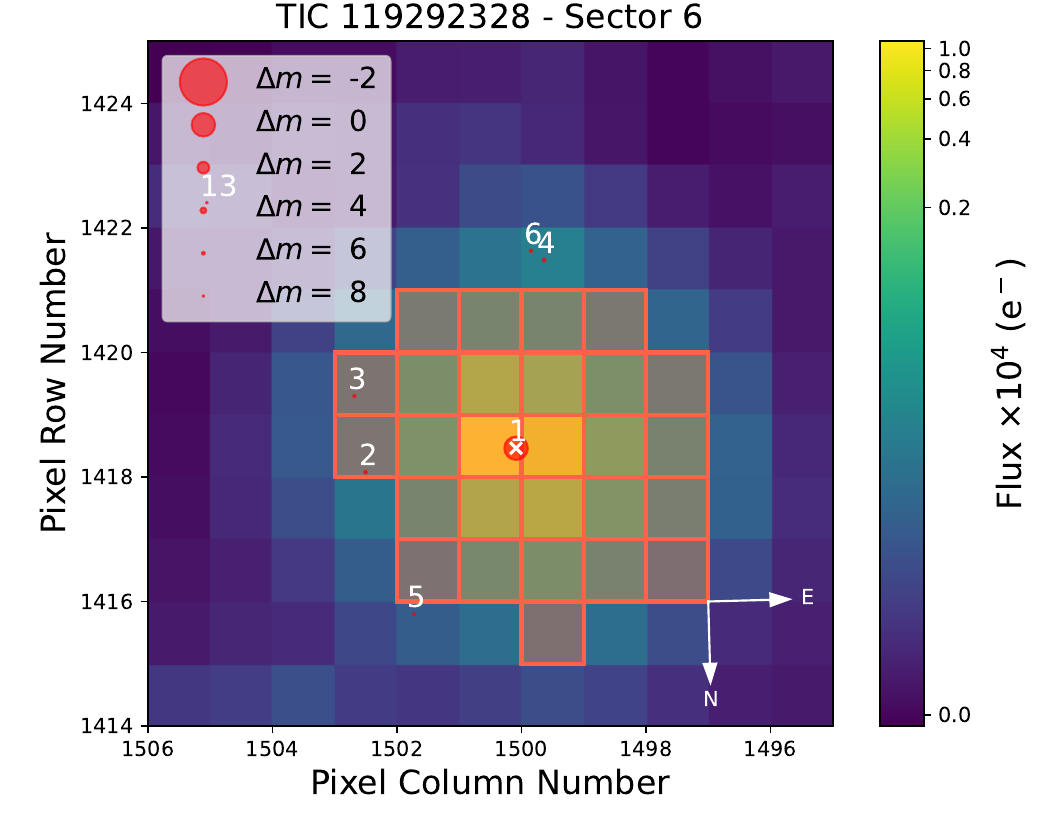}
    \caption{TESS Target Pixel File for sector 6, produced with \textsc{tpfplotter} \citep{Aller_tpfplotter2020}. Orange squares mark the aperture mask used to extract the light curve. Sources cross-matched with the Gaia DR3 catalogue are shown as red circles, scaled by their magnitude relative to TOI-512. The pixel scale is $21\arcsec$~pixel$^{-1}$.}
    \label{fig:tpfplotter}
\end{figure}

The extraction aperture and the field around the target are shown in Fig.~\ref{fig:tpfplotter} for sector 6. Cross-matching the SPOC aperture against the Gaia DR3 catalogue confirms that TOI-512 dominates the flux within the mask and that no comparably bright Gaia source falls inside it, so the photometric dilution from neighbouring stars is negligible and the measured transit depth can be attributed to the target itself.

Using \texttt{FULMAR}, we computed a Transit Least-Squares (TLS) periodogram \citep{HippkeTLS2019}. TOI-512.01 is recovered with a high Signal Detection Efficiency (SDE) of $32.04$. The candidate has an orbital period of $7.1885 \pm 0.00205$~days and a transit depth of $277 \pm 31$~ppm, corresponding to a radius of $1.58 \pm 0.09~$\Rearth. A second candidate was reported in 2021 with an orbital period of $20.27494 \pm 0.00045$~days and a transit depth of $410 \pm 1.8$~ppm, corresponding to a radius of $1.74 \pm 0.16~$\Rearth. As shown below, we recover no signal from this second candidate, neither in photometry nor in radial velocities.
 
For validation, we conducted additional TLS searches after masking data spanning $1.2$ times the duration of each transit. Searching by sector combination (6-7, 6-33 and 7-33) led to no additional signals, and visual inspection of the folded SPOC and QLP light curves showed no further periodic features. An independent search using the method of \citet{Barros2016K2} also led to no additional detections.
 
\subsection{Imaging observations}
\label{sec:imaging}
 
The angular resolution of TESS is insufficient to rule out close companions that could dilute the transit or act as the source of a blended eclipsing binary, so we obtained high-angular-resolution imaging of TOI-512. Our collaborator C.~Ziegler searched for stellar companions with speckle imaging on the 4.1-m Southern Astrophysical Research (SOAR) telescope \citep{tokovinin2018SOAR}. TOI-512 was observed on 18 May 2019 in the Cousins I-band, a bandpass similar to that of TESS, with a sensitivity to companions $5.2$~magnitudes fainter at an angular separation of $1\arcsec$.
 
\begin{figure}[htpb]
    \centering
    \includegraphics[width=0.7\textwidth]{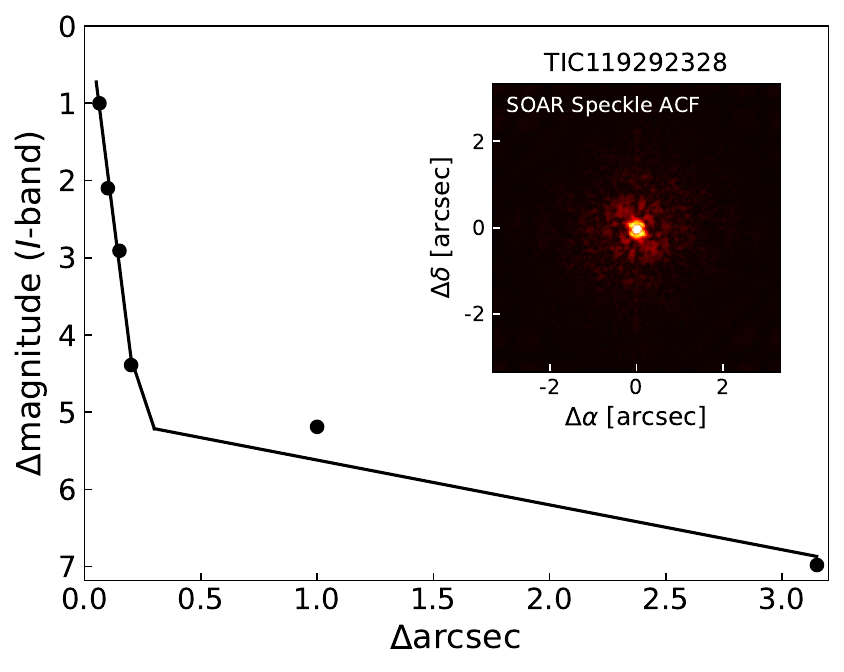}
    \caption{Speckle imaging of TOI-512 obtained with SOAR on 18 May 2019 in the Cousins I-band. The curve shows the $5\sigma$ contrast limit as a function of angular separation. No companion is detected within $3\arcsec$ of the target. The absence of a nearby source rules out blended eclipsing binaries as the origin of the transit and confirms that the TESS photometry is not significantly diluted.}
    \label{fig:SOAR}
\end{figure}

No companion was detected within $3\arcsec$ of TOI-512 (Fig.~\ref{fig:SOAR}). The absence of a nearby source at this contrast rules out the bright blended binaries that most commonly mimic shallow transits, and confirms that the flux in the TESS aperture is not significantly diluted by an unresolved companion. The transit signal is therefore consistent with originating on the target star, supporting the planetary interpretation of TOI-512.01 that the radial velocities confirm below.
 
\subsection{ESPRESSO observations}
\label{sec:obs_ESPRESSO}
 
We collected 37 high-resolution spectra of TOI-512 (K0V, V=9.74) between 2021 September 2 and 2022 April 28 using the ESPRESSO spectrograph \citep{pepe_espressovlt_2020, Pepe_espresso_vlt_2021} at the Paranal Observatory. The observations were obtained as part of the ESPRESSO Guaranteed Time Observations sub-programme aimed at measuring precise masses of transiting planet candidates uncovered by the TESS and K2 missions (Programmes: 106.21M2.007, 108.2254.002, 108.2254.005, and 108.2254.006, PI: F.~Pepe). Observations were carried out with Fabry-P\'erot (FP) simultaneous calibration in single UT high-resolution mode (HR21, fast-readout), covering wavelengths from 380 to 788~nm with a spectral resolution of $R = 140\,000$. The signal-to-noise ratio achieved was 60 per resolution element at 650~nm.
 
The RVs were extracted using the ESPRESSO Data-Reduction Software (DRS) version 3.0.0, which computes the cross-correlation function (CCF) of the sky-subtracted spectra with a stellar line mask \citep{Baranne_ELODIE_1996, Pepe2000} and derives the RV from a fit to the CCF (Sect.~\ref{ssec:lineshape_indicators}). The mask was optimised for G9 stars. The DRS fits the CCF with an inverted Gaussian profile, providing the centre of the profile (the RV measurement), the FWHM, the amplitude (the contrast of the CCF), and the bisector span. The uncertainties on the RVs are computed following \citet{Bouchy2001}. The DRS additionally computes several activity indicators, described in detail in Chap.~\ref{chap:stellar_activity}: the BIS \citep{Queloz_BIS_2001}, the \Halpha{} index \citep{GomesDaSilva2011}, the NaD index \citep{Diaz_NaD_2007}, the S-index \citep{Noyes_S-Index_1984, Lovis_S-index_2011}, and the $\log R'_\mathrm{HK}$ \citep{BoisseLogRHK_2010}. The \Halpha{} index traces chromospheric activity through the core of the \Halpha{} line: photons emitted by plages in active regions partially fill in the absorption core, so the line core weakens as the activity level rises. It is a particularly useful diagnostic for M dwarfs, whose low flux near the Ca\,\textsc{ii} H\,\&\,K lines limits the precision of the S-index \citep{robertson_h_2013}. The median uncertainty of the RV measurements is 0.35~m\,s$^{-1}$.
 
\begin{figure}
    \centering
    \includegraphics[width=\textwidth]{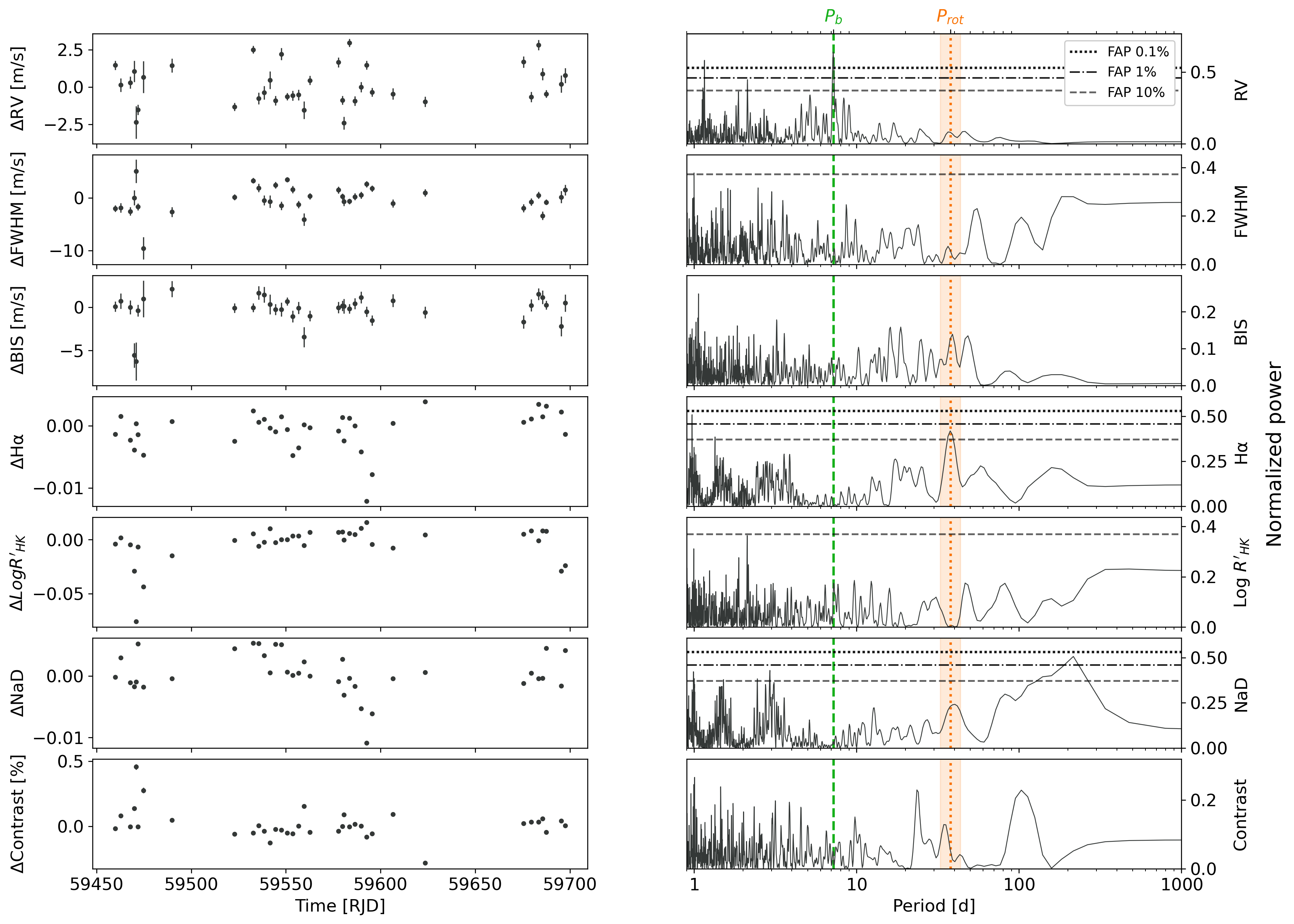}
    \caption{\textit{Left panel:} Timeseries of the RV observations and spectroscopic activity indicators presented in Sec.\ref{sec:obs_ESPRESSO}. \textit{Right panel:} GLS periodograms of the RV and activity indicators' timeseries. Horizontal lines represent the 0.1\%, 1\% and 10\% False-Alarm Probability (FAP) derived following \citet{Baluev_2008}. The green dashed vertical line represents the period of TOI-512b. The orange dotted vertical line represents the stellar rotational period from \citet{Suarez-Mascareno_ha_2015}}
    \label{fig:timeseries_periodograms}
\end{figure}

The time series of the RV and activity indicators (FWHM, BIS, \Halpha, $\log R'_\mathrm{HK}$, NaD, and contrast) and their respective generalised Lomb-Scargle (GLS) periodograms \citep{Zechmeister_GLS_2009} are shown in Fig.~\ref{fig:timeseries_periodograms}. The candidate signal TOI-512.01 is detected in the RVs with a false alarm probability of $10^{-4.1}$. No significant peak at the period of the planet is present in any of the stellar activity proxies, indicating that the $7.19$~day signal is not of activity origin. The candidate signal TOI-512.02 is not detected in the RVs, even after removing the signal from TOI-512b (Fig.~\ref{fig:RV_GLS_res}).
 
The GLS periodogram of the \Halpha{} time series shows its most prominent peak at $0.97$~days with a FAP of $0.21\%$. This peak is a one-day alias of a $37.72$~day signal, which has a $3\%$ FAP. This period is consistent with the rotation period expected from equation~(9) of \citet{Suarez-Mascareno_ha_2015} applied to our $\log R'_\mathrm{HK}$ measurement, $37.79^{+5.75}_{-4.99}$~days, so we attribute the signal to stellar rotation. The absence of any counterpart to this rotational signal in the RV periodogram, together with the lack of activity-indicator power at the planetary period, confirms that the activity-induced variability and the Keplerian signal are well separated in this system.
 
\section{Data analysis and System Parameters}
\label{sec:data_analysis}

\subsection{Stellar Parameters}
\label{sec:stellar_params}
 
We derived the stellar parameters from the combined 37 ESPRESSO spectra, following the methodology of \citet{Santos_SweetCat_2013, Sousa2014, Sousa_SweetCat2_2021}. Equivalent widths of iron lines were measured with \texttt{ARES} \citep{Sousa_ARES_2007, Sousa_ARES_v2_2015} and processed through the \texttt{MOOG} radiative transfer code \citep{SnedenPhD1973} using Kurucz model atmospheres \citep{Kurucz1993} to obtain the effective temperature, surface gravity, microturbulence, and iron abundance. Magnesium and silicon abundances were determined through a curve-of-growth analysis \citep{Adibekyan2012, Adibekyan_2015}. The Gaia DR3 parallax \citep{Gaia_DR3_2021} was used to refine the trigonometric surface gravity to $4.44 \pm 0.03$~dex.
 
The fundamental parameters were then derived with the \texttt{PARAM} Bayesian tool \citep{DaSilva_2006, Rodrigues14PARAM, Rodrigues17PARAM}, which infers the stellar mass, radius, and age by matching the spectroscopic constraints and the luminosity to \texttt{PARSEC} evolutionary tracks \citep{Bressan2012_isochrones}, adopting a 1~Myr to 14~Gyr age prior and the initial mass function of \citet{Chabrier2001}. The luminosity was computed from the Gaia parallax, the 2MASS $K_s$ magnitude \citep{2MASS_2006}, and bolometric corrections from \texttt{YBC} \citep{YBC_Chen_19}. Extinction from \texttt{STILISM} \citep{Lallament_STILISM_14, Capitanio_STILISM_17} was found to be negligible given the proximity of the star.
 
We obtained a stellar mass of $\mathrm{M}_\star = 0.74 \pm 0.03~\mathrm{M}_\odot$, a radius of $\mathrm{R}_\star = 0.89 \pm 0.03~\mathrm{R}_\odot$, and an age of $8.235 \pm 4.386$~Gyr. The age is consistent with the activity-age relation of \citet{Mamajek_activity_age_2008}, which yields $8.44_{-1.84}^{+1.56}$~Gyr from our $\log R'_\mathrm{HK}$ measurement. The star is classified as K0V from its metallicity and position in the HR diagram \citep{Pecaut_k0_2013}. The complete set of stellar parameters is reported in Table~\ref{tab:spectroparams}.
 
\begin{table}
    \caption{Stellar parameters of TOI-512.\\
    We indicate the origin of the data with: 0 - This work, 1 - \citep{Gaia_DR3_2021}, 2 - \citep{Tycho-2Hipparcos}, 3 - \citep{TIC2019}, 4 - \citep{2MASS2003}.}
    \centering
    \begin{tabular}{l c c}
        \hline
        Parameter & Value & Ref\\
        \hline
        Astrometric properties: & & \\
        RA (hh:mm:ss.ssss) & $06:26:35.20$ & 1 \\
        DEC (hh:mm:ss.ssss) & $-38:36:24.27$ & 1 \\
        Parallax (mas) & $14.8818 \pm 0.0098$ & 1 \\
        Distance (pc) &  $67.196 \pm 0.044$ & 1 \\
        $\langle RV \rangle_\textrm{ESPRESSO}$ (m s$^{-1}$) & $68076.93 \pm 0.15$ & 0 \\\\

        Magnitudes: & & \\
        TESS & $8.9767 \pm 0.006$ & 3 \\
        B & $ 10.51 \pm 0.04$ & 2 \\
        V & $ 9.74 \pm 0.03$ & 2 \\
        G & $ 9.4877 \pm 0.0027$ & 1 \\
        J & $ 8.260 \pm 0.020$ & 4 \\
        H & $ 7.937 \pm 0.057$ & 4 \\
        K & $ 7.797 \pm 0.021$ & 4 \\\\
        
        Physical properties: & & \\
        $\mathrm{M}_\star$ (M$_\odot$) & $0.74 \pm 0.03$ & 0 \\
        $\mathrm{R}_\star$ (R$_\odot$) & $0.89 \pm 0.03$ & 0 \\
        $L_{\text{bol,}\star}$ & $0.5534 \pm 0.0068$ & 0 \\
        $T_{eff}$ (K) & $5277 \pm 67$ & 0 \\
        $\log g$ (g cm$^{-2}$)& $4.35 \pm 0.12$ & 0 \\
        $\log g_{\text{Gaia}}$ (g cm$^{-2}$)& $4.44 \pm 0.03$ & 1 \\
        Microturbulence (ms$^{-1}$) & $0.674 \pm 0.062$ & 0 \\
        $[Fe/H]$ (dex) & $ -0.11 \pm 0.05$ & 0 \\
        $[Mg/H]$ (dex) & $-0.02 \pm 0.04$ & 0 \\
        $[Si/H]$ (dex) & $-0.06 \pm 0.04$ & 0 \\
        $\log R'_{HK}$ (dex) & $-5.1 \pm 0.01$ & 0 \\
        $v \sin i$ (km s$^{-1}$)& $1.63 \pm 0.86$ & 0 \\ 
        Age (Gyr) & $8.235 \pm 4.386$ & 0 \\

        \hline
        
    \end{tabular}
    \label{tab:spectroparams}
    \end{table}

\subsection{TESS photometry analysis}
\label{sec:photo_analysis}

We examined the phase-folded light curve at the primary TLS periodogram signal using \texttt{starry} \citep{starry2019} through the \texttt{exoplanet} package \citep{exoplanet:joss}. The transit model incorporated a quadratic limb darkening law following \citet{Kipping2013} and \citet{exoplanet:agol20}. For computational efficiency, analysis focused on $\pm0.25$ day windows around transit centers, assuming circular orbits.

The derived orbital parameters guided data preparation for joint analysis, with masking applied within three transit durations of each event. Transit normalization employed linear detrending based on out-of-transit data.

\subsection{ESPRESSO radial velocity analysis}
\label{sec:RV_analysis}
 
\begin{figure}
    \resizebox{\hsize}{!}{\includegraphics{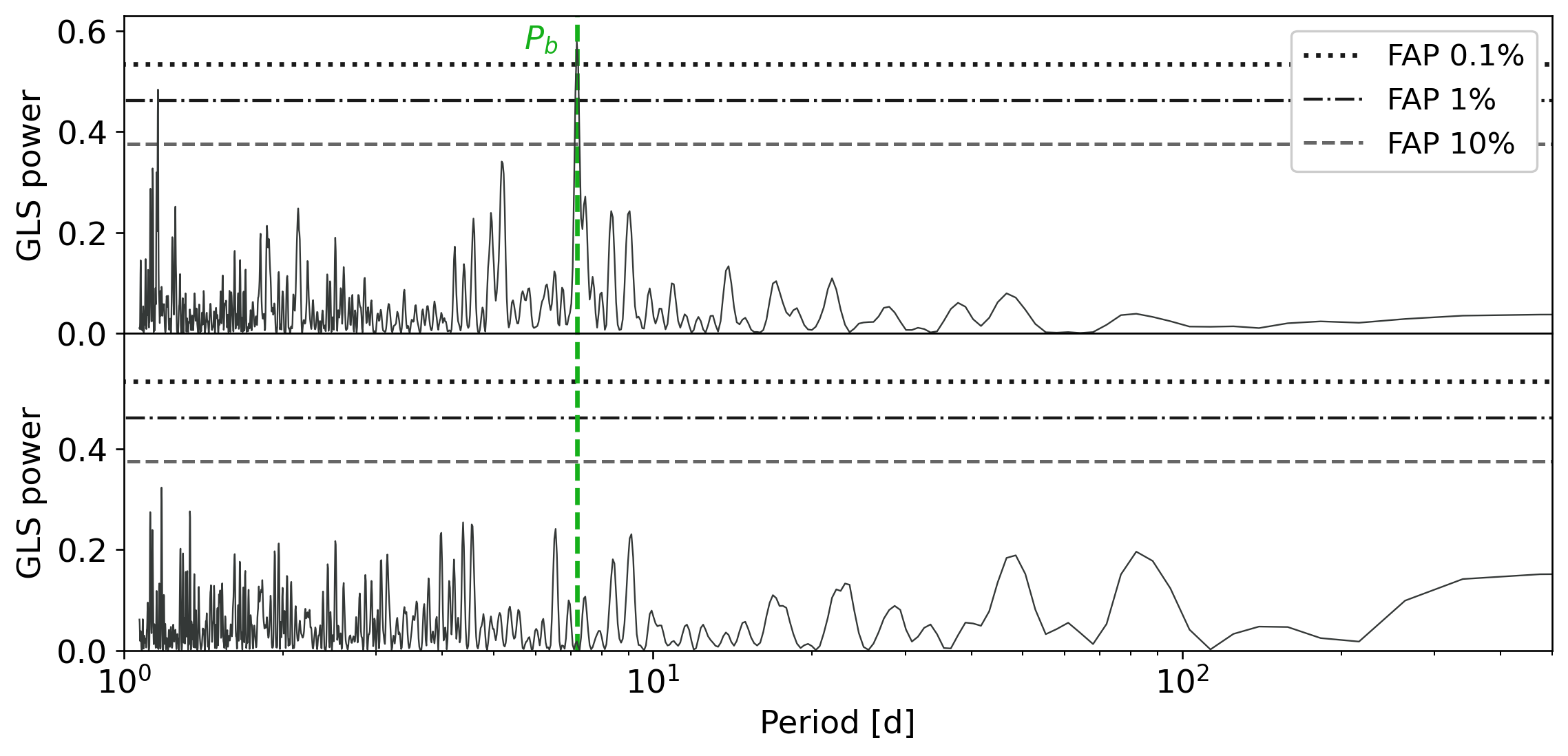}}
    \caption{\textit{Top panel:} GLS periodogram of the RV time series. \textit{Bottom panel:} GLS periodogram of the RV residuals. The green dashed vertical line represents the period of TOI-512b. Horizontal lines represent the 0.1$\%$, 1$\%$ and 10$\%$ False-Alarm Probability}
    \label{fig:RV_GLS_res}
\end{figure}

We performed an independent analysis of the ESPRESSO data presented in Sect.~\ref{sec:obs_ESPRESSO}. The GLS periodogram of the RV time series (Fig.~\ref{fig:RV_GLS_res}, top panel) shows a strong peak at $7.19$~days with a FAP of $10^{-4.1}$, coincident with the TLS detection in the photometry. A second peak above the $1\%$ FAP level appears at $1.16$~days and is the one-day alias of the $7.19$~day signal.
 
\begin{figure*}
    \centering
    \includegraphics[width=\textwidth]{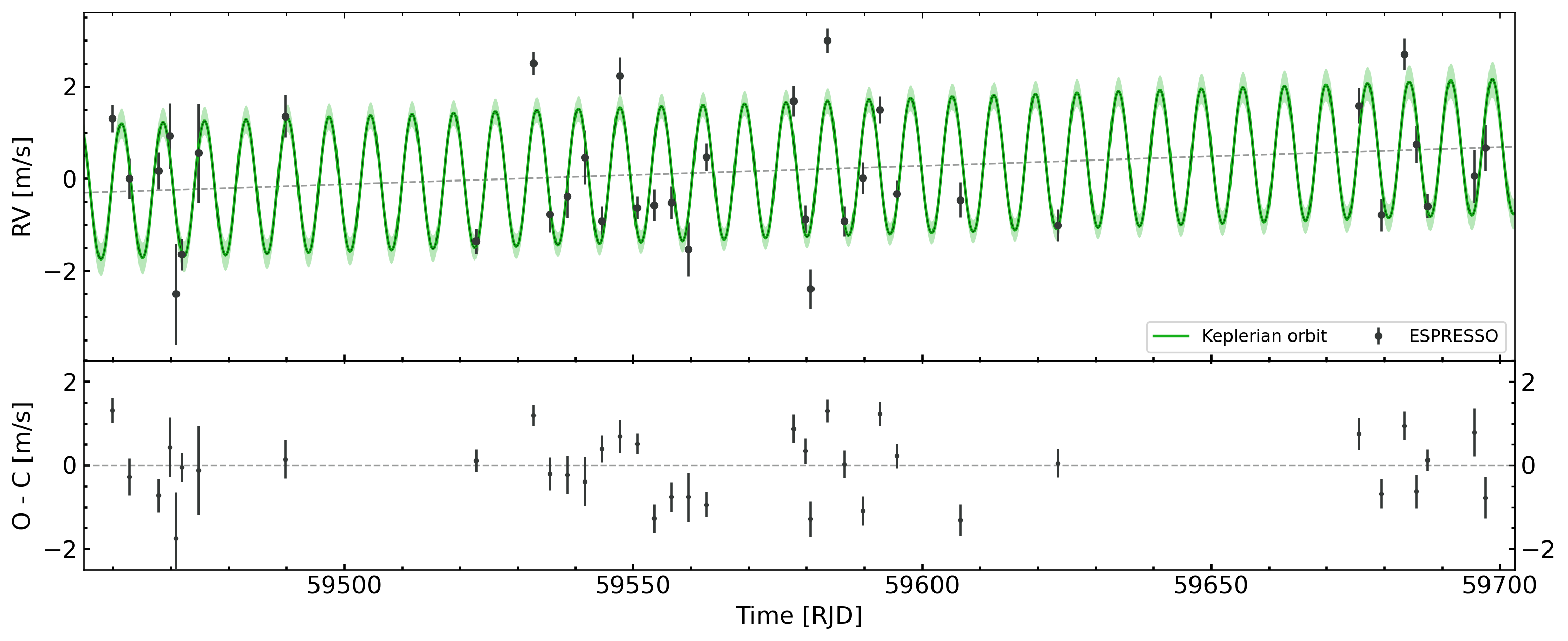}
    \caption{\textit{Top panel:} Timeseries of ESPRESSO RV observations of TOI-512. The green solid line and overlay display the best-fit RV component of the joint model presented in this study (cf. Sect. \ref{sec:joint_analysis}) with its relative 1-$\sigma$ uncertainty. The grey dashed line represents the best-fit linear trend. \textit{Lower panel:} RV residuals}
    \label{fig:timeseries_RV}
\end{figure*}

Figure~\ref{fig:timeseries_RV} shows the best-fit Keplerian model with a linear trend and the corresponding residuals. The root-mean-square (RMS) of the residuals is $0.81$~m\,s$^{-1}$, and the periodogram of the residuals (Fig.~\ref{fig:RV_GLS_res}, bottom panel) contains no significant peak. Notably, we find no evidence of a planetary signal at the reported $20.27$~days period of TOI-512.02 in the RVs as the period is absent from the periodogram of the RV time series. It does not appear once the $7.19$~day signal of TOI-512b is removed, and it leaves no peak in the residuals. Combined with the corresponding photometric non-detection (Sect.~\ref{sec:photo_analysis}), this constitutes a non-detection of TOI-512.02 in both data sets, and we find no evidence that it is a planet.

We do identify a small but significant linear trend of $1.24 \pm 0.34$~m\,s$^{-1}$\,yr$^{-1}$ in the RVs. The high-angular-resolution imaging (Sect.~\ref{sec:imaging}) shows no nearby stellar companion, and the Gaia Renormalised Unit Weight Error (RUWE) of $0.88$, well below the $1.4$ threshold indicative of binarity, is consistent with a single star. The most plausible explanation for the trend is therefore a long-period, substellar or planetary companion, although a longer baseline would be required to confirm it.

\subsection{Radial velocity and light-curve modelling}
\label{sec:joint_analysis}
 
For the joint analysis of the RV and photometric data (Sect.~\ref{sec:obs}) we used the \texttt{exoplanet} package and \texttt{PyMC3} \citep{exoplanet:pymc3} with the NUTS sampler \citep{Hoffman2011_NUTS}, fitting the transit light curve and the radial velocities simultaneously. Since neither the photometry nor the radial velocities support the second candidate (Sect.~\ref{sec:photo_analysis}, Sect.~\ref{sec:RV_analysis}), we adopt a single-planet model: only TOI-512b is included as a Keplerian, and the long-term RV variation is absorbed by a linear trend rather than by a second orbit.
 
The Keplerian motion is described by the time of inferior conjunction $T_0$, the orbital period $P$, the eccentricity $e$, and the argument of periastron $\omega$. The transit adds the squared radius ratio $R_p^2/R_\star^2$, the total duration $T_{1,4}$, the impact parameter $b$, and the quadratic limb-darkening coefficients ($u_\star$, $v_\star$) while the RV component adds the semi-amplitude $K$. Following \citet{Fulton_RadVel_2018} we reparametrised the orbit as $T_0, \ln P, \sqrt{e}\cos\omega, \sqrt{e}\sin\omega$, which keeps $P>0$ and $K>0$ and avoids the bias towards high eccentricities of the natural parametrisation. The RV model includes an ESPRESSO jitter term $\sigma_\mathrm{ESPRESSO}$, a systemic offset $\langle RV \rangle_\mathrm{ESPRESSO}$, and the linear trend $rvtrend$ to account for the long-term variation identified in our analysis.

\begin{table}[h]
\caption{Prior distributions of Section \ref{sec:joint_analysis}}
    
\begin{tabular}{l c c}
    \hline
    Parameter & Prior & Value\\
    \hline
    Stellar parameters: &  & \\
    $\mathrm{R}_\star$ (R$_\odot$) & $\mathcal{N}(0.9, 0.03)$ & $0.89 \pm 0.03$\\
    $\mathrm{M}_\star$ (M$_\odot$) & $\mathcal{N}(0.74, 0.1)$ & $0.74 \pm 0.03$\\
    ($u_\star$, $v_\star$)  & \citet{Kipping2013}  & $(0.4512, 0.1196) \pm (0.0005, 0.0015)$\\
    $\langle RV \rangle_\textrm{ESPRESSO}$ $(\mathrm{m\,s}^{-1})$ & $\mathcal{N}(68076, 10)$ & $68076.96 \pm 0.14$\\
    $rvtrend$ $(\mathrm{m\,s}^{-1}\,\mathrm{yr}^{-1})$ & $\mathcal{U}(-5,5)$ & $1.24 \pm 0.34$\\\\

    Transit Parameters: &  & \\
    $R_p / R_\star$ & $\mathcal{U}(0.001, 0.1, 0.01)$  & $0.0157_{-9.6\cdot 10^{-4}}^{+9.8\cdot 10^{-4}}$ \\
    $b$ & $\mathcal{U}(0, 1, 0.2)$  & $0.34 \pm 0.21$\\\\

    Keplerian parameters: &  & \\
    $T_0$ (BJD-2 400 000) & $\mathcal{N}(58471.2, 1)$ & $58471.212_{-0.004}^{+0.005}$\\
    $\ln P$ & $\mathcal{N}(1.97, 2)$ &  $1.973^{+7.93\cdot10^{-6}}_{-10^{-5}}$\\
    $\ln K$ & $\mathcal{U}(-1.6, 1.6)$ & $0.432^{+0.139}_{-0.161}$\\
    $\sqrt{e}\cos \omega$ & $\mathcal{U}(-1,1)$ & $-0.001_{-0.398}^{+0.395}$\\
    $\sqrt{e}\sin \omega$ & $\mathcal{U}(-1,1)$ & $0.006_{-0.389}^{+0.386}$\\
    
    \hline
    
\end{tabular}
\\Numbers in brackets represent:\\
(lower limit $x$, upper limit $y$, test value $z$) for uniform distributions $\mathcal{U}(x, y, z)$.\\
(mean $\mu$, standard deviation $\sigma$, test value $\alpha$) for normal distributions $\mathcal{N}(\mu, \sigma, \alpha)$.
\label{tab:priors}
\end{table}

The prior distributions are listed in Table~\ref{tab:priors}. The stellar radius prior follows from Sect.~\ref{sec:stellar_params}. For $R_p/R_\star$, $T_0$, and $\ln P$ we adopted informative priors from the TLS analysis while maintaining sufficiently wide bounds to avoid artificially constraining the solution. All other parameters received uniform priors over physically reasonable ranges. The quadratic limb-darkening coefficients were computed with \texttt{LDTk} \citep{Parviainen2015_ldtk} in the \citet{Kipping2013} parametrisation for the TESS bandpass, giving $(u_\star, v_\star) = (0.4512, 0.1196) \pm (0.0005, 0.0015)$, which were used as priors in the model.
 
\begin{figure}
    \centering
    \includegraphics[width=\textwidth]{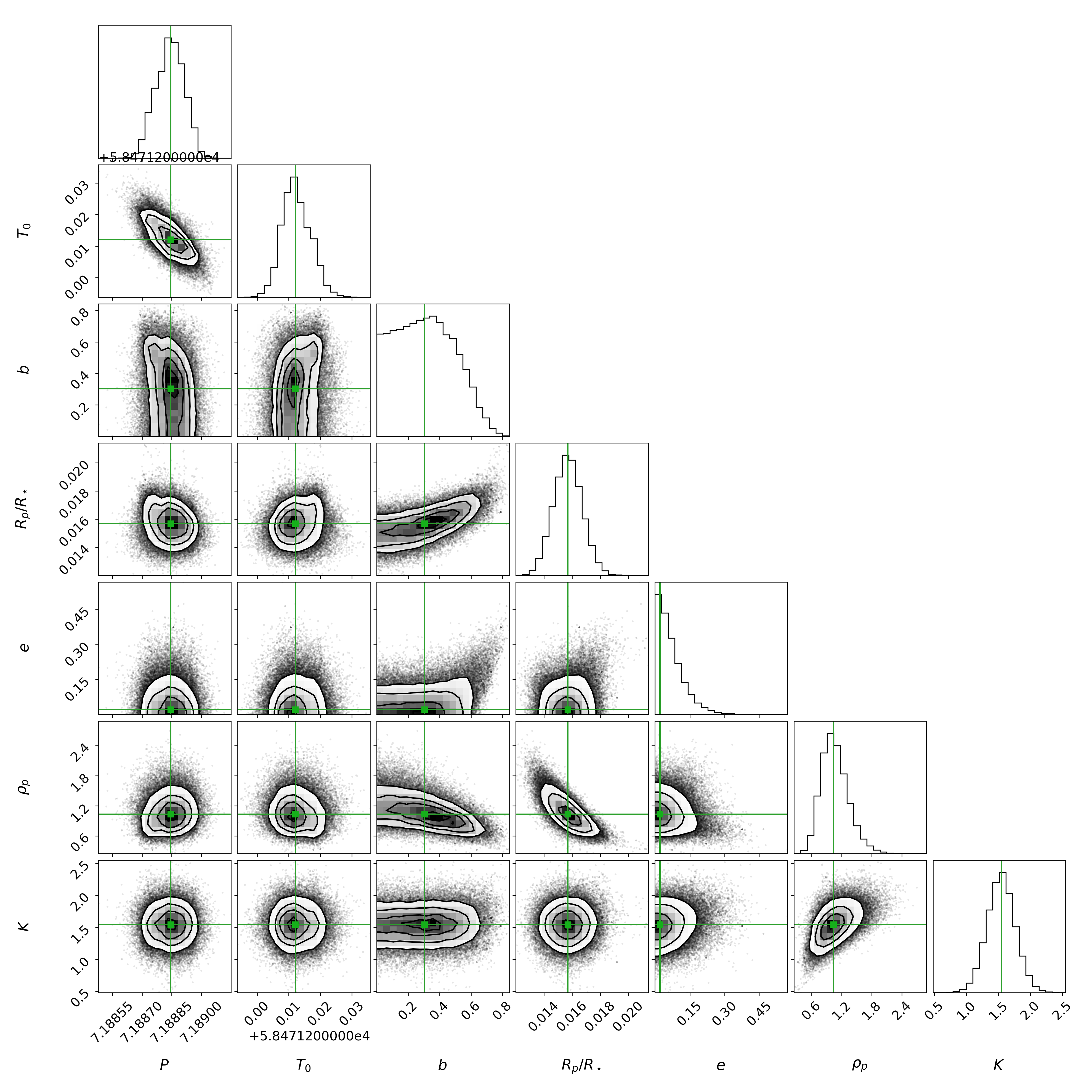}
    \caption{Posterior distribution for fitted parameters from the joint fit of TOI-512 b}
    \label{fig:cornerplot_post}
\end{figure}

We sampled the posterior with $1\,000$ burn-in steps followed by $8\,000$ samples across 8 parallel chains, assessing convergence with the improved $\hat{R}$ diagnostic of \citet{R_hat2019}. The resulting posterior distributions are shown in Fig.~\ref{fig:cornerplot_post}. The parameters are well constrained and show no significant degeneracies.
 
\begin{table}
    \caption{Parameters of TOI-512b. Equilibrium Temperature comes from the interior modelling described in Sec. \ref{sec:internal_structure}.}
    \centering
    \begin{tabular}{l c}
    \hline
        Parameter & TOI-512b\\
        \hline
        Period (days) & $7.18886_{-7.7\cdot 10^{-5}}^{+6.9\cdot 10^{-5}}$\\\\

        $T_0$ (BJD-2 400 000) & $58471.212_{-0.004}^{+0.005}$\\\\

        Radius $R_p$ ($\mathrm{R}_\oplus$) & $1.54\pm 0.10$ \\\\
        
        Mass $M_p$ ($\mathrm{M}_\oplus$) & $3.57_{-0.55}^{+0.53}$ \\\\

        Density $\rho_p$ ($\rho_\oplus$) & $1.02_{-0.23}^{+0.29}$ \\\\
        
        $K$ (ms$^{-1}$) & $1.54 \pm 0.21$ \\\\
        
        $R_p / R_\star$ & $0.0157_{-9.6\cdot 10^{-4}}^{+9.8\cdot 10^{-4}}$ \\\\
       
        Impact parameter $b$ &{$0.30 \pm 0.2$ }\\\\

        Transit depth $\delta$ (ppm) & $246_{-30}^{+31}$ \\\\

        Transit duration $T_{1, 4}$ (h) &  $3.31_{-0.22}^{+0.20}$\\\\
        
        Eccentricity $e$ & $0.02_{-0.03}^{+0.06}$ \\\\

        Argument of periastron $\omega$ ($^\circ$) & $-54 \pm 150$\\\\
        
        Inclination $i$ ($^\circ$) & $88.92 \pm 0.66$ \\\\
        
        
        Instellation (Earth Flux) & $127_{-8}^{+9}$\\\\

        Equilibrium Temperature (K) & $1009 \pm 29$K\\
        
        \hline
        
    \end{tabular}
    \label{tab_toi512}
\end{table}

\subsection{Results}
\label{sec:results}
 
\begin{figure}
    \centering
    \includegraphics[width=.9\linewidth]{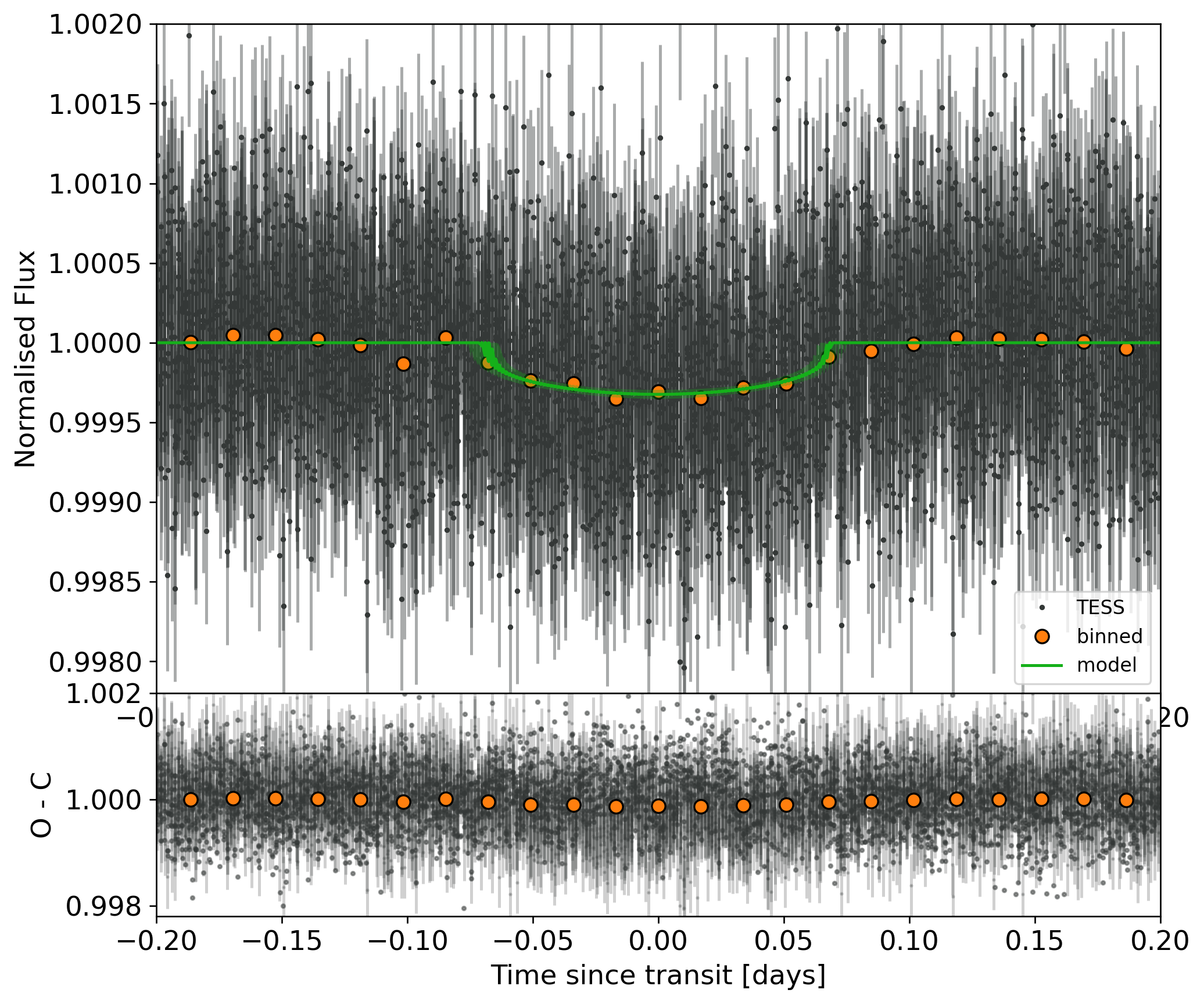}
    \caption{Top: Phase-folded TESS light curve of TOI-512 at the period $P=7.18886$ days. Black dots represent TESS 2-min cadence data. For clarity, we plot the binned light curve in big orange dots. The solid green line and overlay correspond to our best-fit solution and its relative $1-\sigma$ uncertainty.}
    \label{fig:lc_fold}
\end{figure}

\begin{figure}
    \centering
    \includegraphics[width=.88\linewidth]{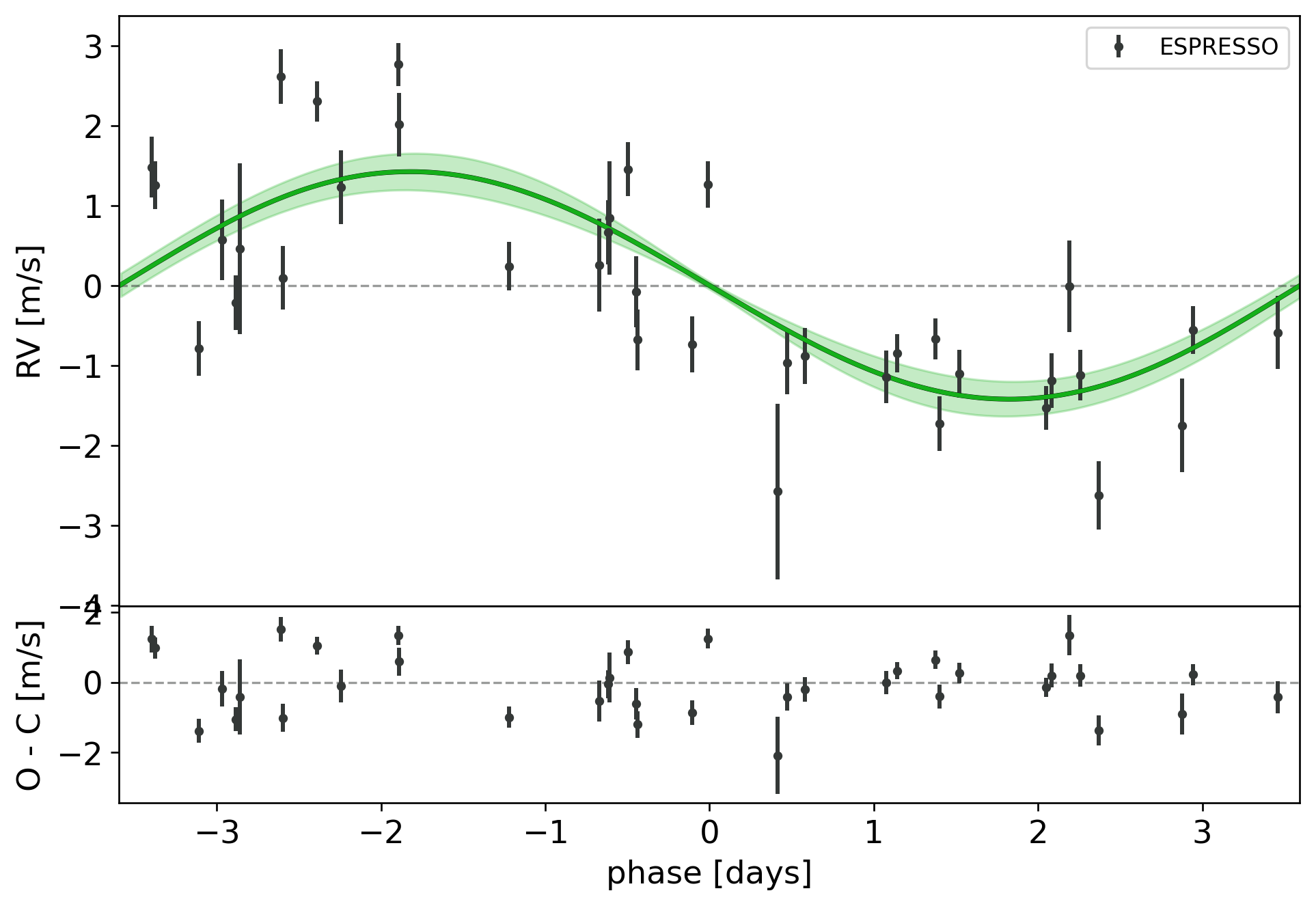}
    \caption{Top: Phase-folded ESPRESSO observations of TOI-512 at the period $P=7.18886$~days. The solid green line and overlay correspond to our best-fit solution and its relative $1-\sigma$ uncertainty. Bottom: The residuals of the best model.}
    \label{fig:rv_fold}
\end{figure}

The final parameter estimates were taken as the medians of the posterior distributions, with the $\pm 34.1\%$ quantiles defining the $1\sigma$ uncertainties. The complete set is given in Table~\ref{tab_toi512}. The phase-folded TESS light curve with the best-fit model is shown in Fig.~\ref{fig:lc_fold}, while the phase-folded ESPRESSO RVs in Fig.~\ref{fig:rv_fold}; in both cases the residuals are flat and show no structure at the orbital period.
 
The joint analysis characterises TOI-512b as a super-Earth with a radius of $1.54 \pm 0.10~$\Rearth and a mass of $3.57_{-0.55}^{+0.53}~$\Mearth, on a $7.19$~day orbit with no significant eccentricity, as expected for a close-in planet in this mass range. The corresponding bulk density is $5.28_{-1.19}^{+1.47}$~g~cm$^{-3}$. This is marginally below the value expected for an Earth-like rock and iron interior at this mass, which the self-compression of more massive rocky planets would place somewhat above $1~$\rhoearth. The planet is thus consistent with a rocky composition, but the data sit just off the pure rock and iron relation, pointing to a modest complement of water or a thin volatile envelope rather than a purely terrestrial interior. We quantify this through interior structure modelling in Sect.~\ref{sec:internal_structure}.

\section{Mass-radius diagram and internal structure}
\label{sec:internal_structure}
 
\begin{figure}[htbp]
\centering
    \includegraphics[width=0.8\textwidth]{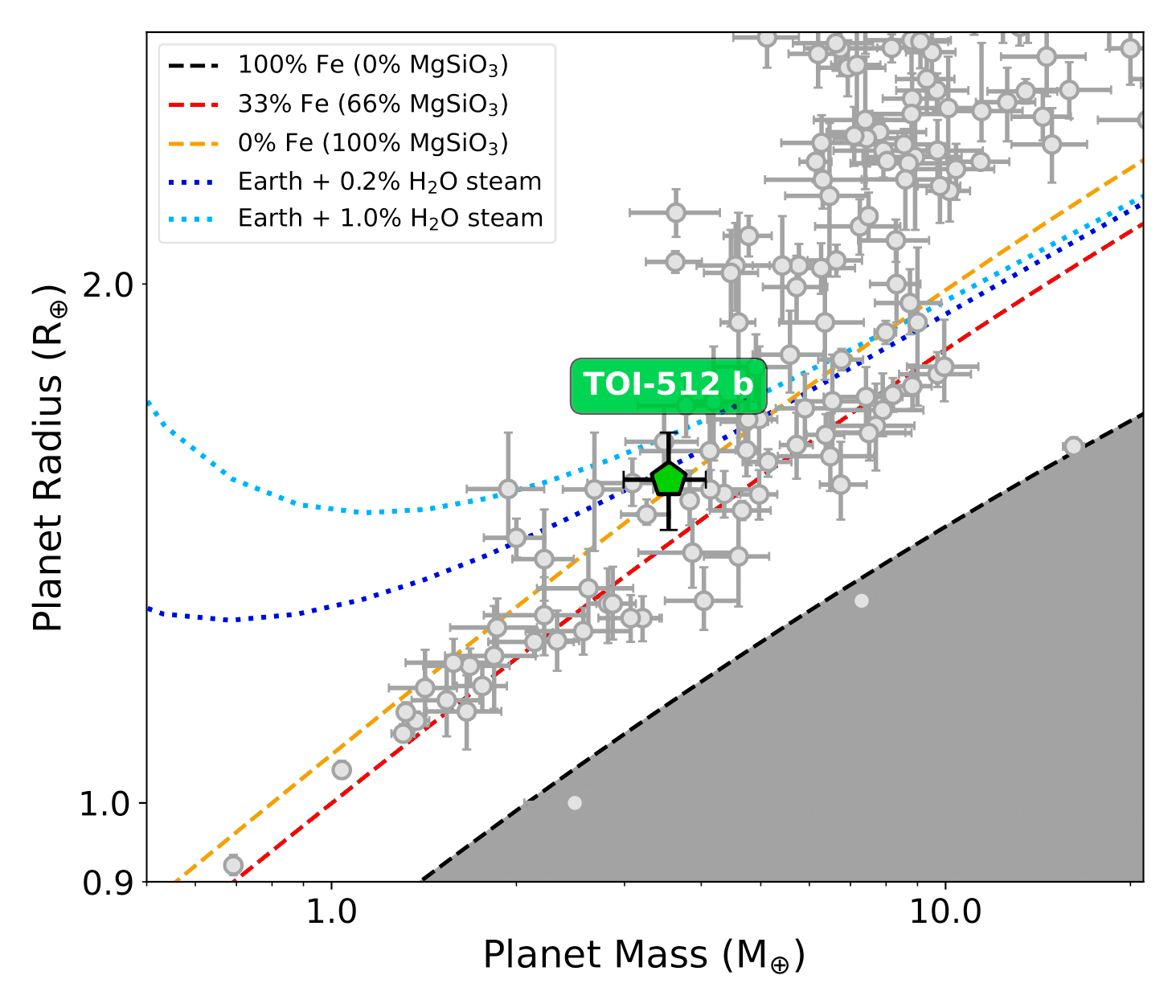}
    \caption{Mass-radius diagram for planets with mass $<30~$\Mearth and radius $<2.5~$\Rearth from the \texttt{exoplanet.eu} archive \citep{Exoplanet_eu_Schneider_2011}, restricted to a fractional precision better than $20\%$ in mass and $10\%$ in radius. TOI-512b is the green pentagon. Solid composition tracks are from \citet{Zeng2016} and the steam-atmosphere models from \citet{Turbet2020}. The diagram was produced with \texttt{mr-plotter} \url{https://github.com/castro-gzlz/mr-plotter}.}
    \label{fig:mass_radius_diag}
\end{figure}

We placed TOI-512b in the context of the known small-planet population using the \texttt{exoplanet.eu} archive \citep{Exoplanet_eu_Schneider_2011}, selecting planets with a fractional precision better than $20\%$ in mass and $10\%$ in radius. Figure~\ref{fig:mass_radius_diag} shows the resulting mass-radius diagram together with the theoretical composition tracks of \citet{Zeng2016} and the steam-atmosphere models of \citet{Turbet2020}. TOI-512b falls between the pure-rock tracks and the volatile-rich models: it lies close to, but slightly above, the Earth-like composition, in the sense of being marginally less dense than a terrestrial interior of the same mass would predict. Its position is therefore consistent with a rocky body that carries a small amount of volatiles, and is not compatible with either a pure iron composition or a substantial hydrogen-helium envelope, both of which lie well away from the planet in this plane. This is the comparison that underpins the composition statement of Sect.~\ref{sec:results}: the rocky interpretation follows from proximity to the rock and iron tracks, while the small offset from them is what calls for volatiles.
 
\begin{figure}[htbp]
    \centering
    \includegraphics[width=0.8\textwidth]{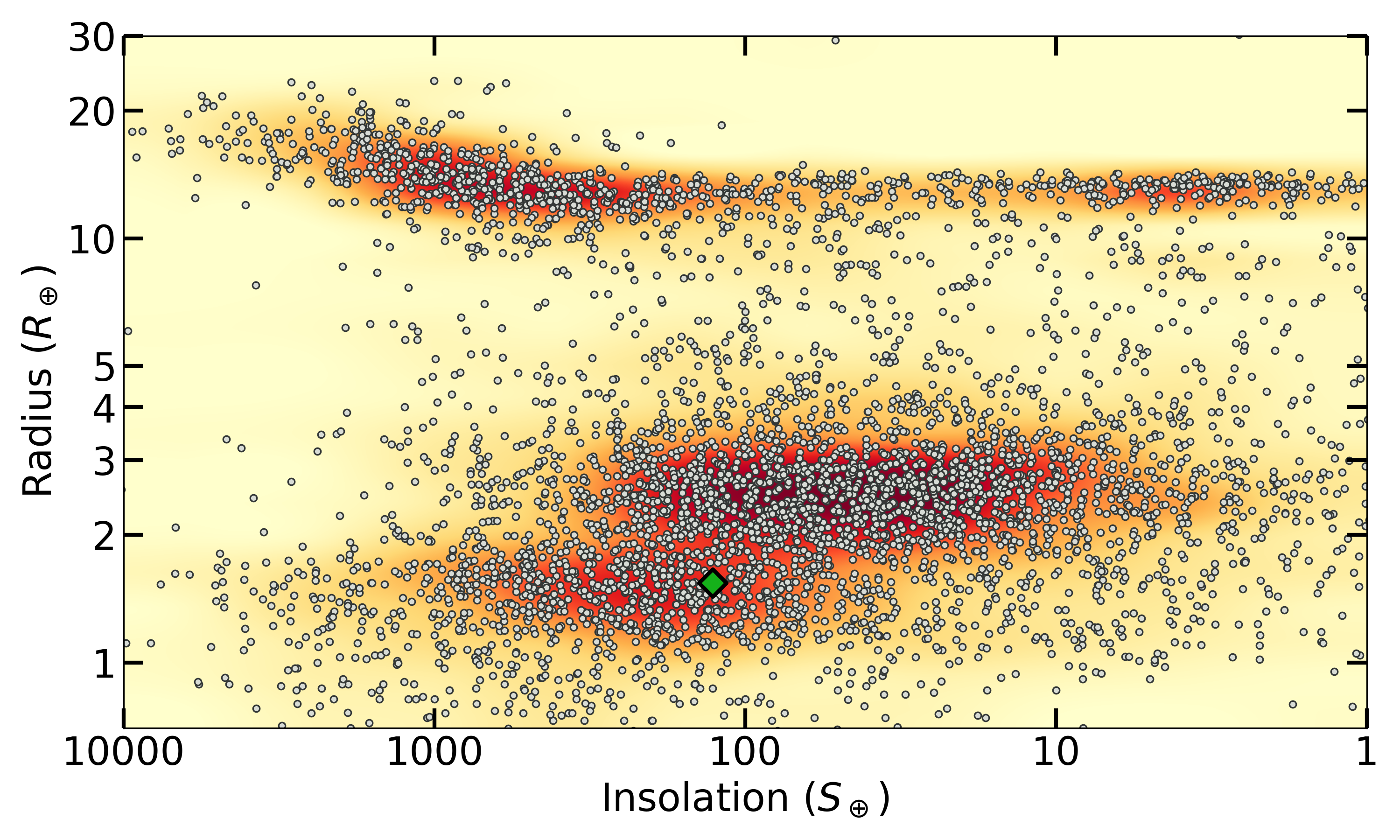}
    \caption{Radius-instellation diagram for known planets from the \texttt{exoplanet.eu} archive \citep{Exoplanet_eu_Schneider_2011}. Grey dots show planets with known radius and instellation; TOI-512b is the green diamond. Its radius and instellation place it among the rocky super-Earths below the radius valley.}
    \label{fig:radius_instellation}
\end{figure}

The radius-instellation diagram of Fig.~\ref{fig:radius_instellation} places TOI-512b at a radius of $1.54~$\Rearth and an instellation of $127~S_\oplus$, within the super-Earth density distribution. We observe the planet in an instellation regime that harbors both rocky and gaseous exoplanet. The planet sits within the super-Earth density distribution, below the radius valley (Sect.~\ref{intro:radius-valley}). This aligns with theoretical predictions from both XUV photoevaporation and core-powered mass loss for a $8.235 \pm 4.386$~Gyr system. Both models predict that a low-mass planet at this instellation should have lost any substantial primordial hydrogen-helium envelope (Sect.~\ref{intro:radius-valley}), which is consistent with the predominantly rocky interior favoured by the mass-radius analysis above.
 
To go beyond the qualitative reading of the diagrams, our collaborator Jeanne Davoult modelled the interior using the Bayesian framework of \citet{Dorn2015, Dorn2017}, previously applied to comparable systems such as TOI-178 \citep{Leleu2021} and Nu$^2$ Lupi \citep{Delrez2021}. The model comprises four layers: an iron-sulphur core, a silicate mantle, a water layer, and a hydrogen-helium envelope, with equations of state from \citet{Hakim2018}, \citet{Sotin2007}, and \citet{Haldemann2020}. We generated $5\,000$ synthetic host-star realisations consistent with the observed stellar properties, and for each one drew $2\,000$ planetary structures with variable Mg, Si, and Fe ratios, retaining those that reproduce the measured mass and radius. The layer mass fractions, the molar fractions of iron and sulphur in the core and of silicon and magnesium in the mantle, the equilibrium temperature, and the planetary age (taken equal to the stellar age) were sampled. We used uniform priors for most parameters, a log-uniform prior for the gas mass, and limited the water mass fraction to $0.5$.
 
\begin{figure}[htbp]
    \includegraphics[width=0.7\textwidth]{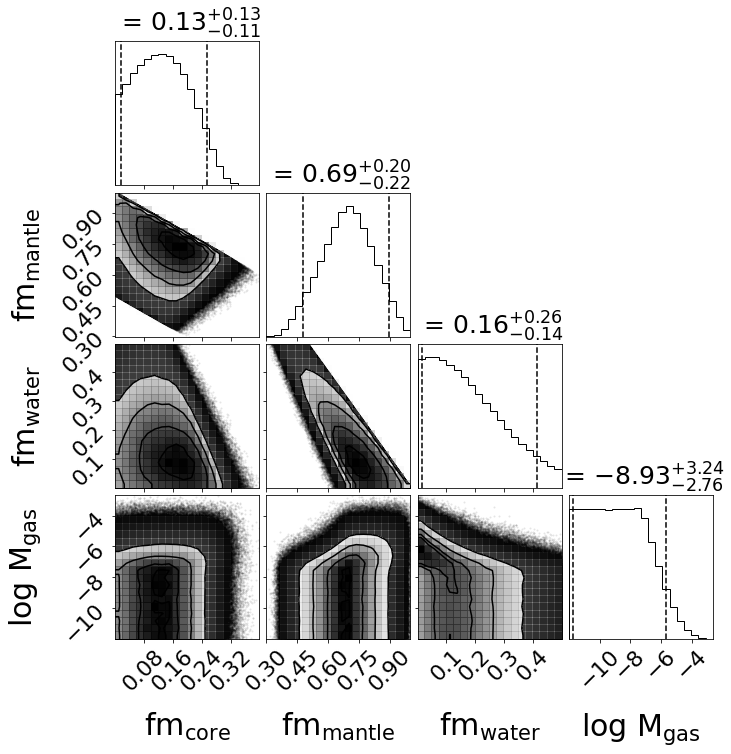}
    \caption{Corner plot of the derived internal structure parameters of TOI-512b.}
    \label{fig:interior_corner}
\end{figure}

The posterior distributions are shown in Fig.~\ref{fig:interior_corner}. We find an inner-core mass fraction of $0.13^{+0.13}_{-0.11}$, a mantle mass fraction of $0.69^{+0.20}_{-0.22}$, a water mass fraction constrained below $0.16$, and a gas mass fraction below $10^{-8.93}$. The key result is that models with neither water nor a hydrogen-helium layer cannot reproduce the observed mass and radius, so some volatile content is required, in agreement with the small offset from the rock and iron tracks seen in Fig.~\ref{fig:mass_radius_diag}.
 
The data do not, however, determine the form taken by these volatiles, and two physically distinct configurations remain compatible with the measurements. The water may be incorporated into the planetary interior, mixed with the rock rather than forming a separate surface layer, as predicted for cores that assemble beyond the water-ice line in the formation models of \citet{Venturini2020} (Sect.~\ref{intro:radius-valley}). Alternatively, the volatiles may reside in a thin steam atmosphere above an essentially rocky interior, the configuration represented by the \citet{Turbet2020} tracks in Fig.~\ref{fig:mass_radius_diag}. At the measured equilibrium temperature of $1009 \pm 29$~K a primordial hydrogen-helium atmosphere would be expected to have largely escaped, while any water would be in vapour form, so neither scenario is excluded by the present data. Distinguishing between a water-rich interior and a steam atmosphere is precisely the kind of degeneracy that only atmospheric characterisation can resolve, which sets a clear objective for the follow-up discussed in Sect.~\ref{sec:spectroFollow-up}.

\section{Atmospheric follow-up observations}
\label{sec:spectroFollow-up}

We evaluated TOI-512b's potential for follow-up observations, taking into account both the advantageous brightness of its host star and the challenges presented by the planet's small size. To quantify the feasibility of atmospheric characterization with the James Webb Space Telescope \citep[JWST,][]{Gardner2023}, we use the transmission spectroscopy metric (TSM) developed by \citet{Kempton2018}. The TSM is proportional to the expected signal-to-noise ratio of a JWST transmission spectrum. It scales as the cube of the planetary radius and inversely with the planetary mass, the equilibrium temperature, the stellar radius, and the stellar brightness, with a scale factor calibrated by planet radius bin. Given that TOI-512b's instellation level ($S_{\mathrm p} > 20~S_\oplus$) places it outside the temperate planet category, we utilized the scale factors from Table 1 of their work rather than the suggested temperate planet value.

The planet's radius of $R_{\mathrm p} = 1.54~\pm~0.10~\mathrm{R}_\oplus$ intersects with two categories defined by \citet{Kempton2018}: terrestrial planets and small sub-Neptunes, which divide at $1.5~\mathrm{R}_\oplus$. To address this ambiguity, we sampled $R_{\mathrm p}$, $M_{\mathrm p}$, $T_{\mathrm eq}$, $\mathrm{R}_\star$, and $m_J$ from their observational Gaussian distributions 1~000~000 times, assigning each iteration to its corresponding scale factor. This approach generated two TSM subsamples: $\mathrm{TSM}_{\mathrm Terr}$ for the terrestrial bin and $\mathrm{TSM}_{\mathrm Nept}$ for the small sub-Neptune bin. Our calculations yielded $\mathrm{TSM}_{\mathrm Terr} = 5^{+1}_{-1}$ and $\mathrm{TSM}_{\mathrm Nept} = 41^{+7}_{-10}$. Despite \citet{Kempton2018}'s recommendation for metric adjustment when $m_J < 9$, both values fall significantly ($5~\sigma$) below their recommended threshold for follow-up observations, indicating that atmospheric characterization with JWST will prove challenging.

For warmer terrestrial planets, \citet{Morley2017} suggest that thermal emission measurements at wavelengths beyond 5~$\mu$m using JWST/MIRI might offer advantages over transmission spectroscopy. We therefore calculated the emission spectroscopy metric (ESM) proposed by \citet{Kempton2018}, sampling $R_{\mathrm p}$, $T_{\mathrm eq}$, $T_{\mathrm eff}$, $\mathrm{R}_\star$, and $m_K$ from their observational Gaussian distributions 1\,000\,000 times. Our analysis produced an $\mathrm{ESM} = 2.8^{+0.4}_{-0.5}$, which falls approximately $12~\sigma$ below the minimum requirement for secondary eclipse spectroscopy established by \citet{Kempton2018}, further emphasizing the observational challenges this target presents.

We also investigated the feasibility of studying TOI-512b's spin-orbit angle through Rossiter-McLaughlin (RM) observations \citep{Rossiter1924,McLaughlin1924} to gain insight into the system's dynamical evolution. Our calculations indicate that tidal realignment \citep[e.g.,][]{Barker2010} likely remains inefficient due to the planet's small size and relatively large orbital separation. Using \citet{Attia2023}'s methodology, we calculated a tidal efficiency factor of $\sim 9 \times 10^{-19}$, below their $10^{-15}$ threshold for efficient tidal realignment. However, the system's advanced age might have allowed realignment given a modest initial orbital tilt. Alternatively, the system's apparently circular orbit suggests the possibility of peaceful, coplanar formation and evolution.

We computed an expected maximum RM anomaly amplitude of $\sim 0.38$ m/s \citep[e.g.,][]{Winn2010}. While traditional velocimetric RM techniques \citep[e.g.,][]{Ohta2005} would struggle to detect such a weak signal, newer methodologies like RM Revolutions \citep{Bourrier2021} might succeed in characterizing this challenging target. Constraints on TOI-512b's spin-orbit angle would provide valuable insights into its dynamical history.

\section{Conclusions}
\label{sec:conclusion}
 
We have confirmed and characterised the transiting super-Earth TOI-512b, combining 37 high-precision ESPRESSO radial velocities with three sectors of TESS photometry to measure its mass, radius, and bulk density and to constrain its interior. The planet has a radius of $1.54 \pm 0.10~$\Rearth, a mass of $3.57_{-0.55}^{+0.53}~$\Mearth, and a bulk density of $1.02_{-0.23}^{+0.29}~$\rhoearth, marginally below that of an Earth-like interior at this mass.
 
The mass and radius place TOI-512b just off the rock and iron composition tracks, and the interior modelling of Sect.~\ref{sec:internal_structure} shows that models with neither water nor a hydrogen-helium layer cannot reproduce the observed properties: some volatile content is required, with the water mass fraction constrained below $0.16$ and the gas mass fraction below $10^{-8.93}$. This does not conflict with the atmospheric evolution models discussed in Sect.~\ref{intro:radius-valley}. Photoevaporation and core-powered mass loss both act on primordial hydrogen-helium envelopes, and at the instellation and gigayear age of TOI-512b such an envelope is expected to have been lost, consistent with the negligible gas fraction we infer. The volatiles the data require are therefore more naturally interpreted as water than as retained hydrogen and helium, in line with the formation models of \citet{Venturini2020} in which cores assembled beyond the water-ice line are water-rich. Whether that water is mixed into the interior or held in a thin steam atmosphere above a rocky body cannot be settled with the present data, and only atmospheric characterisation can break this degeneracy.
 
The system offers both opportunities and obstacles for that characterisation. The transmission and emission spectroscopy metrics of Sect.~\ref{sec:spectroFollow-up} fall well below the thresholds for efficient study with JWST, so atmospheric follow-up of TOI-512b will be demanding for the current generation of facilities. The low activity level of the host nonetheless makes it a promising target for the next generation of instruments such as ANDES \citep{marconi_andes_2022}, and a Rossiter-McLaughlin measurement of the spin-orbit angle would add a constraint on the formation and dynamical history of the planet.
 
Finally, we find no evidence for the second candidate originally reported by TESS. TOI-512.02 is recovered neither in the photometry nor in the radial velocities, including after the signal of TOI-512b is removed (Sect.~\ref{sec:photo_analysis}, Sect.~\ref{sec:RV_analysis}), and we conclude that the present data do not support its existence.
 
Together, these results add a well-characterised super-Earth to the sample of small planets straddling the radius valley around K dwarfs, and illustrate how the combination of precise photometry and high-precision radial velocities can both confirm a genuine planet and retire a spurious candidate from the same system.

%% file: Chapters/Conclusion.tex
\label{chapter:Conclusion}

\chapter{Conclusion}
\label{chap:conclusion}

In this thesis, we addressed the detection and characterisation of small transiting planets at the point where the limiting factor has shifted from the precision of our instruments to the variability of the stars themselves. The radial velocity and transit methods now reach the precision required to find Earth-mass planets in principle (Chap.~\ref{Introduction}). Yet the reflex motion of an Earth analogue around a Sun-like star, of the order of $9$~cm\,s$^{-1}$, is smaller than the radial velocity signal induced by the host's own activity over the same baseline (Chap.~\ref{chap:stellar_activity}). The work presented here sits on both sides of this transition. It extracts the most from photometry before committing scarce spectroscopic time, characterises the systems that this strategy delivers, and confronts the activity wall that separates present capability from the detection of true Earth analogues.

The \fulmar pipeline (Chap.~\ref{chapter:Fulmar}) was developed to make the first of these tasks systematic. By vetting and refining transit candidates target by target, rather than relying on the disposition flags of automated pipelines, it recovers planets that fixed-mask searches miss and rejects signals that would otherwise consume follow-up resources. Its application to HD~23472 recovered a fifth transiting planet overlooked by the official pipeline (Sect.~\ref{sec:TOI-174}), and its re-analysis of TOI-469 confirmed two additional transiting companions identified in the radial velocities (Sect.~\ref{sec:TOI-469}). In both cases the additional planets span the radius valley and substantially raised the scientific value of the system. 

The characterisation of TOI-512b (Chap.~\ref{chapter:TOI512}) illustrates the complementary outcome, as the combination of TESS photometry and ESPRESSO radial velocities both confirmed a genuine super-Earth and retired a spurious second candidate, TOI-512.02, from the same system. The interior of TOI-512b is marginally less dense than an Earth-like body of the same mass, and requires a modest volatile content whose nature, water mixed into the interior or a thin steam atmosphere, the present data cannot resolve. This degeneracy is characteristic of the regime. For planets spanning the valley, the bulk density alone no longer fixes the composition, and progress requires either atmospheric characterisation or a sharper handle on stellar activity.

The detection of Earth analogues remains out of reach for the stars of most interest. The clearest successes so far have come around M dwarfs, where the smaller stellar mass amplifies the planetary signal and brings rocky planets in the habitable zone within reach. The habitability of these worlds is, however, far from assured, since the prolonged pre-main-sequence phase and elevated early XUV flux of low-mass stars may strip or desiccate their atmospheres long before the system settles. For K and G dwarfs, which offer more Sun-like and arguably more favourable conditions, the Earth analogue is still beyond us. The reason is twofold. The signal is smaller, and it must be recovered over hundreds of days rather than the weeks-long baselines that suffice for close-in planets, which demands both instrumental stability and activity correction sustained over that span. The deeper obstacle, as argued in Chap.~\ref{chap:stellar_activity}, is the activity signal itself. Rotation-modulated variability, magnetic cycles, and in particular supergranulation resist exposure-time averaging and may set a noise floor of several tens of cm\,s$^{-1}$ that no instrumental improvement alone can overcome.

\section{Further prospects}
\label{sec:conclusion_prospects}

Progress on this front is now being driven less by raw precision than by a better physical understanding of stellar activity, and the data needed to build it are arriving in quantity. The disk-integrated Sun has become the primary testbed for activity mitigation (Sect.~\ref{ssec:sun_as_star}). Since the pioneering HARPS-N solar feed at the Telescopio Nazionale Galileo \citep{cameron_three_2019, Dumusque2021_HARPS-N}, integrating-sphere solar telescopes have proliferated across the major spectrographs, with HELIOS feeding HARPS and now NIRPS at La Silla \citep{AlMoulla_2023, bouchy_nirps_2025}, and further feeds delivering daily solar radial velocities to NEID \citep{lin_observing_2022}, EXPRES \citep{llama_observing_2022}, and KPF \citep{rubenzahl_staring_2023} in the northern hemisphere. The value of this redundancy is not merely a larger dataset but the ability to cross-check, since comparison of contemporaneous solar data across several of these instruments shows agreement at the m\,s$^{-1}$ level \citep{zhao_extreme_2023}, separating instrumental systematics from genuine solar variability in a way that no single facility permits. However disk-integrated observations are not sufficient to identify the origin of a given radial velocity perturbation originates. The Paranal solar ESPRESSO Telescope (PoET; \citealt{santos_poet_2025}), which achieved first light on 1 April 2026, was built to close this gap. It feeds sunlight into ESPRESSO and, for the first time, allows resolved regions of the solar disk to be observed regularly with a state-of-the-art exoplanet-hunting spectrograph. It acquires disk-resolved and disk-integrated spectra simultaneously at $R \sim 200\,000$ across the full optical range in a single exposure. By using the Sun as a spatially resolved proxy for other solar-type stars, PoET is designed to isolate how individual surface features, from granulation and spots to faculae and the suppression of convective blueshift, contribute to the integrated spectrum. This is the missing ingredient for the mitigation frameworks of Chap.~\ref{chap:stellar_activity}. The quasi-periodic and multi-dimensional Gaussian process models that currently dominate \citep{rajpaul_gaussian_2015, barragan_pyaneti_2022} are statistical descriptions of activity. Tying their behaviour to the underlying surface physics is what will let them be trusted at the few-cm\,s$^{-1}$ level where an Earth analogue lives \citep{klein_investigating_2024}, rather than merely extended in flexibility until they risk absorbing the planetary signal itself \citep{blunt_overfitting_2023}.

On the discovery side, PLATO \citep{rauer_plato_2025} will extend high-precision, long-baseline photometry to bright FGK stars and, through asteroseismology, deliver the precise stellar ages that have so far been the missing axis of the problem. The competing explanations for the radius valley make divergent predictions as a function of age. Thermally driven mass loss, whether by photoevaporation on $\sim 100$~Myr timescales \citep{owen_photoevaporation_2018} or core-powered escape over gigayears \citep{GuptaSchlichting2019}, sculpts the valley gradually. On the other hand, the formation-driven picture predicts a valley largely in place from the outset in which super-Earths and sub-Neptunes differ in bulk composition from birth \citep{Venturini2020, burn_radius_2024} (Sect.~\ref{intro:radius-valley}). Disentangling these requires precise masses, precise radii, and precise ages for planets spanning the valley, and it is the last of these that current samples most conspicuously lack. By supplying age-dated systems around bright hosts amenable to radial velocity follow-up, PLATO will turn the radius valley from a static census into an evolutionary sequence.

Building such mass-radius samples was the central aim of the ESPRESSO Guaranteed Time Observations Working Group~3, in which most of the work of this thesis was carried out (Sect.~\ref{sec:ESPRESSO}). The programme characterised small planets across the rocky-to-volatile transition \citep{Pepe_espresso_vlt_2021, hobson_small_2026}, and the systems analysed here, TOI-512b \citep{TOI-512}, HD~23472 \citep{Barros2022_TOI-174}, and TOI-469 \citep{Damasso2023-TOI-469}, are part of that effort.

I used \fulmar for target selection ahead of the ESPRESSO observing periods (Sect.~\ref{fulmar:target_selection}), and also contributed to candidate selection for the HARPS-NOMADS survey of the Neptune desert. The same vetting is directly transferable to the candidate lists that PLATO will produce, where the need to identify every transiting signal before committing radial velocity time will remain.

Characterisation will likewise advance with the next generation of spectrographs. ANDES at the ELT \citep{marconi_andes_2022} will bring the collecting area to push high-precision radial velocities and transmission spectroscopy to fainter, smaller, and longer-period targets than are accessible today. The atmospheric study of objects such as TOI-512b will then be in the realm of possibles (Chap.~\ref{chapter:TOI512}). However, collecting area alone will not deliver the Earth analogue. The lesson of the last decade, and the thread running through this thesis, is that the bottleneck is no longer how faint a signal we can measure but how confidently we can attribute it to a planet rather than to the star \citep{crass_extreme_2021}. The solar work now underway is what will supply that confidence, while the discovery and characterisation programmes are what will exploit it, and neither suffices on its own.

 Other directions are equally compelling. The Neptune desert (Sect.~\ref{intro:sec:Neptune_desert}) and chemically distinctive hosts, such as the iron-poor stars of the Galactic thick disk, offer strong levers on planet formation, and extending precise mass and radius measurements into these regimes is an adventure I look forward to.

In this light, the detection of an Earth twin around a Sun-like star remains a genuinely open quest. The more immediately reachable goal, and in my view the more compelling one for the coming years, is the characterisation of small, rocky planets in the habitable zones of K dwarfs. These stars are generally quiet, similar to the Sun in spectral type, and bright. Because they resemble the Sun, the activity knowledge now being built from solar telescopes should transfer to them reliably. M dwarfs offer habitable-zone planets within easier reach, but those planets are exposed to intense irradiation early in their lives.

The tools developed in this thesis are most naturally directed towards this objective. the careful vetting of transit candidates, the combination of photometry and high-precision radial velocities, and an honest accounting of what stellar activity does and does not allow us to claim. The first Earth twin will not be found by precision alone, but by learning to read the star as carefully as the planet. That is the task to which this work has tried to contribute.